\documentclass[12pt]{article}
\pdfoutput=1

\usepackage[usenames,dvipsnames,table]{xcolor}
\usepackage[utf8]{inputenc}
\usepackage{booktabs}
\usepackage[mathscr]{euscript}
\usepackage{float}
\usepackage{jheppub} 

\usepackage{tikz-cd} 
\usepackage{circuitikz}
\usepgfmodule{shapes}
\usetikzlibrary{decorations.pathmorphing}
\usetikzlibrary{decorations.pathreplacing,decorations.markings,snakes}
\usetikzlibrary{backgrounds, arrows,calc,shapes,decorations.pathreplacing, automata,positioning,fit,calc}
\usetikzlibrary{calc,decorations.pathreplacing,decorations.markings}

\usepackage{cancel} 
\usepackage{xcolor}
\usepackage{enumitem}

\usetikzlibrary{shapes.misc}

\tikzset{cross/.style={cross out, draw=black, minimum size=5*(#1-\pgflinewidth), inner sep=0pt, outer sep=0pt},
cross/.default={2pt}}

\tikzset{snake it/.style={decorate, decoration=snake}}

\tikzset{
  hyper/.style    = { thick, double, 
  double distance = 3pt }}

\pgfdeclarepatternformonly{coarsedots}{\pgfqpoint{-1pt}{-1pt}}{\pgfqpoint{5pt}{5pt}}{\pgfqpoint{12pt}{12pt}}{
    \pgfpathcircle{\pgfqpoint{.5pt}{.5pt}}{.5pt}
    \pgfusepath{fill}}
    
\tikzset{gauge/.style={rounded rectangle, draw=black!100, thick, minimum size=5mm},  gaugeD/.style={rounded rectangle, draw=black!100,double,thick,minimum size=5mm},  empty/.style={rounded rectangle, draw=white!100, thick, minimum size=5mm}, flavor/.style={rectangle, draw=black!100, thick, minimum size=5mm},flavorD/.style={rectangle, draw=black!100, double,thick, minimum size=5mm}}

\newcommand{\SphR}{1.4}    

\pgfdeclareradialshading{softsphere}{\pgfqpoint{-8bp}{8bp}}{%
  color(0bp)=(white); color(5bp)=(white); color(22bp)=(gray!28);
  color(30bp)=(gray!45); color(50bp)=(gray!45)}

\tikzset{
  sphere/.style  = {shading=softsphere},
  outline/.style = {draw=black, line width=0.8pt},
  puncture/.style= {draw=black, line width=0.6pt, fill=white},
  tubebody/.style= {top color=gray!35, bottom color=gray!35, middle color=gray!5},
  plabel/.style  = {font=\large, inner sep=1pt},
}

\newcommand{\TubeTilt}{0.37} 
\newcommand{\TubeSteps}{40}  

\tikzset{
  boundary/.style        = {draw=black, line width=1.6pt},
  hidden boundary/.style = {boundary, dash pattern=on 3pt off 2.5pt},
}

\newcommand{\rimdown}[2]{%
  \draw[boundary] ($(#1)+(#2,0)$)
    arc[start angle=0, end angle=-180, x radius=#2, y radius={\TubeTilt*#2}];%
  \draw[hidden boundary] ($(#1)+(#2,0)$)
    arc[start angle=0, end angle=180, x radius=#2, y radius={\TubeTilt*#2}];%
}

\newcommand{\rimup}[2]{%
  \draw[boundary, fill=white] (#1) ellipse[x radius=#2, y radius={\TubeTilt*#2}];%
}

\newcommand{\drawtube}[2]{%
  \pgfmathsetmacro{\TubeStroke}{2.4*#1/\TubeSteps}%
  \foreach \TubeIndex in {1,...,\TubeSteps}{%
    \pgfmathsetmacro{\e}{#1*(2*\TubeIndex-1-\TubeSteps)/\TubeSteps}%
    \pgfmathsetmacro{\dy}{\TubeTilt*#1*sqrt(1-(\e/(#1))^2)}%
    \pgfmathsetmacro{\TubeColour}{5+30*abs(\e)/(#1)}%
    \draw[gray!\TubeColour, line width=\TubeStroke cm] #2;%
  }%
  \foreach \e in {-#1,#1}{\def\dy{0}\draw[outline] #2;}%
}

\newcommand{\RowStep}{0.025} 
\tikzset{tuberow/.style = {left color=gray!35, right color=gray!35, middle color=gray!5}}

\newcommand{\shaderow}[4]{%
  \shade[tuberow,#4] (#1,#3) rectangle (#2,{#3+1.6*\RowStep});%
}

\newcommand{\PantsR}{0.4}       
\newcommand{\PantsGap}{0.8}     
\newcommand{\PantsLeg}{0.8}     
\newcommand{\PantsCrotch}{1.25} 
\newcommand{\PantsBlend}{0.7}   
\newcommand{\PantsNeck}{2.2}    
\newcommand{\PantsTop}{2.8}     

\newcommand{\drawpants}[2]{%
  \begin{scope}[declare function={
      pantsout(\t) = (\t<\PantsLeg) ? \PantsGap+\PantsR :
        ((\t>\PantsNeck) ? \PantsR :
        \PantsR+\PantsGap*(1+cos(180*(\t-\PantsLeg)/(\PantsNeck-\PantsLeg)))/2);
      pantsin(\t) = (\t<\PantsLeg) ? \PantsGap-\PantsR :
        ((\t>\PantsCrotch) ? 0 :
        (\PantsGap-\PantsR)*sqrt(max(0,1-((\t-\PantsLeg)/(\PantsCrotch-\PantsLeg))^2)));}]
    \begin{scope}
      \clip (-\PantsGap-\PantsR,0)
        \ifnum#1=1 arc[start angle=180, end angle=360, x radius=\PantsR,
          y radius={\TubeTilt*\PantsR}] \else -- (-\PantsGap+\PantsR,0) \fi
        -- (-\PantsGap+\PantsR,\PantsLeg)
        arc[start angle=180, end angle=0, x radius={\PantsGap-\PantsR},
          y radius={\PantsCrotch-\PantsLeg}]
        -- (\PantsGap-\PantsR,0)
        \ifnum#1=1 arc[start angle=180, end angle=360, x radius=\PantsR,
          y radius={\TubeTilt*\PantsR}] \else -- (\PantsGap+\PantsR,0) \fi
        -- (\PantsGap+\PantsR,\PantsLeg)
        -- plot[domain=\PantsLeg:\PantsNeck, samples=40, variable=\t] ({pantsout(\t)},\t)
        -- (\PantsR,\PantsTop)
        \ifnum#2=1 arc[start angle=0, end angle=180, x radius=\PantsR,
          y radius={\TubeTilt*\PantsR}] \else -- (-\PantsR,\PantsTop) \fi
        -- (-\PantsR,\PantsNeck)
        -- plot[domain=\PantsNeck:\PantsLeg, samples=40, variable=\t] ({-pantsout(\t)},\t)
        -- cycle;
      \pgfmathtruncatemacro{\RowCount}{(\PantsTop+2*\TubeTilt*\PantsR)/\RowStep+2}%
      \foreach \RowIndex in {0,...,\RowCount}{%
        \pgfmathsetmacro{\RowY}{\RowIndex*\RowStep-\TubeTilt*\PantsR-\RowStep}%
        \pgfmathsetmacro{\RowYtop}{\RowY+1.6*\RowStep}%
        \pgfmathsetmacro{\Xo}{max(pantsout(\RowY),pantsout(\RowYtop))}%
        \pgfmathsetmacro{\Xi}{min(pantsin(\RowY),pantsin(\RowYtop))}%
        \pgfmathsetmacro{\Mix}{min(1,max(0,(\RowY-\PantsCrotch)/\PantsBlend))}%
        \ifdim\Mix pt<1pt
          \shaderow{-\Xo}{-\Xi}{\RowY}{}\shaderow{\Xi}{\Xo}{\RowY}{}%
        \fi
        \ifdim\Mix pt>0pt \shaderow{-\Xo}{\Xo}{\RowY}{opacity=\Mix}\fi
      }%
    \end{scope}
    \foreach \side in {-1,1}{%
      \draw[outline] (\side*\PantsGap+\side*\PantsR,0) -- (\side*\PantsGap+\side*\PantsR,\PantsLeg)
        -- plot[domain=\PantsLeg:\PantsNeck, samples=40, variable=\t]
             ({\side*pantsout(\t)},\t)
        -- (\side*\PantsR,\PantsTop);%
    }%
    \draw[outline] (-\PantsGap+\PantsR,0) -- (-\PantsGap+\PantsR,\PantsLeg)
      arc[start angle=180, end angle=0, x radius={\PantsGap-\PantsR},
        y radius={\PantsCrotch-\PantsLeg}]
      -- (\PantsGap-\PantsR,0);
  \end{scope}%
}

\definecolor{cobalt}{rgb}{0.0, 0.28, 0.67}
\definecolor{penred}{RGB}{200,20,20}
\definecolor{penblue}{RGB}{20,60,160}

\usepackage{graphicx}
\usepackage{amsmath, amssymb}
\usepackage{youngtab}
\usepackage{changepage}

\newcommand{\be}{\begin{eqnarray}}
\newcommand{\ee}{\end{eqnarray}}
\newcommand{\ba}{\begin{array}}
\newcommand{\ea}{\end{array}}
\newcommand{\bea}{\begin{eqnarray}}
\newcommand{\eea}{\end{eqnarray}}
\newcommand{\bpic}{\begin{tikzpicture}}
\newcommand{\epic}{\end{tikzpicture}}

\newcommand{\nn}{\nonumber}
\newcommand{\bn}{\begin{enumerate}}
\newcommand{\en}{\end{enumerate}}

\newcommand{\ket}[1]{|{#1}\rangle}

\def\CC{\mathscr{C}}
\def\VV{\mathscr{V}}
\def\FF{\mathscr{F}}
\def\SS{\mathscr{S}}

\def\EE{\mathscr{E}}

\title{Elliptic genera of class $\FF$ and refined TQFTs}

\author[a]{Shehab Hossam Fadda,}
\author[b]{Matteo Sacchi}

\affiliation[a]{C.N.~Yang Institute for Theoretical Physics, Stony Brook University, Stony Brook, NY 11794, USA}
\affiliation[b]{Simons Center for Geometry and Physics, Stony Brook University, Stony Brook, NY 11794, USA}

\emailAdd{shihab.fadda@stonybrook.edu}
\emailAdd{msacchi@scgp.stonybrook.edu}

\abstract{A special class of two-dimensional $(2,2)$ theories, known as ``class $\FF$ theories'', can be realized by compactifying a four-dimensional $\mathcal{N}=2$ superconformal field theory (SCFT) on a Riemann surface $\Sigma$ with a partial topological twist. It has recently been proposed that their elliptic genera are computed by correlators of a topological quantum field theory (TQFT) on $\Sigma$. Since the elliptic genus naturally depends on two fugacities $q$ and $y$, this correspondence provides a natural two-parameter refinement of the TQFT. We investigate this correspondence in several directions: i) we obtain closed-form expressions for the elliptic genera of class $\FF$ theories arising from $(A_1,A_{2k})$ Argyres--Douglas theories, thereby constructing an elliptic refinement of the Verlinde formula and of the fusion rules; ii) we investigate the four-dimensional origin of the correspondence using the topologically twisted index of the four-dimensional SCFT on $T^2\times\Sigma$; iii) in a suitable $q\to1$ limit, we recover the one-parameter refinement of the TQFT associated with the equivariant geometry of wild Hitchin moduli spaces.
}

\begin{document} 

\maketitle

\flushbottom

\section{Introduction}
\label{sec:introduction}

Correspondences provide a powerful way of extracting exact information from quantum field theories by identifying selected observables with quantities in a different theory. In supersymmetric theories, protected sectors are particularly well suited to such identifications: supersymmetry endows them with additional structure, which often admits a description in terms of lower-dimensional field theories or mathematical objects. Examples include the AGT correspondence, which relates four-dimensional supersymmetric partition functions to two-dimensional conformal field theory (CFT) correlators \cite{Alday:2009aq}, and the SCFT/VOA correspondence, which associates a vertex operator algebra (VOA) to the Schur sector of a four-dimensional $\mathcal N=2$ superconformal field theory (SCFT) \cite{Beem:2013sza}. Such relations turn questions about strongly coupled dynamics into problems in conformal field theory, representation theory, and geometry. Conversely, localization and dualities in the supersymmetric theory can supply new constructions and identities for the associated mathematical objects. A useful physical mechanism to derive correspondences is to place a parent theory on a product geometry and reduce on either of its two factors, obtaining complementary descriptions of the same protected observable.

The subject of this work is deeply related to the recent ``2+2=4 correspondence" of \cite{Rastelli:2025nyn}, which provides a non-chiral upgrade of the aforementioned SCFT/VOA correspondence. It is realized by considering a four-dimensional $\mathcal N=2$ SCFT $T$ on the supersymmetric background $S_B^2\times\Sigma_{g,n}$. The second factor $\Sigma_{g,n}$ is a Riemann surface of genus $g$ with $n$ punctures, on which we perform a twist by the Cartan of the four-dimensional $SU(2)_R$ R-symmetry. This twist preserves (2,2) supersymmetry in the two remaining directions, and the resulting two-dimensional theory is denoted by $\FF[T;\Sigma_{g,n}]$. There exist two different supersymmetric backgrounds with two-sphere topology for (2,2) theories, known respectively as $S^2_A$ and $S^2_B$ \cite{Benini:2012ui,Doroud:2012xw,Closset:2014pda}. The latter is the one relevant for the 2+2=4 correspondence. Indeed, the $S^2_B$ part of the 4d background can be factorized into two $\Omega$ backgrounds with opposite twist for the 4d $U(1)_r$ R-symmetry \cite{Gomis:2012wy}, which together with the $SU(2)_R$ twist on $\Sigma_{g,n}$ is what realizes the chiral algebra $\VV[T]$ associated with $T$ \cite{Oh:2019bgz,Jeong:2019pzg, Dedushenko:2023cvd} via the holomorphic-topological twist construction \cite{Kapustin:2006hi}. The sphere is thus implementing the gluing of chiral and anti-chiral algebra, so that reduction on $S^2_B$ of the four-dimensional theory $T$ results in a non-unitary 2d CFT $\CC[T]$ on $\Sigma_{g,n}$, whose chiral algebra is precisely the VOA $\VV[T]$.

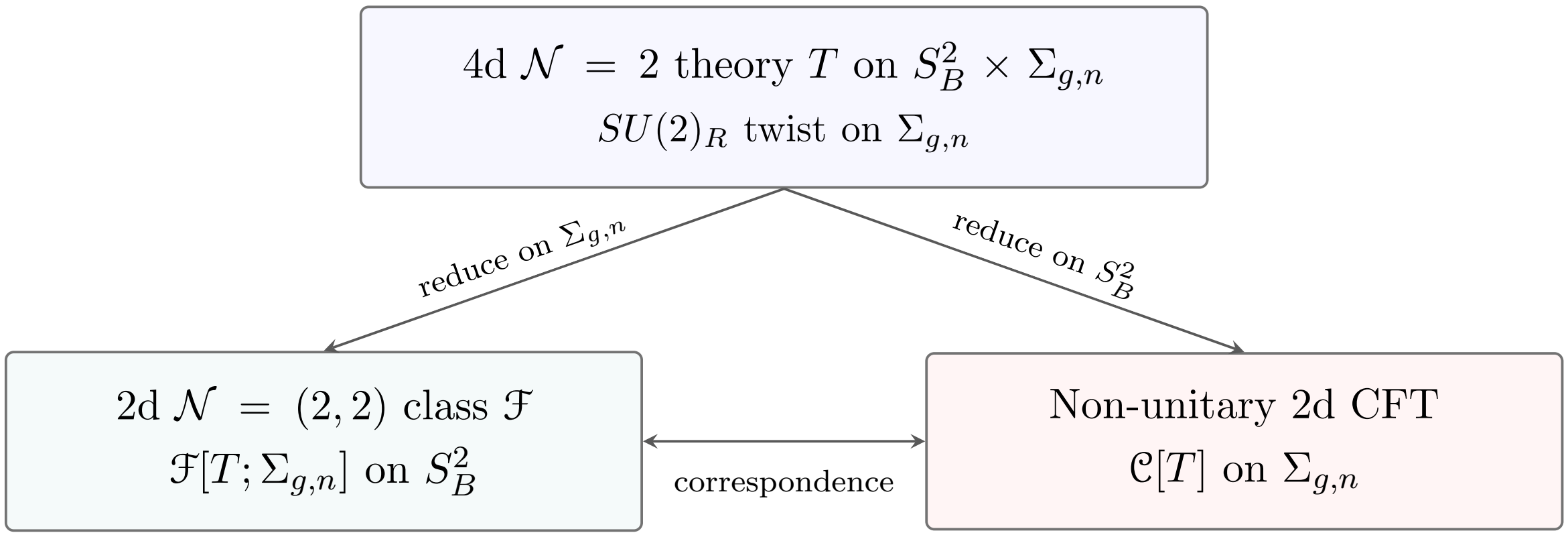
\begin{figure}[t]
\centering
\resizebox{\linewidth}{!}{\begin{tikzpicture}[
  >=stealth,
  line width=0.65pt,
  every node/.style={font=\small,align=center},
  theory/.style={draw=black!55,rounded corners=2pt,inner xsep=9pt,inner ysep=9pt},
  reduction/.style={->,draw=black!65},
  reduction label/.style={font=\scriptsize,fill=white,inner sep=2pt},
  equivalence/.style={<->,draw=black!65}
]
  \node[theory,fill=blue!3,text width=7.0cm] (four) at (0,3.1)
    {4d $\mathcal N=2$ theory $T$ on $S^2_B\times\Sigma_{g,n}$\\[2pt]
     {\footnotesize $SU(2)_R$ twist on $\Sigma_{g,n}$}};
  \node[theory,fill=teal!4,text width=5.1cm,minimum height=1.22cm] (classf) at (-4.15,0)
    {2d $\mathcal N=(2,2)$ class $\mathscr F$\\[2pt]
     $\mathscr F[ T;\Sigma_{g,n}]$ on $S^2_B$};
  \node[theory,fill=red!4,text width=5.1cm,minimum height=1.22cm] (cft) at (4.15,0)
    {Non-unitary 2d CFT\\[2pt]
     $\mathscr C[T]$ on $\Sigma_{g,n}$};
  \draw[reduction] (four.south) -- node[reduction label,above,sloped,pos=.55]
    {reduce on $\Sigma_{g,n}$} (classf.north);
  \draw[reduction] (four.south) -- node[reduction label,above,sloped,pos=.55]
    {reduce on $S^2_B$} (cft.north);
  \draw[equivalence] (classf.east) -- node[font=\scriptsize,below=3pt,text width=2.1cm]
    {correspondence} (cft.west);
\end{tikzpicture}
}
\caption{The 2+2=4 correspondence of \cite{Rastelli:2025nyn}. The two reductions of the parent four-dimensional  $\mathcal{N}=2$ theory $T$ identify the $S_B^2$ partition function of a class $\FF$ theory with a correlator of $\CC[T]$ on $\Sigma_{g,n}$. Puncture labels specify the primary insertions and are realized by 4d surface defects wrapping $S^2_B$.}
\label{fig:intro-cft-correspondence}
\end{figure}

The two reductions identify sphere partition functions of class $\FF$ theories, which can be computed exactly with localization, with CFT correlators
\begin{equation}
\label{eq:intro-sphere-correspondence}
 Z_{S_B^2}\!\left(\FF[T;\Sigma_{g,n};\{\phi_i\}]\right)
 =
 \Big\langle\prod_{i=1}^{n}\phi_i(z_i,\bar z_i)
 \Big\rangle^{\CC[T]}_{\Sigma_g}\,.
\end{equation}
The puncture data in the compactification specify the primary operators $\phi_i$ inserted on the CFT side, while from the four-dimensional perspective they correspond to surface defects wrapping $S^2_B$. This is the non-chiral analog of the realization of modules of the VOA in terms of surface defects \cite{Cordova:2017ohl,Cordova:2017mhb}. The $SU(2)_R$ twist on $\Sigma_{g,n}$ removes the dependence on its size. Since the parent four-dimensional theory is conformal, the supersymmetric partition function on $S^2_B\times\Sigma_{g,n}$ is thus independent of the relative size of the two surfaces. This motivates \eqref{eq:intro-sphere-correspondence} as the identification of two complementary compactification limits of the same four-dimensional observable. However, the dependence on the complex structure moduli of $\Sigma_{g,n}$ is retained: they enter the class $\FF$ theory as chiral exactly marginal couplings on which the $S^2_B$ partition function depends, while on the CFT side they parametrize the moduli dependence of the correlation function. Figure~\ref{fig:intro-cft-correspondence} summarizes this construction.

\begin{figure}[t]
\centering
\resizebox{\linewidth}{!}{\begin{tikzpicture}[
  >=stealth,
  line width=0.65pt,
  every node/.style={font=\small,align=center},
  theory/.style={draw=black!55,rounded corners=2pt,inner xsep=9pt,inner ysep=9pt},
  reduction/.style={->,draw=black!65},
  reduction label/.style={font=\scriptsize,fill=white,inner sep=2pt},
  equivalence/.style={<->,draw=black!65}
]
  \node[theory,fill=blue!3,text width=7.0cm] (four) at (0,3.1)
    {4d $\mathcal N=2$ theory $T$ on $T^2\times\Sigma_{g,n}$\\[2pt]
     {\footnotesize $SU(2)_R$ twist on $\Sigma_{g,n}$}};
  \node[theory,fill=teal!4,text width=5.1cm,minimum height=1.22cm] (classf) at (-4.15,0)
    {2d $\mathcal N=(2,2)$ class $\mathscr F$\\[2pt]
     $\mathscr F[T;\Sigma_{g,n}]$ on $T^2$};
  \node[theory,fill=red!4,text width=5.1cm,minimum height=1.22cm] (tqft) at (4.15,0)
    {Refined 2d TQFT\\[2pt]
     $\mathscr E[T](q,y)$ on $\Sigma_{g,n}$};
  \draw[reduction] (four.south) -- node[reduction label,above,sloped,pos=.55]
    {reduce on $\Sigma_{g,n}$} (classf.north);
  \draw[reduction] (four.south) -- node[reduction label,above,sloped,pos=.55]
    {reduce on $T^2$} (tqft.north);
  \draw[equivalence] (classf.east) -- node[font=\scriptsize,below=3pt,text width=2.1cm]
    {correspondence} (tqft.west);
\end{tikzpicture}
}
\caption{The elliptic genus/TQFT correspondence. Reduction of the four-dimensional $\mathcal{N}=2$ SCFT $T$ on $\Sigma_{g,n}$ gives a class $\FF$ theory on $T^2$, whose elliptic genus is a correlator of the protected TQFT $\EE[T]$ on $\Sigma_{g,n}$. The torus parameter $q$ and R-symmetry fugacity $y$ provide a two-parameter refinement of the TQFT.}
\label{fig:intro-tqft-correspondence}
\end{figure}
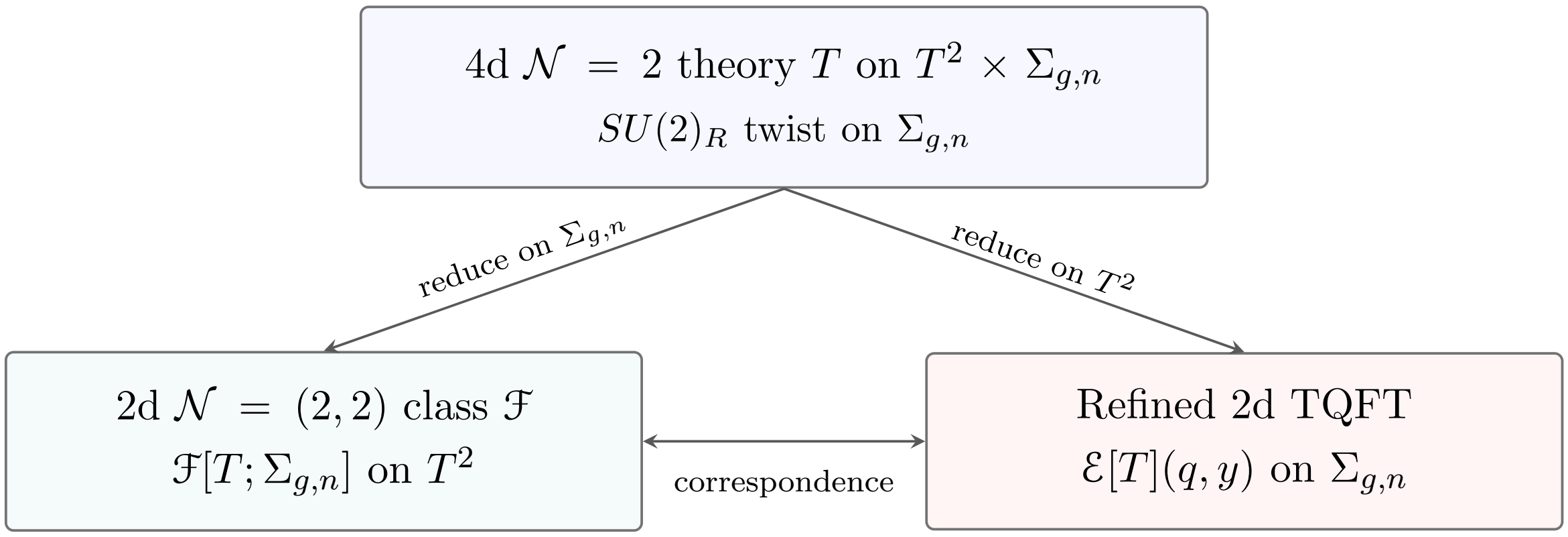

The main subject of this paper is a second correspondence proposed in \cite{Rastelli:2025nyn}, in which a different observable of the same class $\FF$ theory, namely the elliptic genus, is computed by a two-dimensional topological quantum field theory (TQFT), denoted by $\EE[T]$, instead of a CFT
\begin{equation}
\label{eq:intro-elliptic-correspondence}
 \mathcal I\!\left(\FF[T;\Sigma_{g,n};\{\phi_i\}];q,y\right)
 =
 \Big\langle\prod_{i=1}^{n}\mathcal O_i
 \Big\rangle^{\EE[T](q,y)}_{\Sigma_g}\,.
\end{equation}
Its four-dimensional origin is the same compactification with $S_B^2$ replaced by a torus $T^2$, as shown in Figure~\ref{fig:intro-tqft-correspondence}. Reducing on $\Sigma_{g,n}$ now computes the elliptic genus of $\FF[T;\Sigma_{g,n}]$. As a supersymmetric index \cite{Witten:1986bf}, the elliptic genus is invariant under continuous supersymmetry-preserving deformations, including the marginal couplings associated with the complex structure of $\Sigma_{g,n}$. It therefore depends on the genus and the puncture labels, but not on the positions of the punctures or the complex structure moduli of the surface. Consequently, the theory living on $\Sigma_{g,n}$ obtained from compactification on $T^2$ is a TQFT. This is reminiscent of the TQFT organization of superconformal indices of four-dimensional class $\SS$ theories \cite{Gadde:2009kb,Gadde:2011ik,Gadde:2011uv}.

More precisely, the observable that equals the elliptic genus is a TQFT correlator on $\Sigma_{g,n}$, which can be computed from three-punctured spheres, representing the structure constants, and tubes, representing the pairing. Note that the Riemann surface is exactly the same as the correspondence of Figure \ref{fig:intro-cft-correspondence}. In particular, the punctures, corresponding now to the insertion of local topological operators $\mathcal{O}_i$, are realized by the same 4d surface defects that give the primaries $\phi_i$ of the non-unitary CFT, but this time wrapping $T^2$ instead of $S^2_B$. This implies that the local operators of the TQFT $\EE[T]$ are in one-to-one correspondence with the primaries of $\CC[T]$.

An interesting feature of these correspondences is that what enters the definition of the theory on one side enters the definition of the observable on the other, and vice versa. Indeed, for a fixed four-dimensional parent theory $T$, varying the Riemann surface $\Sigma_{g,n}$ changes the class $\FF$ theory, but amounts to considering different correlators within one and the same CFT $\CC[T]$ or TQFT $\EE[T]$. Conversely, replacing $S^2_B$ with $T^2$ while keeping $\Sigma_{g,n}$ fixed amounts to computing a different observable of one and the same class $\FF$ theory, but changes the theory in which the correlator on $\Sigma_{g,n}$ is evaluated, from a CFT to a TQFT. This interplay between theories and observables is a direct consequence of the complementary roles played by the two factors of the four-dimensional background.

The elliptic genus is naturally refined by fugacities, which are then retained by the TQFT. In our conventions, $q=e^{2\pi i\tau}$ records the complex structure of $T^2$, while $y$ couples to the left-moving R-symmetry of the $(2,2)$ theory. Neither parameter is a modulus of $\Sigma_{g,n}$, so their appearance is compatible with topological invariance on that surface. Rather, they provide a natural two-parameter refinement of its amplitudes and fusion algebra. This is analogous to the TQFT organization of superconformal indices of four-dimensional class $\SS$ theories \cite{Gadde:2009kb,Gadde:2011ik,Gadde:2011uv}. Hence, the elliptic genera of class $\FF$ supply a new family of refined TQFTs, whose dependence on the torus parameter we refer to as an \emph{elliptic refinement}.

In this work we further develop the correspondence between class $\FF$ elliptic genera and elliptic TQFTs in various directions.

\paragraph{Elliptic genera from $(A_1,A_{2k})$ and refined fusion rules.}
Our main focus will be on the class $\FF$ theories arising from compactifications of the $(A_1,A_{2k})$ Argyres--Douglas theories \cite{Argyres:1995xn,Argyres:1995jj}. These theories have a trivial Higgs branch, and their associated 2d non-unitary CFTs are rational, namely the Virasoro minimal models $\mathcal M(2,2k+3)$ \cite{Cordova:2015nma,Rastelli:2025nyn}. The $k+1$ primaries $\phi_{(s,1)}$, $s=1,\ldots,k+1$, label the punctures and the corresponding topological operators $\mathcal O_s$. The TQFT is thus described by a finite-dimensional Frobenius algebra, which the elliptic genus refines by two parameters $(q,y)$. Exploiting the TQFT structure, in Section \ref{sec:elliptic-genus-tqft} we obtain the following general formula for the elliptic genus of class $\FF$ theories obtained from compactifying the $(A_1,A_{2k})$ theories on surfaces of arbitrary genus with arbitrarily labelled punctures:
\begin{equation}
\label{eq:intro-elliptic-Verlinde}
 \mathcal I_{g,n}(q,y)
 =\sum_{a=1}^{k+1}\Lambda_a(q,y)^{g-1}
   \prod_{i=1}^{n}
   \frac{n_{s_i a}(q,y)}
        {\sqrt{\mathcal I_{T_{s_i,s_i}}(q,y)}}\,.
\end{equation}
Here $\mathcal I_{T_{s,s}}$ is the elliptic genus of the tube that glues two punctures of type $s$. The remaining quantities have a direct algebraic meaning: $n_{sa}$ are the eigenvalues of the fusion operators, and $\Lambda_a$ are the eigenvalues of the handle-gluing operator $H$,
\begin{equation}
\label{eq:intro-spectral-data}
 \mathcal O_s\epsilon_a=n_{sa}\epsilon_a\,,
 \qquad
 H\epsilon_a=\Lambda_a\epsilon_a\,,
 \qquad
 H=\sum_{s=1}^{k+1}\mathcal O_s^2\,.
\end{equation}
We normalize the operators $\mathcal O_s$ to have unit two-point pairing, so the tube factors in \eqref{eq:intro-elliptic-Verlinde} restore the original normalization of the punctures.

Equation \eqref{eq:intro-elliptic-Verlinde} takes the form of a two-parameter refinement of the Verlinde formula for semisimple 2d TQFTs \cite{Verlinde:1988sn}, with the refined $S$-matrix elements defined by\footnote{In our conventions, the vacuum is labelled by $s=1$, in accordance with the Kac label $(1,1)$ of the identity primary. We therefore write $S_{1a}$ for the vacuum row of the $S$-matrix, usually denoted by $S_{0a}$ in the Verlinde formula.}
\begin{equation}
    \Lambda_a(q,y)=\frac{1}{S_{1a}(q,y)^2}\,,
    \qquad
    \frac{n_{sa}(q,y)}
    {\sqrt{\mathcal I_{T_{s,s}}(q,y)}}
    =\frac{S_{sa}(q,y)}{S_{1a}(q,y)}\,.
\end{equation}
At the unrefined specialization $y=q^{-1/2}$, it reduces to the ordinary TQFT amplitude counting conformal blocks of $\mathcal M(2,2k+3)$. For generic fugacities, the topology is encoded in precisely the same way, while the fusion coefficients become functions of $(q,y)$. In particular, the basic fusion rules take the form
\begin{equation}
    \mathcal{O}_2\times\mathcal{O}_s
    =
    N_{2,s,s+1}(q,y)\mathcal{O}_{s+1}
    +
    N_{2,s,s-1}(q,y)\mathcal{O}_{s-1}\,,
\end{equation}
with the appropriate modifications at the endpoints.

Our main result is an explicit determination of all the entries of the generating fusion matrix $N_2(q,y)$, which represents multiplication by $\mathcal O_2$. We derive these entries from GLSM elliptic genera and the sewing relations, extending the calculations for $k=1,2$ in \cite{Rastelli:2025nyn} to arbitrary $k$. Since $\mathcal O_2$ generates the algebra, all other fusion matrices can be reconstructed from $N_2(q,y)$. The functions $\Lambda_a(q,y)$ and $n_{sa}(q,y)$ are therefore determined by a diagonalization problem whose sole matrix input is $N_2(q,y)$. Although implicit, this provides an effective computational prescription. In particular, expanding in $q$ at fixed
\begin{equation}
\label{eq:intro-Y}
 Y=q^{\frac12}y^{-1}\,,
\end{equation}
the leading spectral problem can be solved analytically, and higher orders can be obtained systematically. We illustrate this procedure for $(A_1,A_6)$ and test the result against contributions to the elliptic genus predicted by the protected operator spectrum of the four-dimensional theory.

\paragraph{Top-down derivation from four dimensions.}
In Section~\ref{sec:top-down-twisted-index}, we compute the natural four-dimensional observable underlying the correspondence: the topologically twisted index on $T^2\times\Sigma_g$. Known localization formulas express this index as a sum over Bethe vacua, weighted by powers of a handle-gluing operator \cite{Benini:2015noa,Benini:2016hjo,Closset:2017bse}. This makes the diagonal TQFT structure visible directly in four dimensions. Although the Argyres--Douglas theories do not have $\mathcal N=2$ Lagrangian descriptions, their $\mathcal N=1$ ultraviolet descriptions allow us to apply these methods \cite{Maruyoshi:2016aim,Maruyoshi:2016tqk}, along the lines of \cite{Gukov:2017zao,Rastelli:2025nyn}.

For $(A_1,A_2)$, we compute the two handle-gluing eigenvalues and verify numerically, at finite $q$, their agreement with the eigenvalues obtained from the refined fusion algebra of Section \ref{sec:elliptic-genus-tqft}. Since the genus dependence is entirely encoded in these eigenvalues, this comparison tests the correspondence for closed surfaces of arbitrary genus.

The localization calculation of the four-dimensional twisted index provides a top-down derivation of the class $\FF$ elliptic genera, without requiring a separate 2d Lagrangian description for each compactification surface. This approach thus allows us to also explore the correspondence beyond the setting of rational CFTs and their associated Verlinde TQFTs. We illustrate this with the $(A_1,A_3)$ Argyres--Douglas theory, which has a non-trivial Higgs branch, an $SU(2)$ flavor symmetry, and an associated non-rational affine VOA $L_{-4/3}(\mathfrak{sl}_2)$ \cite{Cordova:2015nma,Song:2017oew}. In this case, we compute the twisted index while keeping the flavor fugacity generic.

A technical result of independent interest is the reduction of the elliptic Bethe equations to polynomial equations in the Weierstrass function. The same approach has been recently discussed also in \cite{Eghrari:2026hhq,DeMarco:2026wud}. In both our examples, a particular factorization of the elliptic Bethe operators allows us to further reduce the degrees of the resulting polynomial equations. Remarkably, we find two Bethe vacua for $(A_1,A_2)$, matching the two irreducible modules of the Lee--Yang minimal model $\mathcal M(2,5)$, and three for $(A_1,A_3)$, matching the three admissible highest-weight modules of $L_{-4/3}(\mathfrak{sl}_2)$ \cite{Creutzig:2012sd,Fredrickson:2017yka}.

In this work, we restrict the four-dimensional analysis to unpunctured surfaces. Incorporating punctures would require the insertion of surface defects wrapping $T^2$ and localized at marked points of $\Sigma_g$, which we leave for future work.

\paragraph{The Hitchin refinement.}
In Section~\ref{subsec:q-to-one-Hitchin}, we recover a known refinement of the TQFT, which we will refer to as the \emph{Hitchin refinement}, from the class $\FF$ elliptic genus in the limit
\begin{equation}
\label{eq:intro-Hitchin-limit}
 q\to1\,,\qquad Y=q^{-\nu}\,,\qquad \nu\quad\hbox{fixed}\,.
\end{equation}
After exchanging the two cycles of the torus by a modular transformation, we obtain a three-dimensional twisted index on $\Sigma_g\times S^1$ with a finite fugacity $\mathfrak t=e^{2\pi i\nu}$ for the symmetry inherited from the four-dimensional $U(1)_r$. This refinement connects the elliptic genus to the equivariant geometry of Hitchin moduli spaces and the equivariant Verlinde framework \cite{Gukov:2015sna}. For the $(A_1,A_2)$ and $(A_1,A_3)$ theories, we recover the amplitudes of the TQFTs studied in \cite{Dedushenko:2018bpp} and, at genus zero, compare them with the wild Hitchin characters of \cite{Fredrickson:2017yka}. A related one-parameter refinement of the modular data and Verlinde coefficients of the $\mathcal M(2,2k+3)$ minimal models was proposed in \cite{Kozcaz:2018usv} in connection with refined Chern--Simons theory.

A different one-parameter refinement of the 3d twisted index, to be discussed in~\cite{WIPAmbrosinoGaiottoSacchi}, has a natural interpretation in the non-unitary CFT $\CC[T]$ and, like the Hitchin refinement, arises as a limit of our elliptic refinement in $(q,y)$.

The elliptic refinement of the TQFT thus provides a common two-parameter extension of distinct one-parameter refinements with natural geometric or representation-theoretic interpretations. It would be interesting to understand whether similar structures underlie the full elliptic refinement.

The appendices review the Frobenius-algebra description of two-dimensional TQFTs and the localization formulas used in two and four dimensions, and provide an additional check of the proposed refined fusion rules.

\paragraph{Note added.}
While this work was in preparation, the papers \cite{Eghrari:2026hhq,DeMarco:2026wud} appeared, which have some overlap with Section \ref{subsec:elliptic-bethe} of the present work. Both papers develop methods for recasting the elliptic Bethe equations as polynomial equations in the context of the four-dimensional superconformal index. We have independently developed a similar strategy, focusing instead on the topologically twisted index of 4d $\mathcal{N}=2$ SCFTs, in particular Argyres--Douglas theories, and its relation to elliptically refined TQFTs. Moreover, in our setup, a specific factorization of the Bethe operators allows for a further simplification, leading directly to polynomial equations of lower degree.

\section{Elliptic genus for $(A_1,A_{2k})$ on $\Sigma_{g,n}$}
\label{sec:elliptic-genus-tqft}

\subsection{A TQFT for the elliptic genus}

A 2d $\mathcal N=(2,2)$ SCFT has two R-symmetries, $U(1)_+$ and $U(1)_-$, acting on the right- and left-moving supercharges, respectively. We denote their generators by $R_+$ and $R_-$ and the corresponding right- and left-moving conformal dimensions by $H_+$ and $H_-$. Throughout this work, we consider the elliptic genus \cite{Gadde:2013dda,Benini:2013nda,Benini:2013xpa} in the NSNS sector, defined as
\begin{equation}
\label{eq:elliptic-genus-trace}
    \mathcal I(\mathbf z;q,y)
    =\mathrm{Tr}_{\mathscr H_{\mathrm{NSNS}}}
    (-1)^F q^{H_-}
    \bar q^{H_+-\frac{R_+}{2}}
    y^{R_-}\prod_I z_I^{Q_I}\,,
\end{equation}
where $F$ is the fermion number and $Q_I$ are the Cartan generators of the flavor symmetry of the theory, with associated fugacities $z_I$. The fugacity $q=e^{2\pi i\tau}$ encodes the complex structure of the torus, while $\bar q=e^{-2\pi i\bar{\tau}}$. The index is defined with respect to a right-moving supercharge satisfying
\begin{equation}
    \{\mathcal Q,\mathcal Q^\dagger\}
       =2H_+-R_+\,.
\end{equation}
Consequently, only states satisfying the shortening condition
\begin{equation}
    H_+=\frac{R_+}{2}
\end{equation}
contribute to the trace, and the elliptic genus is independent of $\bar q$. By the state-operator correspondence, these states can equivalently be regarded as protected local operators of the theory.

The elliptic genus is invariant under continuous supersymmetry-preserving deformations that preserve the symmetries entering its definition, provided that no states can enter or leave the continuum. In particular, it can be computed using a UV Lagrangian description of the theory, whenever one is available, and is insensitive to the values of exactly marginal couplings. In Appendix~\ref{app:elliptic-genus} we review the localization formulas for the elliptic genus.

One of the central results of \cite{Rastelli:2025nyn} is that the elliptic genus of the 2d (2,2) class $\FF$ theory obtained by compactifying a 4d $\mathcal{N}=2$ SCFT $T$ on a Riemann surface $\Sigma_{g,n}$ can be computed as a correlator in a 2d TQFT $\EE[T]$. The specific class $\FF$ theory depends on the choice of punctures on the Riemann surface. From the perspective of the 2d non-unitary CFT $\CC[T]$ they correspond to insertion of local primary operators, while from the perspective of the 2d TQFT $\EE[T]$ they correspond to the insertion of topological local operators.

In the case of the $T=(A_1,A_{2k})$ Argyres--Douglas theories, the non-unitary CFT are the Virasoro minimal models $\CC[(A_1,A_{2k})]=\mathcal{M}(2,2k+3)$, which have finitely many primaries $\phi_{(s,1)}$ with $s=1,\cdots,k+1$. There will then be topological local operator $\mathcal{O}_s$ in the TQFT $\EE[(A_1,A_{2k})]$ that are in one-to-one correspondence with the Virasoro primaries
\begin{equation}
    \mathrm{puncture\,\,labelled \,\, by}\,\, \phi_{(s,1)}\leftrightarrow \text{topological local operator }\mathcal{O}_s\,.
\end{equation}

At the practical level, the TQFT structure implies that the elliptic genus for a generic Riemann surface can be built from some basic building blocks via the pair-of-pants decomposition. First, we have the trinions, namely the (2,2) theories obtained by compactifying $(A_1,A_{2k})$ on a sphere with three punctures labelled by the CFT primaries $\phi_{(r,1)}$, $\phi_{(s,1)}$ and $\phi_{(t,1)}$
\begin{equation}
    C_{r,s,t}=\FF[(A_1,A_{2k});\Sigma_{0,3};\phi_{(r,1)},\phi_{(s,1)},\phi_{(t,1)}]\,.
\end{equation}
To build a generic Riemann surface, we should glue a puncture $r$ of one trinion to a puncture $s$ of another trinion with a tube $T^{r,s}$. The tubes can be thought of as the ``inverse" theories of the trinions $C_{r,s,1}$, in the sense that their ellpitic genera are related as
\begin{equation}
    \mathcal{I}_{T^{r,s}}=\frac{\delta^{r,s}}{\mathcal{I}_{C_{r,r,1}}}\,,
    \label{eq:inverse}
\end{equation}
where the label 1 indicates the insertion of a trivial identity puncture. In \cite{Rastelli:2025nyn}, it was used the natural basis in which $T^{r,s}$ is diagonal, namely only identical punctures can be glued.

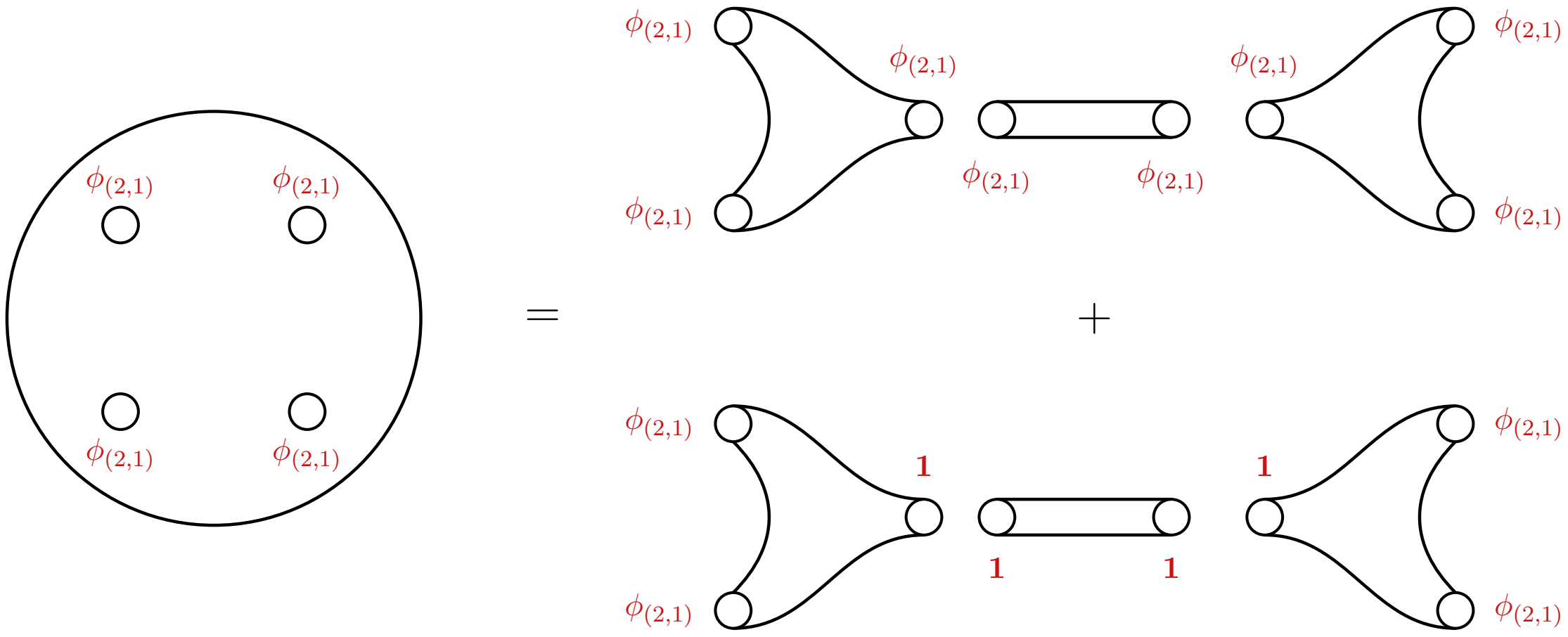
\begin{figure}[t]
\centering
\resizebox{0.95\linewidth}{!}{\begin{tikzpicture}[
    line width=1.1pt,
    line cap=round,
    line join=round,
    every node/.style={font=\small},
    punct/.style={draw, fill=white, line width=1.0pt}
]

\begin{scope}[shift={(-6.4,0)}]
    \draw (0,0) circle (2.55cm);

    \foreach \x in {-1.15,1.15}{
        \foreach \y in {-1.15,1.15}{
            \draw[punct] (\x,\y) circle (0.22cm);
        }
    }

    \node[penred] at (-1.15, 1.68) {$\phi_{(2,1)}$};
    \node[penred] at ( 1.15, 1.68) {$\phi_{(2,1)}$};
    \node[penred] at (-1.15,-1.68) {$\phi_{(2,1)}$};
    \node[penred] at ( 1.15,-1.68) {$\phi_{(2,1)}$};
\end{scope}

\node at (-2.35,0) {\Large $=$};

\foreach \row/\chlabel in {
    2.45/{\phi_{(2,1)}},
   -2.45/{\mathbf{1}}
}{
\begin{scope}[shift={(0,\row)}]

    \begin{scope}
        \coordinate (TL) at (0, 1.15);
        \coordinate (BL) at (0,-1.15);
        \coordinate (R)  at (2.35,0);

        \draw (0,1.37)
            to[out=0,in=180] (2.35,0.22);
        \draw (0,-1.37)
            to[out=0,in=180] (2.35,-0.22);
        \draw (0,0.93)
            to[out=-45,in=45,looseness=1.15] (0,-0.93);

        \draw[punct] (TL) circle (0.22cm);
        \draw[punct] (BL) circle (0.22cm);
        \draw[punct] (R)  circle (0.22cm);

        \node[penred, left=2pt]
            at (-0.25,1.15) {$\phi_{(2,1)}$};
        \node[penred, left=2pt]
            at (-0.25,-1.15) {$\phi_{(2,1)}$};
        \node[penred, above=2pt]
            at (2.35,0.28) {$\chlabel$};
    \end{scope}

    \begin{scope}[shift={(3.25,0)}]
        \coordinate (L) at (0,0);
        \coordinate (R) at (2.15,0);

        \draw (0,0.22) -- (2.15,0.22);
        \draw (0,-0.22) -- (2.15,-0.22);

        \draw[punct] (L) circle (0.22cm);
        \draw[punct] (R) circle (0.22cm);

        \node[penred, below=3pt]
            at (0,-0.24) {$\chlabel$};
        \node[penred, below=3pt]
            at (2.15,-0.24) {$\chlabel$};
    \end{scope}

    \begin{scope}[shift={(6.55,0)}]
        \coordinate (L)  at (0,0);
        \coordinate (TR) at (2.35,1.15);
        \coordinate (BR) at (2.35,-1.15);

        \draw (0,0.22)
            to[out=0,in=180] (2.35,1.37);
        \draw (0,-0.22)
            to[out=0,in=180] (2.35,-1.37);
        \draw (2.35,0.93)
            to[out=225,in=135,looseness=1.15] (2.35,-0.93);

        \draw[punct] (L)  circle (0.22cm);
        \draw[punct] (TR) circle (0.22cm);
        \draw[punct] (BR) circle (0.22cm);

        \node[penred, above=2pt]
            at (0,0.28) {$\chlabel$};
        \node[penred, right=2pt]
            at (2.60,1.15) {$\phi_{(2,1)}$};
        \node[penred, right=2pt]
            at (2.60,-1.15) {$\phi_{(2,1)}$};
    \end{scope}

\end{scope}
}

\node at (4.45,0) {\Large $+$};

\end{tikzpicture}}
\caption{Schematic illustration of the TQFT gluing formula \eqref{eq:4pt-gluing} for the $(A_1,A_2)$ theory compactified on a sphere with four $\phi_{(2,1)}$ punctures. The two contributions on the right-hand side correspond to the allowed intermediate channels, $\phi_{(2,1)}$ and the identity.}
\label{fig:4ptEGTQFT}
\end{figure}

The elliptic genus $\mathcal{I}_{g,n}$ for a generic Riemann surface $\Sigma_{g,n}$ is obtained by multiplying the elliptic genera of the building blocks and summing over the labels of the glued punctures. For example, for a four-punctured sphere with punctures labelled by $a,b,c,d$, we have
\begin{equation}
\label{eq:4pt-gluing}
    \mathcal{I}_{0,4}
    =\sum_{s=1}^{k+1}
    \mathcal{I}_{C_{a,b,s}}
    \mathcal{I}_{T^{s,s}}
    \mathcal{I}_{C_{s,c,d}}\,.
\end{equation}
Figure \ref{fig:4ptEGTQFT} illustrates this gluing formula in the simplest example, namely the $(A_1,A_2)$ theory compactified on a sphere with four punctures of type $\phi_{(2,1)}$. Our goal is to exploit this TQFT structure to derive a closed-form expression for the elliptic genus $\mathcal{I}_{g,n}$ for arbitrary genus and punctures.

It will be useful to perform a change of normalization compared to \cite{Rastelli:2025nyn} that trivializes the tubes
\begin{equation}
    \mathcal{O}_r\to \mathcal{O}_r\sqrt{\mathcal{I}_{T^{r,r}}} \,.
\end{equation}
In this basis, the TQFT correlators and the elliptic genera are related as
\begin{equation}
\label{eq:3ptTQFT}
    \langle\mathcal{O}_r \mathcal{O}_s \mathcal{O}_t\rangle= N_{r,s,t} \quad \mathrm{where} \quad N_{r,s,t}=\mathcal{I}_{C_{r,s,t}} \sqrt{\mathcal{I}_{T^{r,r}}\mathcal{I}_{T^{s,s}}\mathcal{I}_{T^{t,t}}}\,.
\end{equation}
Moreover, we can raise and lower indices
\begin{equation}
    N^{r}_{s,t}=\sum_{u=1}^{k+1}\delta^{r,u}N_{u,s,t}
\end{equation}
using the normalized tubes/2-point functions
\begin{equation}
    \langle\mathcal{O}_{r}\mathcal{O}_s\rangle= \delta_{r,s}\,.
\end{equation}

\subsection{Construction of the fusion matrix}

In order to determine the elliptic genus for a generic Riemann surface, we will exploit its TQFT structure. In the unrefined specialization $y=q^{-\frac{1}{2}}$ discussed in Appendix~\ref{app:elliptic-genus} (see \eqref{eq:EG-unrefined-chiral}), the corresponding TQFT correlator is just a number that can be computed using the same fusion rules as the $\mathcal{M}(2,2k+3)$ minimal models. The basic fusion rule is the one for $\mathcal{O}_2$, since all other primaries $\mathcal{O}_s$ can be generated recursively by repeated fusion with it
 \begin{equation}
\label{eq:GeneratingOPE}
     \mathcal{O}_2\times \mathcal{O}_s=\mathcal{O}_{s+1}+\mathcal{O}_{s-1}\,,
\end{equation}
which is supplemented by Kac identification
\begin{equation}
    \mathcal{O}_{(2k+3-s,1)}=\mathcal{O}_{(s,1)}\,.
    \label{eq:Kac}
\end{equation}
These fusion rules can be encoded in the $(k+1)\times (k+1)$ fusion matrix introduced in \eqref{eq:3ptTQFT}
\begin{equation}
    \mathcal{O}_2\times \mathcal{O}_s=\sum_{r=1}^{k+1}N^{r}_{2,s}\mathcal{O}_r\,,
\end{equation}
which from \eqref{eq:GeneratingOPE} takes the form
\begin{equation}
N_2 =
\begin{pmatrix}
0 & 1 & 0 & \cdots & 0 & 0 \\
1 & 0 & 1 & \cdots & 0 & 0 \\
0 & 1 & 0 & \ddots & 0 & 0 \\
\vdots & \vdots & \ddots & \ddots & \ddots & \vdots \\
0 & 0 & 0 & \ddots & 0 & 1 \\
0 & 0 & 0 & \cdots & 1 & 1
\end{pmatrix}\,.
\end{equation}

For generic values of its fugacities, the elliptic genus naturally provides a two-parameter $(q,y)$ refinement of these fusion rules. Working in the normalized basis $\{\mathcal{O}_s\}$, the refined fusion coefficients are given by
\begin{equation}
    N_{i,j,r}(q,y)=
    \mathcal{I}_{C_{i,j,r}}(q,y)
    \sqrt{\mathcal{I}_{T_{i,i}}(q,y)
          \mathcal{I}_{T_{j,j}}(q,y)
          \mathcal{I}_{T_{r,r}}(q,y)}\,.
    \label{eq:refinedfusioncoefficients}
\end{equation}
In particular, the refinement of the generating fusion rule \eqref{eq:GeneratingOPE} reads
\begin{equation}
\label{eq:GeneratingOPEref}
    \mathcal{O}_2\times\mathcal{O}_s
    =
    N_{2,s,s+1}(q,y)\mathcal{O}_{s+1}
    +
    N_{2,s,s-1}(q,y)\mathcal{O}_{s-1}\,,
\end{equation}
where the second term is absent for $s=1$, while for $s=k+1$ the first term is understood through the Kac identification \eqref{eq:Kac}. Accordingly, the refined fusion matrix takes the form
\begin{equation}
\label{eq:N2ref}
N_2(q,y)=
\begin{pmatrix}
0 & N_{2,1,2} & 0 & \cdots & 0\\
N_{2,1,2} & 0 & N_{2,2,3} & \ddots & \vdots\\
0 & N_{2,2,3} & 0 & \ddots & 0\\
\vdots & \ddots & \ddots & \ddots & N_{2,k,k+1}\\
0 & \cdots & 0 & N_{2,k,k+1} & N_{2,k+1,k+1}
\end{pmatrix}\,.
\end{equation}
Note that, in the normalized basis, the fusion matrix is manifestly symmetric.

We thus see that the only non-vanishing fusion coefficients involving $\mathcal{O}_2$ are, up to permutations of their indices, $N_{2,s,s+1}$ with $s=1,\ldots,k$ and $N_{2,k+1,k+1}$. Due to the Kac identification \eqref{eq:Kac}, we can write
\begin{equation}
    N_{2,k+1,k+1}=N_{2,k+1,k+2}\,.
\end{equation}
Hence, the basic building blocks that we need to determine are the refined fusion coefficients
\begin{equation}
    N_{2,s,s+1}\,,\qquad s=1,\ldots,k+1\,,
    \label{eq:buildingblocks}
\end{equation}
which, together with the known tube contributions, will allow us to compute the elliptic genus for a generic Riemann surface.

The contributions of the tubes are already known from the definition of the boundary conditions at the punctures provided in \cite{Rastelli:2025nyn}. The tubes consist of twisted chiral multiplets with specific R-charges, and their elliptic genera are given by
\begin{equation}
\label{eq:tubegenera}
    \mathcal{I}_{T_{s,s}}
    =
    \prod_{i=1}^{k-s+1}
    \mathcal I\left(-\frac{2i-1}{2k+3}\right)
    \prod_{i=k-s+2}^{k}
    \mathcal I\left(
    \min\left\{
        \frac{2i+1}{2k+3},
        \frac{2(k-i+1)}{2k+3}
    \right\}\right)\,.
\end{equation}
It thus remains to determine the elliptic genera of the relevant trinions in order to reconstruct the refined fusion coefficients via \eqref{eq:refinedfusioncoefficients}.

To this end, we follow the same strategy used in \cite{Rastelli:2025nyn} for the cases $k=1,2$:
\begin{itemize}
    \item first, we consider a known correlation function of $\mathcal{M}(2,2k+3)$;
    \item then, we reverse engineer a (2,2) GLSM whose $S^2_B$ partition function matches such correlator, so via the $2+2=4$ correspondence it can be interpreted as the compactification of $(A_1,A_{2k})$ on the corresponding Riemann surface;
    \item finally, we compute the ellpitic genus of the GLSM and use this information to extract some of the building blocks.
\end{itemize}
A systematic approach to identifying GLSMs whose sphere partition functions reproduce CFT correlators, based on the circle reduction of 3d mirror dualities, was developed in \cite{Chen:2026tzt} and applied to the more general family of $(A_{k-1},A_{N-1})$ Argyres--Douglas theories. The idea of using known CFT correlators to reverse engineer supersymmetric gauge theories has also precedents in the context of Liouville theory and 3d $\mathcal N=2$ gauge theories, see e.g.~\cite{Pasquetti:2019uop,Pasquetti:2019tix}.

For our purposes, we focus on the following known 4-point function of the minimal models (see e.g.~\cite{Gerraty:2021}):
\begin{align}
    &\langle\phi_{(2,1)}(0)\phi_{(s,1)}(z)\phi_{(2,1)}(1)\phi_{(s,1)}(\infty)\rangle\nn\\
    &\quad=\mathfrak{c}_{2,s}^{s+1}\mathfrak{c}_{2,s,s+1}|z|^{1-t-d_3}|1-z|^{1-t+d_1}\,\left|_2F_1\left(\frac{1-d_3+d_1+d_2}{2},\frac{1-d_3+d_1-d_2}{2};1-d_3;z\right)\right|^2\nn\\
    &\quad+\mathfrak{c}_{2,s}^{s-1}\mathfrak{c}_{2,s,s-1}|z|^{1-t+d_3}|1-z|^{1-t+d_1}\,\left|_2F_1\left(\frac{1+d_3+d_1+d_2}{2},\frac{1+d_3+d_1-d_2}{2};1+d_3;z\right)\right|^2\,,
    \label{eq:4pt22ss}
\end{align}
where
\begin{equation}
t=\frac{2}{2k+3}\,,\quad d_1=1-st\,,\quad d_2=1-2t\,,\quad d_3=1-st\,.
\end{equation}
Via the $2+2=4$ correspondence, we can reinterpret this as the $S^2_B$ partition function of the $(2,2)$ class $\FF$ theory obtained compactifying $(A_1,A_{2k})$ on a sphere with four punctures labelled by the chosen primaries. Since the $Z_{S^2_B}$ partition function suffers from counterterm ambiguities \cite{Jockers:2012dk,Gomis:2012wy,Gerchkovitz:2014gta}, the overall normalization of \eqref{eq:4pt22ss} is not important and we only need the following ratio of the OPE coefficients, rather than their actual value:
\begin{equation}
\label{eq:CFTrec}
    \frac{\mathfrak{c}_{2,s}^{s+1}\mathfrak{c}_{2,s,s+1}}{\mathfrak{c}_{2,s}^{s-1}\mathfrak{c}_{2,s,s-1}}
=\frac{\Gamma(1-st)\Gamma(2-st)\Gamma((s+1)t-1)\Gamma((s-1)t)}{\Gamma(st)\Gamma(st-1)\Gamma(2-(s+1)t)\Gamma(1-(s-1)t)}\,.
\end{equation}

We can find a simple GLSM description for the (2,2) theories:
\begin{table}[h!]
    \centering
    \begin{tabular}{c|c|c|c|c}
         & $\Phi_1$ & $\tilde{\Phi}_1$ & $\Phi_2$ & $\tilde{\Phi}_2$  \\
         \hline
         $U(1)_G$ & 1 & $-1$ & 1 & $-1$  \\
         $U(1)_+$ & $\frac{t}{2}$ & $\frac{t}{2}$ &$1-\frac{(2s-1)t}{2}$  & $1-\frac{3t}{2}$

    \end{tabular}
    \caption{GLSM for $\mathrm{\langle\phi_{(2,1)}\phi_{(s,1)}\phi_{(2,1)}\phi_{(s,1)}\rangle}$.}
    \label{tab:GLSMrec}
\end{table}

\noindent Here $U(1)_G$ is the gauge symmetry and $U(1)_+$ the right-moving R-symmetry, in units where the superpotential has R-charge 1. Indeed, using the localization results of \cite{Benini:2012cz,Doroud:2012xw}, one can check that the sphere-partition function of this GLSM matches the correlator \eqref{eq:4pt22ss},\footnote{To be more precisely, as already stressed in \cite{Rastelli:2025nyn}, all the fields of the GLSM need to be \emph{twisted} in order for the $S^2_B$ partition function to match the correlator, rather than $S^2_A$.} up to a prefactor that is holomorphically factorized in $z$ and accounted for by the counterterm ambiguities.

Part of this prefactor might consist of the contribution of gauge singlet chiral fields, which are essential for
\begin{itemize}
    \item writing superpotential interactions that fix the R-charges as in Table \ref{tab:GLSMrec};
    \item matching the anomalies of the 2d theory with those predicted from 4d.
\end{itemize}
Hence, these singlets are actually a crucial component in the definition of the class $\FF$ theory \cite{Rastelli:2025nyn}.

For the moment, we can be agnostic about the exact singlets that need to be added to the GLSM. The elliptic genus of the entire class $\FF$ theory associated with the correlator \eqref{eq:4pt22ss} is thus
\begin{equation}
\mathcal{I}_{\mathrm{\langle\phi_{(2,1)}\phi_{(s,1)}\phi_{(2,1)}\phi_{(s,1)}\rangle}}=F(q,y)\left[\mathcal{I}(1-st)+\mathcal{I}(1-(s-1)t)\mathcal{I}(st-1)\mathcal{I}(2-(s+1)t)\right]\,.
\label{eq:EG4pt}
\end{equation}
Here $\mathcal{I}(r)$ denotes the elliptic genus contribution of a neutral twisted chiral multiplet of R-charge $r$, defined in \eqref{eq:EG-twisted-chiral}. The factor $F(q,y)$ is the contribution of the gauge singlet fields, while the square bracket is the elliptic genus of the GLSM in Table \ref{tab:GLSMrec}, evaluated with the usual JK residue prescription using the twisted chiral contributions \eqref{eq:EG-twisted-chiral-charged}.

Using \eqref{eq:GeneratingOPEref} to determine the non-trivial fusion channels, we expect this elliptic genus to admit the following TQFT structure:
\begin{equation}
\mathcal{I}_{\mathrm{\langle\phi_{(2,1)}\phi_{(s,1)}\phi_{(2,1)}\phi_{(s,1)}\rangle}}=\left(\mathcal{I}_{C_{2,s,s+1}}\right)^2\mathcal{I}_{T_{s+1,s+1}}+\left(\mathcal{I}_{C_{2,s,s-1}}\right)^2\mathcal{I}_{T_{s-1,s-1}}\,.
\end{equation}
As discussed in Appendix~\ref{app:elliptic-genus}, the $s$-channel decomposition of the four-point function corresponds to the choice of positive-charge poles in the JK residue prescription. Following the identification of individual residue contributions with exchanged primaries in \cite{Rastelli:2025nyn}, the two terms in \eqref{eq:EG4pt} correspond respectively to the exchange of $\phi_{(s+1,1)}$ and $\phi_{(s-1,1)}$. Taking their ratio eliminates the unknown contribution of the gauge singlets and, using the reflection identity \eqref{eq:EG-reflection}, yields the recursion relation
\begin{equation}
\label{eq:Recursion}
\frac{\left(\mathcal{I}_{C_{2,s,s+1}}\right)^2\mathcal{I}_{T_{s+1,s+1}}}{\left(\mathcal{I}_{C_{2,s,s-1}}\right)^2\mathcal{I}_{T_{s-1,s-1}}}=\frac{\mathcal{I}(2-st)}{\mathcal{I}(st)\mathcal{I}(1-(s-1)t)\mathcal{I}(2-(s+1)t)}\,.
\end{equation}
The r.h.s.~of this equation could have been deduced from the r.h.s.~of \eqref{eq:CFTrec} by performing the formal substitution
\begin{equation}
\label{eq:shortcut}
\mathcal{I}(r)\leftrightarrow\frac{\Gamma(r)}{\Gamma(1-r)}\,.
\end{equation}
The two expressions indeed encode the contribution of a twisted chiral of R-charge $r$ to the elliptic genus and the $S^2_B$ partition function, respectively (see \eqref{eq:EG-twisted-chiral} for the former).

Using \eqref{eq:refinedfusioncoefficients} and the reflection identity \eqref{eq:EG-reflection}, we can recast \eqref{eq:Recursion} directly in terms of the refined fusion coefficients as
\begin{equation}
    \frac{N_{2,s,s+1}^2}{N_{2,s-1,s}^2}
    =
    \frac{\mathcal I((s-1)t)\mathcal I(2-st)}
    {\mathcal I(st)\mathcal I(2-(s+1)t)}\,,
    \qquad s=2,\ldots,k+1\,.
\end{equation}
This recursion can be easily solved by noticing that its iteration gives rise to a telescopic product. The initial condition follows from the fact that $\mathcal{O}_1/\sqrt{\mathcal{I}_{T_{1,1}}}$ is the identity of the Frobenius algebra, so that
\begin{equation}
    N_{2,1,2}^2=\mathcal{I}_{T_{1,1}}\,.
\end{equation}
We thus obtain
\begin{equation}
\label{eq:refinedN2solution}
    N_{2,s,s+1}^2=
    \frac{
    \mathcal{I}_{T_{1,1}}\mathcal I(t)\mathcal I(2-2t)
    }{
    \mathcal I(st)\mathcal I(2-(s+1)t)
    }\,.
\end{equation}

Note that the squared fusion coefficients are entirely expressed in terms of elliptic genus contributions of twisted chiral multiplets. The fusion coefficients $N_{2,s,s+1}$ themselves are then obtained by taking the square root of these expressions, with the branch chosen so that
\begin{equation}
    \left.N_{2,s,s+1}(q,y)\right|_{y=q^{-1/2}}=1\,.
\end{equation}
This ensures that the refined fusion matrix \eqref{eq:N2ref} reduces to the ordinary fusion matrix of the $\mathcal{M}(2,2k+3)$ minimal model in the unrefined limit. Having thus determined all the entries of $N_2(q,y)$, we can proceed to the computation of the elliptic genus on a generic Riemann surface.

\subsection{Solution as diagonalization problem}

We will now derive a closed form expression for the elliptic genus of the class $\FF$ theory obtained by compactifying the $(A_1,A_{2k})$ on a Riemann surface $\Sigma_{g,n}$
\begin{equation}
\label{eq:diagonal}
    \mathcal{I}_{g,n}(q,y)=\sum_{a=1}^{k+1}\Lambda_a^{g-1}(q,y)\prod_{i=1}^n\frac{n_{s_ia}(q,y)}{\sqrt{\mathcal{I}_{T_{s_i,s_i}}}}\,,
\end{equation}
where the indices $s_i\in\{1,\cdots,k+1\}$ label the types of punctures. This is a $q$, $y$ refinement of the standard Verlinde formula for semisimple 2d TQFTs, where we identify the refined S-matrix elements
\begin{equation}
\label{eq:Lambdaandn}
    \Lambda_a(q,y)=\frac{1}{S_{1a}(q,y)^2}\,,\qquad \frac{n_{sa}(q,y)}{\sqrt{\mathcal{I}_{T_{s,s}}}}=\frac{S_{sa}(q,y)}{S_{1a}(q,y)}\,.
\end{equation}
The quantities $\Lambda_a(q,y)$ and $n_{sa}(q,y)$ are determined by a diagonalization problem whose sole input is the refined fusion matrix $N_2(q,y)$, constructed in the previous subsection. Together with the tube contributions given in \eqref{eq:tubegenera}, this provides all the data required to evaluate \eqref{eq:diagonal}. In Section~\ref{subsec:q-to-one-Hitchin}, we show how the Hitchin refinement emerges from a suitable $q\to1$ limit of the handle-gluing eigenvalues for $(A_1,A_2)$.

The derivation of the formula \eqref{eq:diagonal} using the TQFT structure is analogous to the standard one for the unrefined case. It is convenient to describe the TQFT in terms of its associated commutative Frobenius algebra $A$, which we review in Appendix \ref{app:TQFT}. The underlying vector space of $A$ is spanned by the topological local operators $\{\mathcal{O}_s\}_{s=1}^{k+1}$, with multiplication determined by the refined fusion coefficients $N_{r,s}^{\ell}$. The refined fusion rules imply that, for generic values of the fugacities, all the $\mathcal{O}_s$ can be expressed as polynomials in $\mathcal{O}_2$. Hence, the set
\begin{equation}
    \mathcal{A}=\{\mathbf{1}_A,\mathcal{O}_2,\ldots,(\mathcal{O}_2)^k\}
\end{equation}
forms a basis of $A$. The fusion matrices $\{N_i\}_{i=1}^{k+1}$ furnish the regular representation of $A$, obtained by considering the action of $A$ on itself by multiplication,
\begin{equation}
    \pi:A\to\mathrm{End}(A)\simeq\mathrm{End}(\mathbb{C}^{k+1})\,,
    \qquad
    \pi(\mathcal{O}_i)=N_i\,,
\end{equation}
where
\begin{equation}
    \pi(\mathcal{O}_i)\ket{\mathcal{O}_j}
    =\sum_{\ell=1}^{k+1}N_{ij}^{\ell}\ket{\mathcal{O}_\ell}\,.
\end{equation}

Since $(\mathcal{O}_2)^{k+1}$ is a linear combination of lower powers of $\mathcal{O}_2$, there exists a monic polynomial of degree $k+1$
\begin{equation}
p(n)=n^{k+1}+a_kn^k+\cdots+a_1n+a_0\,,
\end{equation}
such that $p(\mathcal{O}_2)=0$. Via the regular representation $\pi$, we obtain the corresponding matrix relation
\begin{equation}
p(\mathcal{O}_2)=0\quad\xrightarrow[]{\pi}\quad p(N_2)=0\,.
\end{equation}
Since the elements of $\mathcal{A}$ are linearly independent and the regular representation is faithful, no polynomial of lower degree can annihilate $N_2$. Consequently, by the Cayley--Hamilton theorem, $p(n)$ coincides with the characteristic polynomial of $N_2$
\begin{equation}
\label{eq:moniceq}
p(n)=\det(nI_{k+1}-N_2)\,.
\end{equation}

Let us denote the roots of $p(n)$ by
\begin{equation}
n_a(q,y)\,,\quad a=1,\ldots,k+1\,,\quad \text{such that}\quad p(n_a)=0\,.
\end{equation}
They are the eigenvalues of $N_2$. Let us introduce the following elements of $A$:
\begin{equation}
\label{eq:Frobenius}
\epsilon_a=\prod_{b\neq a}\frac{\mathcal{O}_2-n_b\mathbf{1}_A}{n_a-n_b}
=\frac{1}{p'(n_a)}\prod_{b\neq a}\left(\mathcal{O}_2-n_b\mathbf{1}_A\right)\in A\,.
\end{equation}
One can check that they satisfy
\begin{equation}
\label{eq:projector}
\mathcal{O}_2\epsilon_a=n_a\epsilon_a\,,
\qquad
\epsilon_a\epsilon_b=\delta_{ab}\epsilon_b
\quad (\mathrm{no\ summation})\,,\qquad
\sum_{a=1}^{k+1}\epsilon_a=\mathbf 1_A\,.
\end{equation}
The first relation implies that the $\epsilon_a$ are eigenvectors of $N_2$ when $A$ is viewed as a module over itself via the regular representation. The second relation shows that they are mutually orthogonal idempotents of $A$. Their images $\pi(\epsilon_a)$ under the regular representation are the spectral projectors onto the corresponding eigenspaces of $N_2$. The set $\left\{\epsilon_a\right\}_{a=1}^{k+1}$ is commonly referred to as the Frobenius basis. The change of basis matrices $n_{ai}$, defined by
\begin{equation}
    \mathcal{O}_i=\sum_{a=1}^{k+1}n_{ia}(q,y)\, \epsilon_a\,,
    \label{eq:Oibasis}
\end{equation}
are therefore what appear in the general formula \eqref{eq:diagonal}.

It remains to understand the $\Lambda_a(q,y)$. These are defined as the eigenvalues of the handle-gluing operator $H$, which we review in Appendix \ref{app:TQFT},
\begin{equation}
    H=\sum_{i,j=1}^{k+1}\mathsf{G}^{ij}e_ie_j\in A\,,
\end{equation}
where $\mathsf{G}^{ij}$ is the inverse of the non-degenerate bilinear form of the Frobenius algebra
\begin{equation}
    \mathsf{G}_{ij}=\langle e_i e_j\rangle_{S^2}\,,\qquad \sum_{j=1}^{k+1}\mathsf{G}^{ij}\mathsf{G}_{jk}=\delta^i_k\,.
\end{equation}
As the name suggests, the role of $H$ is to add handles to a TQFT correlator. Specifically, a generic genus $g$ correlator can be written as
\begin{equation}
    \langle \mathcal{O}_{s_1}\dots\mathcal{O}_{s_n}\rangle_{\Sigma_g}=\langle H^g\mathcal{O}_{s_1}\dots\mathcal{O}_{s_n}\rangle_{S^2}\,.
    \label{eq:HTQFTcorr}
\end{equation}
Under the algebra representation $\pi$, the handle-gluing operator is realized by the matrix
\begin{equation}
   h=\pi(H)= \sum_{i,j=1}^{k+1} \mathsf{G}^{ij} \pi(e_i)\pi(e_j)\,.
\end{equation}
In the $\{\mathcal{O}_s\}$ basis, all the tubes are trivialized, and so
\begin{equation}
    H=\sum_{s=1}^{k+1}\left(\mathcal{O}_s\right)^2 \quad\xrightarrow[]{\pi} \quad h=\sum_{s=1}^{k+1}\left(N_s\right)^2
\end{equation}
or equivalently
\begin{equation}
    {h}_{ij}= \mathrm{Tr}\left(N_i N_j\right)\,.
\end{equation}
On the other hand, in the Frobenius basis we have
\begin{equation}
    H=\sum_{a,b=1}^{k+1} \mathsf{G}_F^{ab} \epsilon_a\epsilon_b=\sum_{a=1}^{k+1} \mathsf{G}_F^{aa} \epsilon_a
\end{equation}
where the subscript $F$ indicates that the pairing is evaluated in the Frobenius basis and we have used \eqref{eq:projector}. Moreover, again using \eqref{eq:projector},
\begin{equation}
    H\epsilon_b=\sum_{a=1}^{k+1} \mathsf{G}_F^{aa} \epsilon_a\epsilon_b=\mathsf{G}_F^{bb}\epsilon_b\,.
    \label{eq:Heigen}
\end{equation}
This tells us that the elements of the Frobenius basis $\epsilon_a$ are not only eigenvectors of $\mathcal{O}_2$, but also of $H$, and that the eigenvalues we are looking for are the diagonal elements of the inverse Frobenius pairing
\begin{equation}
    \Lambda_a=\mathsf{G}_F^{aa}\,.
\end{equation}
To determine these eigenvalues, we observe that the Frobenius pairing is diagonal in the basis of idempotents,
\begin{equation}
\label{eq:Frobeniusnorm}
(\mathsf{G}_F)_{ab}=\langle\epsilon_a\epsilon_b\rangle_{S^2}
=\delta_{ab}\langle\epsilon_a\rangle_{S^2}\,.
\end{equation}
Hence, the eigenvalues of the handle-gluing operator are given by the inverse of the sphere one-point functions of the idempotents,
\begin{equation}
\Lambda_a=\frac{1}{\langle\epsilon_a\rangle_{S^2}}\,.
\end{equation}

Using the properties of the TQFT that we have just discussed, we can now recover the general expression \eqref{eq:diagonal} for the elliptic genus
\begin{align}
    \mathcal{I}_{g,n}&=\left(\prod_{i=1}^n\frac{1}{\sqrt{\mathcal{I}_{T_{s_i,s_i}}}}\right)\langle \mathcal{O}_{s_1}\dots\mathcal{O}_{s_n}\rangle_{\Sigma_g}=\left(\prod_{i=1}^n\frac{1}{\sqrt{\mathcal{I}_{T_{s_i,s_i}}}}\right)\langle H^g\mathcal{O}_{s_1}\dots\mathcal{O}_{s_n}\rangle_{S^2}\nn\\
    &=\sum_{a=1}^{k+1}\Lambda_a^g\left(\prod_{i=1}^n\frac{n_{s_ia}}{\sqrt{\mathcal{I}_{T_{s_i,s_i}}}}\right)\langle\epsilon_a\rangle_{S^2}=\sum_{a=1}^{k+1}\Lambda_a^{g-1}\prod_{i=1}^n\frac{n_{s_ia}}{\sqrt{\mathcal{I}_{T_{s_i,s_i}}}}\,.
\end{align}

We still need to calculate the sphere one-point functions of the Frobenius basis elements. Let
\begin{equation}
    P_a:=\pi(\epsilon_a)
    =\frac{1}{p'(n_a)}\prod_{b\neq a}(N_2-n_bI_{k+1})
\end{equation}
be the spectral projector onto the eigenspace of $N_2$ with eigenvalue $n_a$. Recalling that the unit of the algebra in the normalized basis is $\mathbf{1}_A=\mathcal{O}_1/\sqrt{\mathcal{I}_{T_{1,1}}}$, we can express
\begin{equation}
    \epsilon_a=\pi(\epsilon_a)\mathbf{1}_A
    =\frac{1}{\sqrt{\mathcal{I}_{T_{1,1}}}}\sum_{s=1}^{k+1}(P_a)_{s1}\mathcal{O}_s\,.
\end{equation}
Since $\langle\mathcal{O}_s\rangle_{S^2}=\delta_{s,1}/\sqrt{\mathcal{I}_{T_{1,1}}}$, it follows that
\begin{equation}
    \langle\epsilon_a\rangle_{S^2}
    =\frac{(P_a)_{11}}{\mathcal{I}_{T_{1,1}}}
    =\frac{\mathrm{adj}(n_aI_{k+1}-N_2)_{11}}{\mathcal{I}_{T_{1,1}}p'(n_a)}\,.
\end{equation}
Introducing $p^{(m)}(n)$ as the determinant of the matrix $nI_{k+1}-N_2$ with the first $m$ rows and columns deleted, we finally obtain
\begin{equation}
\label{eq:Lambda-p}
    \Lambda_a(q,y)=\frac{\mathcal{I}_{T_{1,1}}p'(n_a)}{p^{(1)}(n_a)}\,.
\end{equation}
Remember that the matrix $N_2$ only contain non-zero entries along the first super-diagonal and sub-diagonal, together with a single non-zero entry on the diagonal at $(N_2)^{k+1}_{k+1}$. Therefore, $p^{(m)}$ follows the recursive formula
\begin{equation}
\label{eq:recurrence}
    p^{(m)}(n)=n p^{(m+1)}(n)- N_{2,m+1,m+2}^2 p^{(m+2)}(n)\,,
\end{equation}
with the initial condition
\begin{equation}
    p^{(k)}(n)=n-N_{2,k+1,k+1},\,\quad p^{(k+1)}=1\,.
\end{equation}

The same recursion also allows us to reconstruct the change of basis coefficients $n_{ia}$. Indeed, exploiting the tridiagonal structure of $N_2$, the matrix elements of the spectral projector $P_a$ can be expressed as
\begin{equation}
    (P_a)_{i1}
    =
    \frac{p^{(i)}(n_a)}{p'(n_a)}
    \prod_{\ell=1}^{i-1} N_{2,\ell,\ell+1}\,.
\end{equation}
Consequently, the expansion of the idempotents in the $\{\mathcal{O}_i\}$ basis reads
\begin{equation}
    \epsilon_a
    =
    \frac{1}{\sqrt{\mathcal{I}_{T_{1,1}}}\,p'(n_a)}
    \sum_{i=1}^{k+1}
    p^{(i)}(n_a)
    \prod_{\ell=1}^{i-1} N_{2,\ell,\ell+1}
    \mathcal{O}_i\,.
\end{equation}

By virtue of \eqref{eq:Frobeniusnorm}, the rescaled idempotents $\widehat{\epsilon}_a:=\sqrt{\Lambda_a}\epsilon_a$ form an orthonormal basis with respect to the Frobenius pairing, just like the $\{\mathcal{O}_i\}$ basis. The change of basis matrix $U$, defined by
\begin{equation}
    \widehat{\epsilon}_a
    =\sum_{i=1}^{k+1}U_{ia}\mathcal{O}_i\,,
\end{equation}
is therefore complex orthogonal, $U^{-1}=U^T$, and its entries are given by
\begin{equation}
\label{eq:SMatrix}
    U_{ia}
    =
    \frac{\sqrt{\Lambda_a}}
    {\sqrt{\mathcal{I}_{T_{1,1}}}\,p'(n_a)}
    p^{(i)}(n_a)
    \prod_{\ell=1}^{i-1}N_{2,\ell,\ell+1}\,.
\end{equation}
Inverting the change of basis and comparing with \eqref{eq:Oibasis}, we obtain
\begin{equation}
    n_{ia}
    =\sqrt{\Lambda_a}U_{ia}
    =
    \sqrt{\mathcal{I}_{T_{1,1}}}\,
    \frac{p^{(i)}(n_a)}{p^{(1)}(n_a)}
    \prod_{\ell=1}^{i-1}N_{2,\ell,\ell+1}\,,
\end{equation}
where we have used \eqref{eq:Lambda-p}. The refined $S$-matrix elements defined in \eqref{eq:Lambdaandn} are thus given by
\begin{equation}
    S_{ia}
    =\frac{U_{ia}}{\sqrt{\mathcal{I}_{T_{i,i}}}}\,.
\end{equation}
Together with \eqref{eq:Lambda-p}, this completely determines the refined Verlinde formula \eqref{eq:diagonal} in terms of the roots of the characteristic polynomial of $N_2$.

We thus see that the computation of the elliptic genus ultimately boils down to solving the recursion \eqref{eq:recurrence}, which can be regarded as a $q$-deformation of the recursion relation defining the Rogers polynomials. At the unrefined specialization $y=q^{-1/2}$, the recursion reduces to that of the Chebyshev polynomials of the third kind, and \eqref{eq:Lambda-p} and \eqref{eq:SMatrix} reproduce the modular $S$-matrix of the $\mathcal{M}(2,2k+3)$ minimal model, up to a choice of signs and a relabeling of its columns. At leading order in the expansion in $q$ at fixed $Y$, the recursion reduces to that of the Rogers polynomials themselves. For generic values of the fugacities $q$ and $y$, however, a closed-form solution is, to our knowledge, not available, and it would be very interesting to find one. In the next subsection, we will use the solution in terms of Rogers polynomials as a starting point to solve the recursion order by order in $q$, thereby obtaining a perturbative expansion of the elliptic genus.

\subsection{Perturbative expansion and checks from the 4d spectrum}
\label{subsec:perturbative}

Although the general expression \eqref{eq:diagonal} for the elliptic genus is somewhat implicit, as it requires solving the characteristic equation of the matrix $N_2(q,y)$, it can be used to compute the elliptic genus perturbatively in $q$. As we will show below, the diagonalization problem can be solved analytically at leading order, while higher-order corrections can be determined systematically. We will then illustrate this procedure for the $(A_1,A_6)$ Argyres--Douglas theory and compare the resulting elliptic genera with predictions based on the protected operator spectrum of the parent 4d SCFT, extending the checks performed in \cite{Rastelli:2025nyn} for the $(A_1,A_2)$ and $(A_1,A_4)$ theories.

\paragraph{Perturbative solution of the diagonalization problem.}

Rather than expanding in $q$ at fixed $y$, it is convenient to perform the expansion at fixed
\begin{equation}
\label{eq:EG-Y}
    Y=q^{\frac{1}{2}}y^{-1}\,.
\end{equation}
Indeed, in terms of this variable, the contribution of a twisted chiral multiplet of R-charge $r$, given by \eqref{eq:EG-twisted-chiral-Y}, admits a simple expansion in integer powers of $q$,
\begin{equation}
\label{eq:chiral-q-expansion}
    \mathcal{I}(r)
    =\frac{\theta(Y^{1-r};q)}{\theta(Y^r;q)}
    =\frac{1-Y^{1-r}}{1-Y^r}
    \left[1+q\left(Y^r+Y^{-r}-Y^{1-r}-Y^{r-1}\right)
    +O(q^2)\right]\,.
\end{equation}
Consequently, the entries of $N_2$ and the coefficients of its characteristic polynomial can also be expanded perturbatively in $q$.

For convenience, let us denote the non-vanishing entries of $N_2$ by
\begin{equation}
    b_m(q,Y)=N_{2,m,m+1}(q,Y)\,,
    \qquad m=1,\ldots,k+1\,,
\end{equation}
where the Kac identification \eqref{eq:Kac} is understood for $m=k+1$, so that $b_{k+1}=N_{2,k+1,k+1}$. The recursion relation \eqref{eq:Recursion}, expressed in terms of the normalized fusion coefficients, reads
\begin{equation}
    \frac{b_m^2}{b_{m-1}^2}
    =\frac{\mathcal{I}(2-mt)}
    {\mathcal{I}(mt)\mathcal{I}(1-(m-1)t)\mathcal{I}(2-(m+1)t)}\,,
    \qquad m=2,\ldots,k+1\,.
\end{equation}
Iterating this relation, using $b_1^2=\mathcal{I}_{T^{1,1}}$ and the known ratio of the tube contributions $\mathcal{I}_{T^{2,2}}/\mathcal{I}_{T^{1,1}} =\mathcal{I}(t)\mathcal{I}(2-2t)$, we obtain
\begin{equation}
\label{eq:bm-closed}
    b_m^2=\frac{\mathcal{I}_{T^{2,2}}}
    {\mathcal{I}(mt)\mathcal{I}(2-(m+1)t)}\,.
\end{equation}
In particular, at leading order in the $q$-expansion,
\begin{equation}
\label{eq:N2-leading-q}
    \left.b_m^2\right|_{q=0}
    =\left.\mathcal{I}_{T^{2,2}}\right|_{q=0}
    \frac{(1-Y^{mt})(1-Y^{2-(m+1)t})}
    {(1-Y^{1-mt})(1-Y^{(m+1)t-1})}\,.
\end{equation}

Interestingly, the coefficients appearing in \eqref{eq:N2-leading-q} are closely related to those of the three-term recurrence relation satisfied by the continuous $q$-ultraspherical polynomials, also known as Rogers polynomials. To make this connection manifest, we introduce
\begin{equation}
    \mathfrak{p}=Y^{t-1}\,,\qquad
    \mathfrak{q}=Y^t\,,\qquad
    \kappa^2=Y^{1-t}\left.\mathcal{I}_{T^{2,2}}\right|_{q=0}\,.
\end{equation}
We can then rewrite \eqref{eq:N2-leading-q} as
\begin{equation}
\label{eq:N2-Rogers}
    \left.b_m^2\right|_{q=0}
    =\kappa^2\frac{(1-\mathfrak{q}^m)
    (1-\mathfrak{p}^2\mathfrak{q}^{m-1})}
    {(1-\mathfrak{p}\mathfrak{q}^{m-1})
    (1-\mathfrak{p}\mathfrak{q}^m)}\,.
\end{equation}
Recall that the Rogers polynomials $C_m(x;\mathfrak{p}|\mathfrak{q})$ satisfy the recurrence relation
\begin{equation}
\label{eq:Rogers}
    2x(1-\mathfrak{p}\mathfrak{q}^m)
    C_m(x;\mathfrak{p}|\mathfrak{q})=(1-\mathfrak{q}^{m+1})C_{m+1}(x;\mathfrak{p}|\mathfrak{q})
    +(1-\mathfrak{p}^2\mathfrak{q}^{m-1})C_{m-1}(x;\mathfrak{p}|\mathfrak{q})\,,
\end{equation}
with $C_0=1$ and $C_{-1}=0$. It is useful to introduce their monic normalization
\begin{equation}
    \widetilde{C}_m(x;\mathfrak{p}|\mathfrak{q})
    =\frac{(\mathfrak{q};\mathfrak{q})_m}
    {2^m(\mathfrak{p};\mathfrak{q})_m}
    C_m(x;\mathfrak{p}|\mathfrak{q})\,,
\end{equation}
where $(a;\mathfrak{q})_m=\prod_{k=0}^{m-1}(1-a\mathfrak{q}^k)$ denotes the $\mathfrak{q}$-Pochhammer symbol. In this normalization, the recurrence relation becomes
\begin{equation}
    \widetilde{C}_{m+1}(x;\mathfrak{p}|\mathfrak{q})=x\widetilde{C}_m(x;\mathfrak{p}|\mathfrak{q})-\frac{(1-\mathfrak{q}^m)(1-\mathfrak{p}^2\mathfrak{q}^{m-1})}
    {4(1-\mathfrak{p}\mathfrak{q}^{m-1})(1-\mathfrak{p}\mathfrak{q}^m)}
    \widetilde{C}_{m-1}(x;\mathfrak{p}|\mathfrak{q})\,.
\end{equation}
Comparing with \eqref{eq:N2-Rogers}, we see that, upon rescaling the argument as $x=n/(2\kappa)$, this is precisely the recurrence relation for the characteristic polynomials of a tridiagonal matrix with vanishing diagonal entries and off-diagonal entries $b_m|_{q=0}$.

Our matrix $N_2$, however, has a single non-vanishing diagonal entry, as a consequence of the Kac identification. To relate its characteristic polynomial to the Rogers polynomials, we undo the Kac identification by means of a folding construction \cite{Pearce:2025aqh}. Specifically, we introduce a $(2k+2)\times(2k+2)$ symmetric tridiagonal matrix $\mathcal{D}N_2$ with vanishing diagonal entries and
\begin{equation}
    (\mathcal{D}N_2)_{m,m+1}=(\mathcal{D}N_2)_{m+1,m}
    =b_{\min\{m,2k+2-m\}}\,,\qquad m=1,\ldots,2k+1\,.
\end{equation}
For example, for $k=3$ this matrix takes the form
\begin{equation}
    \mathcal{D}N_2=
    \begin{pmatrix}
        0&b_1&0&0&0&0&0&0\\
        b_1&0&b_2&0&0&0&0&0\\
        0&b_2&0&b_3&0&0&0&0\\
        0&0&b_3&0&b_4&0&0&0\\
        0&0&0&b_4&0&b_3&0&0\\
        0&0&0&0&b_3&0&b_2&0\\
        0&0&0&0&0&b_2&0&b_1\\
        0&0&0&0&0&0&b_1&0
    \end{pmatrix}\,.
\end{equation}
Let $C$ denote the reflection operator
\begin{equation}
    C\hat{e}_m=\hat{e}_{2k+3-m}\,,
\end{equation}
where $\hat{e}_m$ are the standard basis vectors of $\mathbb{C}^{2k+2}$. By construction, $\mathcal{D}N_2$ commutes with $C$ and hence preserves the two subspaces spanned by the even and odd vectors
\begin{equation}
    v_{\pm,a}=(I_{2k+2}\pm C)\hat{e}_a\,,
    \qquad a=1,\ldots,k+1\,.
\end{equation}
The restriction of $\mathcal{D}N_2$ to the even subspace is precisely $N_2$, while its restriction to the odd subspace differs from $N_2$ only by the sign of its last diagonal entry and is thus similar to $-N_2$. Consequently, the characteristic polynomial of the doubled matrix factorizes as
\begin{equation}
\label{eq:doubled-characteristic}
    \det(nI_{2k+2}-\mathcal{D}N_2)=(-1)^{k+1}p(n)p(-n)\,,
\end{equation}
where $p(n)=\det(nI_{k+1}-N_2)$ is the monic characteristic polynomial introduced in \eqref{eq:moniceq}.

At $q=0$, the expression on the r.h.s.\ of \eqref{eq:N2-Rogers}, extended to $m=1,\ldots,2k+1$, is invariant under $m\to 2k+2-m$. Hence, the characteristic polynomial of the doubled matrix is determined by the same recurrence relation as the monic Rogers polynomials, and we obtain
\begin{equation}
\label{eq:characteristic-Rogers}
    (-1)^{k+1}p(n)p(-n)
    =(2\kappa)^{2k+2}\widetilde{C}_{2k+2}
    \left(\frac{n}{2\kappa};\mathfrak{p}|\mathfrak{q}\right)+O(q)\,.
\end{equation}
A remarkable simplification now occurs due to the particular values of $\mathfrak{p}$ and $\mathfrak{q}$ relevant to our problem. Recall that, writing $x=\frac{1}{2}(z+z^{-1})$, the Rogers polynomials admit the explicit expression
\begin{equation}
    C_\alpha(x;\mathfrak{p}|\mathfrak{q})
    =\sum_{\ell=0}^{\alpha}
    \frac{(\mathfrak{p};\mathfrak{q})_{\alpha-\ell}
    (\mathfrak{p};\mathfrak{q})_\ell}
    {(\mathfrak{q};\mathfrak{q})_{\alpha-\ell}
    (\mathfrak{q};\mathfrak{q})_\ell}z^{\alpha-2\ell}\,.
\end{equation}
When $\mathfrak{p}^2\mathfrak{q}^{\alpha-1}=1$, this expression factorizes by virtue of the $\mathfrak{q}$-binomial theorem,
\begin{equation}
\label{eq:Rogers-factorization}
    C_\alpha(x;\mathfrak{p}|\mathfrak{q})
    =\frac{(\mathfrak{p};\mathfrak{q})_\alpha}
    {(\mathfrak{q};\mathfrak{q})_\alpha}
    z^\alpha(\mathfrak{p}z^{-2};\mathfrak{q})_\alpha\,.
\end{equation}
For our choice of parameters, using $t=2/(2k+3)$, the condition
\begin{equation}
    \mathfrak{p}^2\mathfrak{q}^{\alpha-1}
    =Y^{(\alpha+1)t-2}=1
\end{equation}
is satisfied precisely for $\alpha=2k+2$. The zeros of the polynomial appearing on the r.h.s.\ of \eqref{eq:characteristic-Rogers} can therefore be read off from
\begin{equation}
    z^2=\mathfrak{p}\mathfrak{q}^\ell\,,
    \qquad \ell=0,\ldots,2k+1\,,\qquad n=\kappa(z+z^{-1})\,.
\end{equation}
Introducing $X=Y^{1/(2k+3)}$, we find that the eigenvalues of the doubled matrix at $q=0$ are
\begin{equation}
    \pm\sqrt{\left.\mathcal{I}_{T^{2,2}}\right|_{q=0}}
    \left(X^{a-1}+X^{2k+2-a}\right)\,,
    \qquad a=1,\ldots,k+1\,.
\end{equation}
To identify which of these eigenvalues belong to $N_2$, we use $\mathrm{Tr}(N_2)=b_{k+1}$. From \eqref{eq:N2-leading-q}, we have
\begin{equation}
    \left.b_{k+1}\right|_{q=0}
    =\sqrt{\left.\mathcal{I}_{T^{2,2}}\right|_{q=0}}
    \frac{1-X^{2k+2}}{1-X}\,,
\end{equation}
where the sign fixes the square-root convention. For real $0<X<1$, matching the trace selects the positive sign for each eigenvalue, after factoring out the common square root. By analytic continuation, we thus obtain the eigenvalues of $N_2$ at leading order in $q$ for generic values of the fugacity $Y$,
\begin{equation}
\label{eq:eigenvalues-leading-q}
    n_a(q,Y)=
    \sqrt{\left.\mathcal{I}_{T^{2,2}}\right|_{q=0}}
    \left(X^{a-1}+X^{2k+2-a}\right)+O(q)\,,
    \qquad a=1,\ldots,k+1\,.
\end{equation}

Having determined the eigenvalues of $N_2$ at leading order, we can now solve the characteristic equation perturbatively in $q$. At fixed $Y$, the entries of $N_2$ and hence the coefficients of its characteristic polynomial are analytic in $q$ around $q=0$ for generic $Y$. Moreover, since the roots at $q=0$ are distinct, the implicit function theorem guarantees that the eigenvalues are themselves analytic in $q$. We can therefore expand in integer powers of $q$,
\begin{equation}
    p(n;q,Y)=p_0(n;Y)+qp_1(n;Y)+O(q^2)\,,
    \qquad
    n_a=n_a^{(0)}+qn_a^{(1)}+O(q^2)\,.
\end{equation}
The coefficients of the characteristic polynomial are computed using \eqref{eq:recurrence} and \eqref{eq:chiral-q-expansion}. Expanding the characteristic equation $p(n_a)=0$ at first order yields
\begin{equation}
    n_a^{(1)}=-\frac{p_1(n_a^{(0)})}{p_0'(n_a^{(0)})}\,.
\end{equation}
Higher-order corrections can be obtained recursively by expanding the characteristic equation to the desired order in $q$. Substituting the resulting expansion of $n_a$ into \eqref{eq:Lambda-p}, we can similarly determine the expansion of the handle-gluing eigenvalues,
\begin{equation}
    \Lambda_a(q,Y)=\Lambda_a^{(0)}(Y)+q\Lambda_a^{(1)}(Y)+O(q^2)\,.
\end{equation}
The puncture insertion factors can likewise be determined order by order in $q$. Let $v_a$ be an eigenvector of $N_2$ with eigenvalue $n_a$. The change of basis coefficients introduced in \eqref{eq:Oibasis} are given by
\begin{equation}
    n_{sa}
    =\sqrt{\mathcal{I}_{T^{1,1}}}
    \frac{(v_a)_s}{(v_a)_1}\,,
\end{equation}
where the normalization follows from $\mathcal{O}_1=\sqrt{\mathcal{I}_{T^{1,1}}}\,\mathbf{1}_A$. Using the tridiagonal structure of $N_2$, we can express these coefficients directly in terms of the minors of its characteristic matrix,
\begin{equation}
    n_{sa}(q,Y)
    =
    \sqrt{\mathcal{I}_{T^{1,1}}}
    \left(\prod_{m=1}^{s-1}b_m\right)
    \frac{p^{(s)}(n_a)}{p^{(1)}(n_a)}\,.
    \label{eq:puncture-factors}
\end{equation}
The insertion factors for the original, unnormalized punctures are then obtained by dividing by $\sqrt{\mathcal{I}_{T^{s,s}}}$.

Thus, both the handle-gluing eigenvalues and the puncture insertion factors are determined in terms of the roots $n_a$ and the polynomials $p^{(m)}$. Although we do not have explicit expressions for the roots at generic $q$, the procedure described above allows us to compute the elliptic genus \eqref{eq:diagonal} perturbatively to any desired order in $q$. We will next present some explicit results that can be achieved in this way for the case of $(A_1,A_6)$.

\paragraph{The $(A_1,A_6)$ elliptic genus.}

Let us illustrate the perturbative approach for the $(A_1,A_6)$ Argyres--Douglas theory by computing the complete elliptic genus on closed Riemann surfaces up to first order in $q$, keeping the dependence on $Y$ exact.

At leading order, substituting \eqref{eq:eigenvalues-leading-q} into \eqref{eq:Lambda-p}, we find the following handle-gluing eigenvalues,
\begin{align}
\label{eq:L0}
    \Lambda_1^{(0)}&=(1-X)(1-X^3)(1-X^5)
    (1-X^{10})(1-X^{12})(1-X^{14})\,,\nn\\
    \Lambda_2^{(0)}&=-X^5(1-X)(1-X^2)(1-X^3)
    (1-X^7)(1-X^{10})(1-X^{12})\,,\nn\\
    \Lambda_3^{(0)}&=X^8(1-X)(1-X^2)(1-X^4)
    (1-X^5)(1-X^7)(1-X^{10})\,,\nn\\
    \Lambda_4^{(0)}&=-X^9(1-X^2)(1-X^3)(1-X^4)
    (1-X^5)(1-X^6)(1-X^7)\,,
\end{align}
where $X=Y^{1/9}$.

For closed Riemann surfaces, it is particularly convenient to exploit the fact that the eigenvalues of the matrix $h=\pi(H)$ are precisely the $\Lambda_a$. The general formula \eqref{eq:diagonal} can therefore be rewritten as
\begin{equation}
    \mathcal{I}_{g,0}(q,Y)=\sum_{a=1}^{k+1}\Lambda_a^{g-1}
    =\mathrm{Tr}(h^{g-1})\,.
\end{equation}
This allows us to compute the elliptic genus directly, without having to determine the higher-order corrections to the individual eigenvalues. In the case at hand, the refined fusion rules yield
\begin{align}
    N_1&=b_1 I_4\,,\nn\\
    N_3&=\frac{N_2^2-b_1^2 I_4}{b_2}\,,\nn\\
    N_4&=\frac{N_2^3-(b_1^2+b_2^2)N_2}{b_2b_3}\,.
\end{align}
It follows that the matrix representing the handle-gluing operator takes the form
\begin{equation}
    h=b_1^2I_4+N_2^2
    +\frac{(N_2^2-b_1^2I_4)^2}{b_2^2}
    +\frac{\left(N_2^3-(b_1^2+b_2^2)N_2\right)^2}{b_2^2b_3^2}\,.
\end{equation}
Expanding $h=h^{(0)}+qh^{(1)}+O(q^2)$ and using the cyclicity of the trace, we obtain for $g>1$
\begin{equation}
\label{eq:EG-A1A6-first-order}
    \mathcal{I}_{g,0}(q,Y)
    =\mathrm{Tr}\left((h^{(0)})^{g-1}\right)
    +q(g-1)\mathrm{Tr}\left((h^{(0)})^{g-2}h^{(1)}\right)+O(q^2)\,.
\end{equation}
All the entries of these matrices are determined explicitly by \eqref{eq:chiral-q-expansion} and \eqref{eq:bm-closed}, with
\begin{equation}
    \mathcal{I}_{T^{2,2}}
    =\mathcal{I}\left(-\frac{1}{9}\right)
    \mathcal{I}\left(-\frac{1}{3}\right)
    \mathcal{I}\left(\frac{2}{9}\right)\,.
\end{equation}

To present the full result in a compact form, we define
\begin{equation}
    f_j(q,X)=X^j-X^{9-j}
    +q\left(X^j+X^{-j}-X^{9-j}-X^{j-9}\right)\,.
\end{equation}
Then \eqref{eq:chiral-q-expansion} can be written as
\begin{equation}
    \mathcal{I}\left(\frac{j}{9}\right)
    =\mathrm{PE}\left[f_j(q,X)\right]+O(q^2)\,,
\end{equation}
where $\mathrm{PE}$ denotes the plethystic exponential and factors involving negative powers of $X$ at order $q^0$ are understood by meromorphic continuation.

As an illustration, for $g=2$ we have $\mathcal{I}_{2,0}=\mathrm{Tr}(h)=\sum_{r,s,t=1}^4 N_{r,s,t}^2$. Grouping the non-vanishing contributions according to the corresponding trinions, we find
\begin{align}
\label{eq:EG-A1A6-genus2}
    \mathcal{I}_{2,0}(q,Y)
    &=10\,\mathrm{PE}[f_{-5}+f_{-3}+f_{-1}]
    +3\,\mathrm{PE}[2f_{-3}+f_{-1}+f_2-f_4]\nn\\
    &\quad+6\,\mathrm{PE}[f_{-3}+2f_{-1}+f_2+f_3]
    +3\,\mathrm{PE}[f_{-3}+f_{-1}+2f_1+f_2]\nn\\
    &\quad+\mathrm{PE}[3f_{-1}+3f_2-3f_4]
    +3\,\mathrm{PE}[2f_{-1}+2f_1+f_2+f_3+f_4]\nn\\
    &\quad+3\,\mathrm{PE}[f_{-1}+2f_1+3f_2+2f_3-f_4]
    +\mathrm{PE}[2f_1+3f_2+5f_3+f_4]+O(q^2)\,.
\end{align}

It is instructive to express the result in terms of the original fugacities $q$ and $y$. Restoring $X=q^{1/18}y^{-1/9}$ and expanding at fixed $y$, we obtain
\begin{align}
\label{eq:EG-A1A6-genus2-original}
    \mathcal{I}_{2,0}(q,y)
    &=1-y^{-\frac19}q^{\frac1{18}}
    -y^{-\frac13}q^{\frac16}
    +y^{-\frac49}q^{\frac29}
    -2y^{-\frac59}q^{\frac5{18}}
    +2y^{-\frac23}q^{\frac13}
    +y^{-\frac79}q^{\frac7{18}}\nn\\
    &\quad+2y^{-\frac89}q^{\frac49}
    +(3y-4y^{-1})q^{\frac12}
    -\left(2y^{\frac89}+3y^{-\frac{10}{9}}\right)q^{\frac59}
    +\left(2y^{\frac79}+4y^{-\frac{11}{9}}\right)q^{\frac{11}{18}}\nn\\
    &\quad-8y^{\frac23}q^{\frac23}
    +\left(11y^{\frac59}+2y^{-\frac{13}{9}}\right)q^{\frac{13}{18}}
    -\left(2y^{\frac49}+y^{-\frac{14}{9}}\right)q^{\frac79}
    +O(q^{\frac56})\,.
\end{align}
Analogous expressions at higher genus can be obtained directly from \eqref{eq:EG-A1A6-first-order}, and the calculation can be extended systematically to higher orders in $q$. While this approach determines the full elliptic genus perturbatively, the protected operator spectrum of the parent 4d SCFT provides independent predictions for some of its terms. We turn to a comparison with these predictions below, for which the expansion up to order $q^{7/9}$ displayed above will suffice.

\paragraph{Checks from the protected spectrum of the 4d SCFT.}

Having obtained explicit results for the elliptic genus, we can now perform a non-trivial check of our general formula by comparing them with predictions based on the protected operator spectrum of the parent 4d SCFT. As discussed in \cite{Rastelli:2025nyn} (see also \cite{BRZtoapp} for a similar analysis in higher dimensions), certain protected multiplets of the 4d $\mathcal{N}=2$ SCFT $\mathcal{T}$ give rise to protected operators in the 2d (2,2) class $\FF$ theory upon compactification on a closed Riemann surface $\Sigma_{g,0}$. In particular, for $g>1$, we can make the following predictions:
\begin{itemize}
    \item The stress-energy tensor multiplet gives rise to $3(g-1)$ exactly marginal chiral operators, associated with the complex structure moduli of $\Sigma_{g,0}$. Their contribution is
    \begin{equation}
        3(g-1)yq^{\frac{1}{2}}=3(g-1)qY^{-1}\,.
    \end{equation}
    \item A Coulomb branch generator of the 4d SCFT with scaling dimension $\Delta$ gives rise to contributions of the form
    \begin{equation}
        (1-g)\left(y^{1-\Delta}q^{\frac{\Delta-1}{2}}
        +y^{-\Delta}q^{\frac{\Delta}{2}}\right)
        =(1-g)\left(Y^{\Delta-1}+Y^\Delta\right)\,.
    \end{equation}
\end{itemize}
Notice that, in terms of the variable $Y$, the contributions associated with the Coulomb branch generators appear at order $q^0$, while those associated with the stress-energy tensor multiplet appear at order $q$. Our perturbative results are thus sufficient to test both predictions.

To disentangle these contributions from those of composite operators, it is convenient to consider the plethystic logarithm of the elliptic genus. Since the $(A_1,A_{2k})$ Argyres--Douglas theory has $k$ Coulomb branch generators of scaling dimensions
\begin{equation}
    \Delta_j=1+\frac{2j-1}{2k+3}\,,\qquad j=1,\ldots,k\,,
\end{equation}
we expect the corresponding contributions to be
\begin{equation}
\label{eq:EG-prediction-general}
    \mathrm{PL}\left[\mathcal{I}_{g,0}(q,Y)\right]
    \supset 3(g-1)qY^{-1}
    +(1-g)\sum_{j=1}^k\left(Y^{\frac{2j-1}{2k+3}}
    +Y^{1+\frac{2j-1}{2k+3}}\right)\,.
\end{equation}
An important caveat, already encountered in \cite{Rastelli:2025nyn}, is that the protected local operators of the 4d SCFT do not exhaust the protected operator spectrum of the 2d class $\FF$ theory. Additional contributions, as well as possible relations among operators, can modify the coefficients predicted by \eqref{eq:EG-prediction-general}. However, at any fixed order in the expansion, we expect these predictions to be recovered for sufficiently large genus.

For the $(A_1,A_6)$ theory, the three Coulomb branch generators have scaling dimensions
\begin{equation}
    \Delta_1=\frac{10}{9}\,,\qquad
    \Delta_2=\frac{4}{3}\,,\qquad
    \Delta_3=\frac{14}{9}\,.
\end{equation}
Specializing \eqref{eq:EG-prediction-general} to this case, we expect
\begin{equation}
\label{eq:EG-prediction-A1A6}
    \mathrm{PL}\left[\mathcal{I}_{g,0}(q,Y)\right]\supset (1-g)\left(Y^{\frac{1}{9}}+Y^{\frac{1}{3}}
    +Y^{\frac{5}{9}}\right)+3(g-1)qY^{-1}+(1-g)\left(Y^{\frac{10}{9}}+Y^{\frac{4}{3}}
    +Y^{\frac{14}{9}}\right)\,.
\end{equation}
In Table \ref{tab:EG-operator-check}, we compare these predictions with the corresponding coefficients extracted from the complete perturbative expression \eqref{eq:EG-A1A6-first-order}.

\begin{table}[h!]
    \centering
    \renewcommand{\arraystretch}{1.25}
    \begin{tabular}{c|ccccccc}
        & $Y^{\frac19}$ & $Y^{\frac13}$ & $Y^{\frac59}$
        & $qY^{-1}$ & $Y^{\frac{10}{9}}$ & $Y^{\frac43}$ & $Y^{\frac{14}{9}}$\\\hline
        prediction & $1-g$ & $1-g$ & $1-g$ & $3(g-1)$ & $1-g$ & $1-g$ & $1-g$\\\hline
        $g=2$ & $-1$ & $-1$ & $\mathbf{-2}$ & $3$ & $\mathbf{-4}$ & $\mathbf{1}$ & $-1$\\
        $g=3$ & $-2$ & $-2$ & $-2$ & $6$ & $\mathbf{-1}$ & $\mathbf{-4}$ & $\mathbf{-1}$\\
        $g=4$ & $-3$ & $-3$ & $-3$ & $9$ & $-3$ & $-3$ & $-3$\\
        $g=5$ & $-4$ & $-4$ & $-4$ & $12$ & $-4$ & $-4$ & $-4$
    \end{tabular}
    \caption{Comparison between the predictions from the protected spectrum of the $(A_1,A_6)$ Argyres--Douglas theory and the corresponding coefficients in the plethystic logarithm of the elliptic genus. Deviations from the predictions are highlighted in bold.}
    \label{tab:EG-operator-check}
\end{table}

As anticipated, for low values of the genus we observe some deviations from the predictions based solely on the local protected operators of the 4d theory. For the Coulomb branch contributions, the stabilization at sufficiently large genus can be seen directly from \eqref{eq:L0}. Indeed, $\Lambda_2^{(0)}$, $\Lambda_3^{(0)}$ and $\Lambda_4^{(0)}$ start at orders $X^5$, $X^8$ and $X^9$, respectively. Hence, for $g\geq 4$,
\begin{equation}
    \left.\mathcal{I}_{g,0}\right|_{q=0}
    =\left(\Lambda_1^{(0)}\right)^{g-1}+O\left(X^{5(g-1)}\right)\,,
\end{equation}
so that all the predicted Coulomb branch contributions, which occur at orders at most $X^{14}$, are recovered in the plethystic logarithm. For $g=4$ and $g=5$, we also find agreement with the prediction for the exactly marginal operators descending from the stress-energy tensor multiplet. This provides a non-trivial check of our general formula \eqref{eq:diagonal} for the elliptic genus, extending the checks performed in \cite{Rastelli:2025nyn} to the next member of the $(A_1,A_{2k})$ family.

\section{Top-down derivation from the 4d topologically twisted index}
\label{sec:top-down-twisted-index}

As explained in \cite{Rastelli:2025nyn}, the refined TQFT structure of the elliptic genera of the class $\FF$ theories has a four-dimensional origin. Consider the partition function of the parent 4d $\mathcal N=2$ SCFT $T$ on $T^2\times\Sigma_{g,n}$, with a partial topological twist along $\Sigma_{g,n}$ by the Cartan $U(1)_R\subset SU(2)_R$ of the four-dimensional R-symmetry, and with surface defects wrapping $T^2$ at the punctures of $\Sigma_{g,n}$. Reducing first on $\Sigma_{g,n}$, one obtains the elliptic genus of the 2d $\mathcal N=(2,2)$ theory $\FF[\mathcal T,\Sigma_{g,n}]$. Since the elliptic genus is a refined Witten index, it is invariant under continuous supersymmetry-preserving deformations of the class $\FF$ theory, at fixed fugacities. In particular, it is independent of the complex structure of $\Sigma_{g,n}$. Accordingly, reducing first on $T^2$ gives a TQFT on $\Sigma_{g,n}$, with local operator insertions at the punctures, in contrast to the CFT obtained by reducing on $S^2$ in the construction of \cite{Rastelli:2025nyn}. The dependence on the fugacities, including $q$, which encodes the complex structure of $T^2$, provides the refinement of the TQFT.

In this work, we take the four-dimensional perspective a step further by exploiting the results of supersymmetric localization of the partition function on $T^2\times\Sigma_{g,0}$, also known as the 4d topologically twisted index \cite{Benini:2015noa,Benini:2016hjo,Closset:2017zgf}, to derive the elliptic genera of the class $\FF$ theories directly from their four-dimensional parents. Importantly, this approach does not require an $\mathcal N=2$ Lagrangian description of the parent SCFT: an $\mathcal N=1$ Lagrangian theory flowing to it in the IR is sufficient. This is particularly relevant for the Argyres--Douglas theories studied in this paper, which do not admit $\mathcal N=2$ Lagrangian descriptions but for which $\mathcal N=1$ UV Lagrangian descriptions are often available \cite{Maruyoshi:2016aim,Maruyoshi:2016tqk}. This strategy was previously advocated in \cite{Gukov:2017zao}, where the localization expressions for the elliptic genera of the topological reductions of the $(A_1,A_2)$ and $(A_1,A_3)$ theories were also presented. Here we focus on Riemann surfaces without punctures, for which the Bethe vacua and the associated handle-gluing operator give direct access to the diagonal formulation of the refined TQFT. The relevant localization formulas are reviewed in Appendix~\ref{app:4d-twisted-index}.

We illustrate the approach with two examples. We first revisit the $(A_1,A_2)$ Argyres--Douglas theory, whose elliptic genera were studied in \cite{Rastelli:2025nyn} using two-dimensional GLSMs and, for the unpunctured sphere, a direct compactification of the four-dimensional UV Lagrangian. We then consider the $(A_1,A_3)$ theory, whose associated VOA, $L_{-\frac{4}{3}}(\mathfrak{sl}_2)$, is not rational. In both examples, the key step in our analysis is to exploit the ellipticity of the Bethe equation, together with a suitable factorization, to reduce it to a polynomial equation in the Weierstrass function. In Section~\ref{subsec:q-to-one-Hitchin}, we take a correlated $q\to1$ limit in both examples and recover the three-dimensional twisted index with the Hitchin refinement.

\subsection{Relation between the elliptic genus and the twisted index}

For a 4d $\mathcal N=1$ theory with a partial topological twist on $\Sigma_{g,0}$ by a non-anomalous $U(1)_R$, the topologically twisted index can be expressed as a trace obtained by quantizing the theory on $S^1\times\Sigma_{g,0}$,
\begin{equation}
\label{eq:4d-index-trace}
    Z_g(\mathbf n;\mathbf z;q)
    =\mathrm{Tr}_{\mathscr H_{\mathbf n}(S^1\times\Sigma_{g,0})}
    (-1)^F
    q^{\frac{H+P}{2}}
    \bar q^{\frac{H-P}{2}}
    \prod_I z_I^{Q_I}\,,
\end{equation}
where $H$ and $P$ are the dimensionless Hamiltonian and momentum along $S^1$, respectively, and $Q_I$ are the conserved flavor charges from the four-dimensional $\mathcal N=1$ perspective. The Hilbert space $\mathscr H_{\mathbf n}$ is defined with periodic fermions along $S^1$, in the presence of the topological twist and background flavor magnetic fluxes $\mathbf n$ through $\Sigma_{g,0}$. We choose the convention in which the preserved supercharge satisfies
\begin{equation}
    \{\mathcal Q,\mathcal Q^\dagger\}=H-P\,.
\end{equation}
Consequently, only states satisfying the shortening condition
\begin{equation}
    H=P
\end{equation}
contribute to the trace, and the twisted index is independent of $\bar q$. In Appendix~\ref{app:4d-twisted-index}  we review the localization formulas for the twisted index.

Consider now the case of interest in this work, in which the four-dimensional theory is an $\mathcal N=2$ SCFT and the twist is performed using the Cartan $U(1)_R\subset SU(2)_R$ of its R-symmetry, with no additional background flavor fluxes. The compactification on $\Sigma_{g,0}$ then preserves $\mathcal N=(2,2)$ supersymmetry. As explained in \cite{Rastelli:2025nyn} (see also \cite{Gadde:2015wta,Bobev:2017uzs}), the right- and left-moving R-symmetries of the two-dimensional class $\FF$ theory are inherited from the four-dimensional $SU(2)_R\times U(1)_r$ R-symmetry according to\footnote{These R-symmetries are those inherited from four dimensions and need not coincide with the superconformal R-symmetries of the infrared theory.}
\begin{equation}
\label{eq:4d-2d-R-symmetry}
    R_+=\frac{R+r}{2}\,,\qquad
    R_-=\frac{R-r}{2}\,,
\end{equation}
where $R$ and $r$ denote the generators of $U(1)_R$ and $U(1)_r$, respectively, normalized so that the four-dimensional supercharges have charges $\pm1$ under each of them. From the perspective of the four-dimensional $\mathcal N=1$ subalgebra used in the localization computation, the combination
\begin{equation}
\label{eq:4d-flavor-R-symmetry}
    Q_f=\frac{R-r}{2}=R_-
\end{equation}
is a flavor symmetry, which we denote by $U(1)_f$. The genuine flavor symmetries of the four-dimensional $\mathcal N=2$ SCFT descend to flavor symmetries of the two-dimensional theory, with the same associated fugacities.

Upon reduction on $\Sigma_{g,0}$, the trace \eqref{eq:4d-index-trace} becomes the elliptic genus in the RR sector of the class $\FF$ theory. To compare with the NSNS sector elliptic genus \eqref{eq:elliptic-genus-trace}, we perform a half-unit spectral flow in both the right- and left-moving sectors. The corresponding mapping of the generators entering the two traces is
\begin{equation}
    \frac{H+P}{2}=H_-+\frac{R_-}{2}\,,
    \qquad
    \frac{H-P}{2}=H_+-\frac{R_+}{2}\,,
\end{equation}
where we have taken into account the Casimir energy on the cylinder. Using \eqref{eq:4d-flavor-R-symmetry}, we can thus rewrite
\begin{equation}
    q^{\frac{H+P}{2}}z_f^{Q_f}
    =q^{H_-}\left(q^{\frac{1}{2}}z_f\right)^{R_-}\,.
\end{equation}
Comparison with \eqref{eq:elliptic-genus-trace} then gives
\begin{equation}
\label{eq:4d-2d-fugacity-map}
    z_f=q^{-\frac{1}{2}}y=Y^{-1}\,,
\end{equation}
where $Y$ was defined in \eqref{eq:EG-Y}. The complex structure $\tau$, and hence $q$, is the same on both sides, as it is associated with the same torus $T^2$. The change of sector also entails shifts of the vacuum charges, which can result in an overall fugacity-dependent normalization factor relating the two partition functions. We account for this factor explicitly below when comparing the localization results with the NSNS sector elliptic genera.

\subsection{From Bethe equations to polynomial equations}
\label{subsec:elliptic-bethe}

We restrict our attention to the case of a 4d $\mathcal{N}=1$ Lagrangian with $SU(2)$ gauge group, which suffices for the two rank-one examples considered below. The general strategy of exploiting the ellipticity of the Bethe operators to recast the Bethe equations as polynomial equations has also been developed in the context of the four-dimensional superconformal index in the recent works \cite{Eghrari:2026hhq,DeMarco:2026wud}. For the examples of interest here, we present a particularly simple implementation of this strategy, based on the partial-fraction decomposition of an elliptic function with simple poles.

We use the multiplicative variables
\begin{equation}
    q=e^{2\pi i\tau},\qquad x=e^{2\pi i u},\qquad
    Y=e^{-2\pi i v}\,,
\end{equation}
where $u$ parametrizes the gauge holonomies on the torus and $v$ is a flavor holonomy. As in \eqref{eq:4d-2d-fugacity-map}, $Y^{-1}$ is the fugacity for $U(1)_f$. We retain the four-dimensional flavor-charge convention, so that a chiral multiplet of charge $Q_\Psi$ contributes a factor $Y^{-Q_\Psi}$ to its fugacity.

As reviewed in Appendix~\ref{app:4d-twisted-index}, the four-dimensional topologically twisted index can be expressed as a sum over Bethe vacua,
\begin{equation}
    Z_g=\sum_{u_a\in\mathfrak B}\mathcal H(u_a)^{g-1}\,,
\end{equation}
where $\mathfrak B$ denotes the set of admissible solutions to the Bethe Ansatz equations, modulo the Weyl group, and $\mathcal H$ is the handle-gluing operator. This expression naturally realizes the diagonal TQFT formula \eqref{eq:diagonal}, with the Bethe vacua playing the role of the primitive idempotents of the Frobenius algebra.

The first step in computing the index is therefore to determine the Bethe vacua. For the rank-one gauge theories of interest here, the Bethe Ansatz equation takes the form
\begin{equation}
\label{eq:BAEterm}
    \mathcal B(u)=1\,,\qquad
    \mathcal B(u)=\prod_{\Psi}\prod_{\rho\in\mathfrak R_\Psi}
       \Theta(x^\rho Y^{-Q_\Psi}\cdots;q)^{-\rho}\,,
\end{equation}
where $\Psi$ runs over the chiral multiplets, $\rho$ over their gauge weights, $Q_\Psi$ denotes their charge under the $U(1)$ flavor symmetry introduced above, and the dots account for additional flavor fugacities, when present. Here and below, $\Theta$ is defined in \eqref{eq:4d-theta-convention}. The vector multiplet sign in the Bethe equation is trivial for $SU(2)$ in the convention where the weights of the fundamental representation are $\pm1$. The cancellation of gauge and mixed gauge-flavor anomalies ensures that $\mathcal B$ is an elliptic function of $u$ with periods $1$ and $\tau$. Furthermore, Weyl symmetry implies
\begin{equation}
    \mathcal B(-u)=\mathcal B(u)^{-1}\,.
\end{equation}
Only regular solutions of \eqref{eq:BAEterm}, away from loci where charged fields become massless, are included in the sum over Bethe vacua. In particular, the four Weyl-fixed points of the holonomy torus are excluded, as the $W$-bosons become massless there.

It is natural to parametrize the Weyl quotient of the holonomy torus by the Weierstrass function. We introduce the coordinates
\begin{equation}
    U=\wp(u;\tau)\,,\qquad V=\wp'(u;\tau)\,,
\end{equation}
which obey the Weierstrass equation
\begin{equation}
\label{eq:weierstrass-curve}
    V^2=4U^3-g_2(\tau)U-g_3(\tau)
       =4(U-e_1)(U-e_2)(U-e_3)\,,
\end{equation}
where $e_i=\wp(\omega_i;\tau)$ and the nonzero half-periods are $\omega_1=\frac{1}{2}$, $\omega_2=\frac{\tau}{2}$ and $\omega_3=\frac{1+\tau}{2}$.

In principle, every meromorphic elliptic function is a rational function of $U$ and $V$. Applying this statement directly to $\mathcal B$ is cumbersome, due in particular to its higher-order poles. The simplification that we exploit is that in the examples of interest it admits the factorization
\begin{equation}
\label{eq:BAE-factorization}
    \mathcal B(u)=\frac{\mathcal A(u)}{\mathcal A(-u)}\,,
\end{equation}
where $\mathcal A$ is itself elliptic and, for generic fugacities, has only simple poles. The Bethe equation is therefore equivalent, away from the singular loci, to
\begin{equation}
    \mathcal A(u)-\mathcal A(-u)=0\,.
\end{equation}

Suppose that $\mathcal A$ has $d$ simple poles $u_\ell$ on the holonomy torus, with residues $R_\ell$. Introducing $U_\ell=\wp(u_\ell)$ and $V_\ell=\wp'(u_\ell)$, we can write the elliptic partial-fraction decomposition
\begin{equation}
\label{eq:elliptic-partial-fractions}
    \mathcal A(u)=A_0+\frac12\sum_{\ell=1}^{d}
       R_\ell\frac{V+V_\ell}{U-U_\ell}\,,
    \qquad \sum_{\ell=1}^{d}R_\ell=0\,.
\end{equation}
Indeed, each summand reproduces the prescribed residue at $u=u_\ell$, while the additional poles at the origin cancel by the residue theorem on the torus. The difference between $\mathcal A(u)$ and the sum on the right-hand side is therefore an entire doubly periodic function, and hence a constant by Liouville's theorem. Using the parity of the Weierstrass functions, we obtain
\begin{equation}
\label{eq:BAEX}
    \mathcal A(u)-\mathcal A(-u)
       =V\sum_{\ell=1}^{d}\frac{R_\ell}{U-U_\ell}
       =\frac{V\,\mathfrak b(U)}{\prod_{\ell=1}^{d}(U-U_\ell)}\,,
\end{equation}
where
\begin{equation}
\label{eq:reduced-BAE-general}
    \mathfrak b(U)=\sum_{\ell=1}^{d}R_\ell
         \prod_{j\ne\ell}(U-U_j)\,.
\end{equation}
The vanishing of the sum of residues implies that the degree of $\mathfrak b$ is at most $d-2$, rather than $d-1$. The zeros at $V=0$ are the three nonzero Weyl-fixed half-periods; the origin is also a Weyl-fixed point and must be discarded. Thus, at generic fugacities, the Bethe vacua are in one-to-one correspondence with the roots of the \emph{reduced Bethe equation}
\begin{equation}
    \mathfrak b(U)=0\,,
\end{equation}
after excluding spurious solutions introduced by clearing the denominators in \eqref{eq:BAEX}. Each admissible root $U_a$ corresponds to a pair of solutions $u_a$ and $-u_a$ of the original Bethe equation, related by the Weyl symmetry. Thus, each admissible root of the reduced Bethe equation gives precisely one Bethe vacuum. This is the main technical observation that we will apply to the two theories below.

\subsection{The $(A_1,A_2)$ theory}
\label{subsec:top-down-A1A2}

\paragraph{UV Lagrangian and reduced Bethe equation.}
The $(A_1,A_2)$ theory admits a four-dimensional $\mathcal N=1$ Lagrangian description \cite{Maruyoshi:2016aim,Maruyoshi:2016tqk}. The gauge group is $SU(2)$, with one adjoint chiral $\Phi$, two fundamental chirals $Q_1,Q_2$, and two singlets $\alpha,\beta$. The superpotential is
\begin{equation}
    W=\Phi Q_1Q_1+\alpha\,\mathrm{Tr}\Phi^2+\beta\Phi Q_2Q_2\,.
\end{equation}
The non-anomalous R-symmetry used for the twist becomes the Cartan of $SU(2)_R$ in the infrared. In addition, the UV description has a $U(1)$ flavor symmetry that becomes $U(1)_f$ in the infrared, with generator \eqref{eq:4d-flavor-R-symmetry} and fugacity $Y^{-1}$. The charges in the normalization of \cite{Rastelli:2025nyn} are
\begin{equation}
\begin{array}{c|ccccc}
     &\Phi&Q_1&Q_2&\alpha&\beta\\ \hline
 SU(2)&\mathbf3&\mathbf2&\mathbf2&\mathbf1&\mathbf1\\
 U(1)_f&-\frac15&\frac1{10}&\frac7{10}&\frac25&-\frac65\\
 U(1)_R&0&1&1&2&0
\end{array}
\end{equation}
This is precisely the description used in Section~5.2 of \cite{Rastelli:2025nyn} to check the sphere compactification. Here we use the four-dimensional localization formula to access the individual Bethe vacua and thus arbitrary genus.

Substituting these charges into \eqref{eq:BAEterm}, we find
\begin{equation}
\label{eq:BAE-A1A2-full}
\begin{aligned}
    \mathcal B_{(A_1,A_2)}(u)
    ={}&x^6\left[\frac{\theta\!\left(x^{-2}Y^{\frac{1}{5}};q\right)}
                         {\theta\!\left(x^2Y^{\frac{1}{5}};q\right)}\right]^2
       \frac{\theta\!\left(x^{-1}Y^{-\frac{1}{10}};q\right)\theta\!\left(x^{-1}Y^{-\frac{7}{10}};q\right)}
            {\theta\!\left(xY^{-\frac{1}{10}};q\right)\theta\!\left(xY^{-\frac{7}{10}};q\right)}\,.
\end{aligned}
\end{equation}
The factor $x^6$ comes from the relation between $\Theta$ and the multiplicative theta function. The desired factorization \eqref{eq:BAE-factorization} is obtained with
\begin{equation}
\label{eq:A-A1A2}
    \mathcal A(u)=x^3
       \frac{\theta\!\left(x^{-2}Y^{\frac{1}{5}};q\right)\theta\!\left(x^{-1}Y^{-\frac{7}{10}};q\right)}
            {\theta\!\left(x^2Y^{\frac{1}{5}};q\right)\theta\!\left(xY^{-\frac{1}{10}};q\right)}\,.
\end{equation}
The apparent pole at $u=-\frac{v}{10}$ cancels between numerator and denominator. The remaining poles are all simple and are located at
\begin{equation}
    u_\ell=\frac{v}{10}+\omega_\ell\,,\qquad
    \ell=0,1,2,3\,,\qquad \omega_0=0\,.
\end{equation}
Thus, instead of the original Bethe equation, with its double poles, we need only determine the residues of an elliptic function with four simple poles. By \eqref{eq:reduced-BAE-general}, the reduced Bethe equation is quadratic,
\begin{equation}
\label{eq:reduced-BAE-A1A2}
    \mathfrak b(U)=\sum_{\ell=0}^{3}R_\ell
        \prod_{j\ne\ell}(U-U_j)=aU^2+bU+c=0\,.
\end{equation}
For instance, its leading coefficient can be written as
\begin{equation}
    a=\sum_{\ell=0}^{3} R_\ell U_\ell
      =-\mathcal A'(0)\,,
\end{equation}
where the second equality follows by applying the residue theorem to $\mathcal A(u)\wp(u)$. All three coefficients are determined explicitly by the theta functions in \eqref{eq:A-A1A2}, and the solutions are given by
\begin{equation}
    U_\pm=\frac{-b\pm\sqrt{b^2-4ac}}{2a}\,.
\end{equation}
For generic fugacities the roots are distinct and neither is a Weyl-fixed point or a matter singularity. We thus obtain precisely two Bethe vacua, as expected from the two irreducible modules of the Lee--Yang minimal model $\mathcal M(2,5)$.

The reduced Bethe equation also determines the algebra of functions on the Bethe vacua. In particular, the two primitive idempotents can be represented by
\begin{equation}
    \epsilon_a(U)=\prod_{b\ne a}\frac{U-U_b}{U_a-U_b}\,.
\end{equation}
More generally, the same interpolation formula holds for any finite set of distinct Bethe roots in the rank-one examples considered here. It realizes the Frobenius basis of the TQFT directly in terms of four-dimensional localization data. Identifying the puncture operators of the previous section with particular four-dimensional surface operators would require further information and will not be attempted here.

\paragraph{Handle gluing and comparison with the elliptic genus.}
As reviewed in Appendix~\ref{app:4d-twisted-index}, the handle-gluing operator is obtained by combining the zero-flux one-loop determinant with the logarithmic derivative of the Bethe operator, according to \eqref{eq:4d-handle-gluing} and \eqref{eq:4d-bethe-hessian}. Since the handle-gluing operators for the $(A_1,A_2)$ and $(A_1,A_3)$ theories take a similar form, it is convenient to introduce a parameter $\delta$, equal to $\frac{1}{5}$ and $\frac{1}{3}$, respectively. The relevant singlets and the adjoint have charges $2\delta,-(1+\delta),-\delta$ under $U(1)_f$, respectively. The fundamental chirals have $R=1$ and therefore contribute to the Bethe equation, but not to the zero-flux effective dilaton. In the conventions of Appendix~\ref{app:4d-twisted-index}, we find
\begin{equation}
\label{eq:handle-rank-one-AD}
\begin{aligned}
    \mathcal H(u)={}&\frac{1}{\eta(q)^2}
      \frac{\Theta(Y^{\delta};q)\Theta(Y^{1+\delta};q)}
           {\Theta(Y^{-2\delta};q)}
      \prod_{\sigma=\pm1}
      \frac{\Theta(x^{2\sigma}Y^{\delta};q)}
           {\Theta(x^{2\sigma};q)}
      \frac{1}{2\pi i}\partial_u\log\mathcal B(u)\,.
\end{aligned}
\end{equation}
In particular, the four-dimensional index at vanishing background flavor fluxes is a sum over the two roots of \eqref{eq:reduced-BAE-A1A2},
\begin{equation}
    Z_g^{(A_1,A_2)}(q,Y)=\sum_{a=\pm}\mathcal H(u_a)^{g-1}\,.
\end{equation}
Here and below $Z_g$ denotes the twisted index in the one-loop normalization of Appendix~\ref{app:4d-twisted-index}.

For the comparison with the NS-sector elliptic genus, we must account for the difference in the theta-function normalizations and the fugacity shift \eqref{eq:4d-2d-fugacity-map}. For both rank-one theories, we use the normalized handle-gluing operator
\begin{equation}
\label{eq:rank-one-handle-normalization}
    \widehat{\mathcal H}(u)
       =-Y^{\frac12+\delta}\mathcal H(u)\,.
\end{equation}
Indeed, inserting the relation \eqref{eq:4d-theta-convention} into \eqref{eq:handle-rank-one-AD} and using $\theta(z^{-1};q)=-z^{-1}\theta(z;q)$, we obtain
\begin{equation}
\label{eq:normalized-handle-rank-one-AD}
\begin{aligned}
    \widehat{\mathcal H}(u)={}&\frac{1}{(q;q)_\infty^2}
       \frac{\theta(Y^{\delta};q)\theta(Y^{1+\delta};q)}
            {\theta(Y^{2\delta};q)}
       \prod_{\sigma=\pm1}
       \frac{\theta(x^{2\sigma}Y^{\delta};q)}
            {\theta(x^{2\sigma};q)}
       \frac{1}{2\pi i}\partial_u\log\mathcal B(u)\,.
\end{aligned}
\end{equation}
The normalization factor is independent of the Bethe vacuum and enters the genus-$g$ partition function to the power $g-1$. For $(A_1,A_2)$, \eqref{eq:rank-one-handle-normalization} specializes to
\begin{equation}
\label{eq:LY-handle-normalization}
    \widehat{\mathcal H}(u)=-Y^{\frac{7}{10}}\mathcal H(u)\,.
\end{equation}
On the sphere this normalization is fixed by the result of \cite{Rastelli:2025nyn},
\begin{equation}
    \mathcal I_{0,0}(q,Y)=\mathcal I\!\left(\frac65\right)
         =-Y^{-\frac{7}{10}}Z_0^{(A_1,A_2)}(q,Y)\,.
\end{equation}
The same conversion at arbitrary genus follows from the curvature factor in the zero-flux determinant.

We can now compare the two values of $\widehat{\mathcal H}$ determined from the Bethe vacua with the two eigenvalues $\Lambda_a$ of the handle-gluing operator obtained by diagonalizing the pair-of-pants construction. For the Lee--Yang case, the latter can be determined directly from the $2\times2$ fusion matrix,
\begin{equation}
    N_2=\begin{pmatrix}0&b_1\\ b_1&b_2\end{pmatrix}\,,\qquad
    h=b_1^2 I_2+N_2^2\,.
\end{equation}
The two eigenvalues therefore read
\begin{equation}
\label{eq:LY-handle-eigenvalues-topdown}
    \Lambda_\pm=b_1^2+
      \left(\frac{b_2\pm\sqrt{b_2^2+4b_1^2}}{2}\right)^2\,,
\end{equation}
with
\begin{equation}
\label{eq:LY-fusion-data}
    b_1^2=\mathcal I\!\left(-\frac15\right)\,,\qquad
    b_2^2=\mathcal I\!\left(\frac25\right)
          \mathcal I\!\left(\frac15\right)^2\,.
\end{equation}
We have checked the equality of the two sets of eigenvalues numerically at finite $q$. For illustration, two choices of fugacities give
\begin{equation}
\begin{array}{c|c|rr}
 q&Y&\widehat{\mathcal H}(u_a)&\Lambda_a\\ \hline
 e^{-0.5}&e^{0.315}&3.7812627774&3.7812627774\\
          &&-1.5325455753&-1.5325455753\\[2pt]
 e^{-1.2}&e^{0.996}&12.3774896266&12.3774896266\\
          &&-0.0896922813&-0.0896922813
\end{array}
\end{equation}
The matching at the level of the individual eigenvalues, rather than for a particular value of the genus, provides a direct check of the TQFT description for arbitrary closed surfaces.

\subsection{The $(A_1,A_3)$ theory}
\label{subsec:top-down-A1A3}

\paragraph{UV Lagrangian and reduced Bethe equation.}
We next apply the same method to the $(A_1,A_3)$ theory, equivalently $(A_1,D_3)$. Unlike the $(A_1,A_2)$ theory, it has a nontrivial $SO(3)$ flavor symmetry and a Higgs branch. Its associated VOA is the simple affine algebra $L_{-\frac{4}{3}}(\mathfrak{sl}_2)$. A four-dimensional $\mathcal N=1$ description with manifest $SO(3)$ flavor symmetry is available \cite{Song:2017oew,Cho:2026tqf,Dedushenko:2018bpp}. It has gauge group $SU(2)$, and its field content and charges are summarized below:
\begin{equation}
\begin{array}{c|ccccc}
    &\Phi&Q&Q_f&\alpha&\beta\\ \hline
 SU(2)_G&\mathbf3&\mathbf2&\mathbf2&\mathbf1&\mathbf1\\
 SO(3)_F&\mathbf1&\mathbf1&\mathbf3&\mathbf1&\mathbf1\\
 U(1)_f&-\frac13&\frac56&\frac16&\frac23&-\frac43\\
 U(1)_R&0&1&1&2&0
\end{array}
\end{equation}
The superpotential is
\begin{equation}
    W=\beta Q\Phi Q+\delta^{fg}Q_f\Phi Q_g
       +\alpha\,\mathrm{Tr}\Phi^2\,.
\end{equation}
The flavor fugacity is denoted by $w=e^{2\pi i s}$, with weights $-1,0,1$ for the flavor triplet. We keep it generic in deriving the elliptic Bethe equation.

The full Bethe operator is
\begin{equation}
\label{eq:BAE-A1A3-full}
\begin{aligned}
    \mathcal B_{(A_1,A_3)}(u)
       ={}&x^8\left[\frac{\theta\!\left(x^{-2}Y^{\frac{1}{3}};q\right)}
                          {\theta\!\left(x^2Y^{\frac{1}{3}};q\right)}\right]^2
       \frac{\theta\!\left(x^{-1}Y^{-\frac{5}{6}};q\right)}{\theta\!\left(xY^{-\frac{5}{6}};q\right)}
       \prod_{j=-1}^{1}
       \frac{\theta\!\left(x^{-1}Y^{-\frac{1}{6}}w^j;q\right)}
            {\theta\!\left(xY^{-\frac{1}{6}}w^j;q\right)}\,.
\end{aligned}
\end{equation}
The same factorization as before can be implemented by taking
\begin{equation}
\label{eq:A-A1A3}
    \mathcal A(u)=x^4
      \frac{\theta\!\left(x^{-2}Y^{\frac{1}{3}};q\right)\theta\!\left(x^{-1}Y^{-\frac{5}{6}};q\right)
            \theta\!\left(x^{-1}Y^{-\frac{1}{6}}w;q\right)}
           {\theta\!\left(x^2Y^{\frac{1}{3}};q\right)\theta\!\left(xY^{-\frac{1}{6}};q\right)
            \theta\!\left(xY^{-\frac{1}{6}}w^{-1};q\right)}\,.
\end{equation}
The function in \eqref{eq:A-A1A3} is elliptic in $u$ and, for generic $v,s$, has five simple poles,
\begin{equation}
    u_\ell\in\left\{\frac{v}{6}+\omega_i\right\}_{i=0}^{3}
                   \cup\left\{-\frac{v}{6}+s\right\}\,.
\end{equation}
Here the apparent pole at $-\frac{v}{6}$ has canceled against a zero of the adjoint numerator. The reduced Bethe equation is therefore
\begin{equation}
\label{eq:reduced-BAE-A1A3}
    \mathfrak b(U)=\sum_{\ell=1}^{5}R_\ell
       \prod_{j\ne\ell}(U-U_j)
       =c_3U^3+c_2U^2+c_1U+c_0=0\,.
\end{equation}
All the coefficients are explicitly specified by the residues of \eqref{eq:A-A1A3}. Although this cubic can in principle be solved in radicals, we have not found a useful simplified expression for the solutions and the corresponding handle-gluing eigenvalues at finite $q$. Nevertheless, the reduction to a cubic already gives an important piece of information: for generic fugacities there are exactly three Weyl-inequivalent regular Bethe vacua. The fact that the degree is exactly three and that the roots are generically admissible and distinct can also be established from the trigonometric degeneration in Section~\ref{subsec:q-to-one-Hitchin}, where three distinct regular solutions can be exhibited explicitly.

This number is particularly interesting from the viewpoint of the associated VOA. Although $L_{-\frac{4}{3}}(\mathfrak{sl}_2)$ is non-rational and its representation theory includes relaxed highest-weight and spectral-flowed modules, there are precisely three irreducible admissible highest-weight modules in the affine category $\mathcal O$. In the convention in which the highest weight is the eigenvalue of the horizontal Cartan generator $h_0$, their highest weights are
\begin{equation}
    \lambda=0,-\frac23,-\frac43\,.
\end{equation}
The vacuum module has conformal weight zero, while the two non-vacuum admissible modules have conformal weight $-\frac{1}{3}$. Their characters, regarded as meromorphic functions, furnish the finite-dimensional admissible modular data (see \cite{Creutzig:2012sd,Fredrickson:2017yka}). We interpret these three admissible modules as labelling the states of the refined TQFT emerging from the twisted index computation. This interpretation is supported by the three-dimensional analyses of \cite{Dedushenko:2018bpp,ArabiArdehali:2024vli}, which also found three Bethe vacua at generic flavor holonomies and related them to the admissible modular data. Our calculation extends the count to the elliptic setting, while the identification of individual Bethe vacua with specific VOA modules at generic fugacities is left open.

We thus arrive at an exact, albeit implicit, expression for the twisted index at generic fugacities:
\begin{equation}
\label{eq:A1A3-elliptic-index}
    Z_g^{(A_1,A_3)}(q,Y,w)=\sum_{a=1}^{3}\mathcal H(u_a)^{g-1}\,,
\end{equation}
where $\mathcal H$ is given by \eqref{eq:handle-rank-one-AD} with $\delta=\frac{1}{3}$, and $u_a$ are obtained from the roots of \eqref{eq:reduced-BAE-A1A3}. Specializing the common normalization \eqref{eq:rank-one-handle-normalization} to $\delta=\frac13$ gives
\begin{equation}
\label{eq:A1A3-handle-normalization}
\begin{aligned}
    \widehat{\mathcal H}(u)&=-Y^{\frac56}\mathcal H(u)\,,\\
    \mathcal I^{(A_1,A_3)}_{g,0}(q,Y,w)
       &=\bigl(-Y^{\frac56}\bigr)^{g-1}Z_g^{(A_1,A_3)}(q,Y,w)\,.
\end{aligned}
\end{equation}
The NS-sector elliptic genus is therefore
\begin{equation}
    \mathcal I^{(A_1,A_3)}_{g,0}(q,Y,w)
       =\sum_{a=1}^{3}\widehat{\mathcal H}(u_a)^{g-1}\,.
\end{equation}
This provides a top-down determination of the elliptic refinement in a non-rational example, for which an explicit TQFT formula for the elliptic genus based on a pair-of-pants decomposition is not yet available.

\subsection{The $q\to1$ limit and the Hitchin refinement}
\label{subsec:q-to-one-Hitchin}

We now show how the one-parameter refinement associated with the geometry of wild Hitchin moduli spaces emerges from the four-dimensional twisted index. Our construction thus provides a two-parameter elliptic extension of the Hitchin-refined TQFT. For both theories studied above, we can take the limit directly at the level of the Bethe equations and the handle-gluing operator.

\paragraph{Definition of the limit.}
We parametrize the limit \eqref{eq:intro-Hitchin-limit} by
\begin{equation}
\label{eq:Hitchin-limit}
    q=e^{-\beta}\to1\,,\qquad
    Y=q^{-\nu}\,,\qquad \nu\quad\hbox{fixed}\,.
\end{equation}
Since $z_f=Y^{-1}=e^{2\pi i v}$, this scaling corresponds to an additive flavor holonomy $v=\tau\nu$. The limit $\beta\to0$ makes one of the two cycles of the torus parametrically smaller than the other. Exchanging the two cycles by a modular $S$ transformation, we obtain
\begin{equation}
    \tau_S=-\frac{1}{\tau}=\frac{2\pi i}{\beta}\,,
    \qquad v_S=\frac{v}{\tau}=\nu\,.
\end{equation}
In this duality frame, the spatial circle of the torus becomes small compared to the Euclidean time circle. Upon dimensional reduction along the former, the four-dimensional twisted index reduces to a three-dimensional twisted index on $\Sigma_g\times S^1$. The transformed flavor holonomy $v_S$ specifies the flavor insertion along the remaining circle and hence gives rise to the finite fugacity
\begin{equation}
    \mathfrak t=e^{2\pi i\nu}\,.
\end{equation}
This is the inherited four-dimensional $U(1)_r$, or Hitchin, refinement studied in \cite{Dedushenko:2018bpp,Fredrickson:2017yka}. In the localization description the supersymmetric background is implemented by $Q_f=(R-r)/2$, as in \eqref{eq:4d-flavor-R-symmetry}. Its interpretation as the $U(1)_r$ refinement refers to the protected sector after the twist; it is not an identification of $Q_f$ and $r$ on the full Hilbert space.

\paragraph{Relation to three-dimensional TQFTs.}

The result of this limit is closely related to the construction of three-dimensional TQFTs from Argyres--Douglas theories in \cite{Dedushenko:2018bpp}. The latter relies on the existence of a discrete global symmetry $\mathbb Z_N$, originating from the fractional $U(1)_r$ charges of the four-dimensional theory. Turning on a discrete holonomy along the compactification circle allows one to preserve topological supersymmetry on arbitrary three-manifolds. In our parametrization, turning on a discrete holonomy amounts to choosing an integer lift $\nu$ of $\gamma\in\mathbb Z_N^\times$,\footnote{The choice of lift matters for the overall normalization of the partition function. In both examples considered below, $N$ is odd, so that shifting $\nu\to\nu+N$ leaves $\mathfrak t^{1/N}$ invariant but changes the sign of $\mathfrak t^{1/2}$. In our conventions, this results in an overall factor of $(-1)^{g-1}$ in the genus-$g$ partition function.}
\begin{equation}
    \nu\in\mathbb Z\,,\qquad
    \nu\equiv\gamma\pmod N\,,
\end{equation}
where $N$ depends on the Argyres--Douglas theory. Although $\mathfrak t=e^{2\pi i\gamma}=1$, the fractional powers of $\mathfrak t$ retain information about the discrete holonomy,
\begin{equation}
    \mathfrak t^{1/N}=e^{2\pi i\gamma/N}\,.
\end{equation}
At these special values, the resulting TQFTs are expected to be semisimple, with modular data that can be extracted from the handle-gluing and fibering operators. In the examples below, we will show that the $q\to1$ limit of our observable reproduces the results of \cite{Dedushenko:2018bpp} on $\Sigma_g\times S^1$, while keeping $q$ finite provides a further elliptic refinement.

\paragraph{Relation to wild Hitchin characters.}
A complementary perspective on the $U(1)_r$ refinement was developed in \cite{Fredrickson:2017yka}, where the Coulomb-branch limit of the lens space index of Argyres--Douglas theories was related to the equivariant quantization of the corresponding wild Hitchin moduli spaces. The connection with our observable can be understood by considering more general Seifert backgrounds. Indeed, the twisted partition function on the circle bundle $M_{g,k}$ of degree $k$ over $\Sigma_g$ takes the form \cite{Dedushenko:2018bpp}
\begin{equation}
    Z_{g,k}=\sum_\alpha H_\alpha^{g-1}F_\alpha^k\,,
\end{equation}
where $H_\alpha$ and $F_\alpha$ are the eigenvalues of the handle-gluing and fibering operators, respectively. Our observable corresponds to the trivial circle bundle $M_{g,0}=\Sigma_g\times S^1$, while the lens space $L(k,1)$ considered in \cite{Fredrickson:2017yka} corresponds to $M_{0,k}$. The two observables can therefore be compared at the common specialization
\begin{equation}
    M_{0,0}=S^2\times S^1\,.
\end{equation}
In particular, we expect our genus-zero partition function to reproduce, up to normalization, the $k=0$ specialization of the wild Hitchin character formulas of \cite{Fredrickson:2017yka}. We will explicitly verify this relation in the examples below.

\paragraph{Implementation of the limit.}
For the gauge holonomy, there are two relevant scaling regions, which we parametrize as
\begin{equation}
\label{eq:holonomy-scaling-regions}
    u=\tau\xi\quad\text{or}\quad u=\frac12+\tau\xi\,,
    \qquad x=q^\xi\quad\text{or}\quad x=-q^\xi\,.
\end{equation}
We use the asymptotic formula
\begin{equation}
\label{eq:theta-trig-limit}
    \theta(q^a;q)\sim2e^{-\frac{\pi^2}{3\beta}}\sin(\pi a)\,,\qquad
    \eta(q)\sim\sqrt{\frac{2\pi}{\beta}}e^{-\frac{\pi^2}{6\beta}}\,.
\end{equation}
The subscripts $\pm$ below distinguish the two regions in \eqref{eq:holonomy-scaling-regions}. Because the theories have fractional charges, the fractional powers of $\mathfrak t$ are defined using the additive parameter $\nu$: $\mathfrak t^a=e^{2\pi i a\nu}$. Thus different integer values of $\nu$ need not describe the same specialization, even though the numerical value of $\mathfrak t$ is one.

The same degeneration acts on the twisted-chiral building blocks of the elliptic genus:
\begin{equation}
\label{eq:EG-chiral-trig-limit}
    \lim_{\substack{q\to1^-\\Y=q^{-\nu}}}\mathcal I(r)
      =\frac{\sin\!\left(\pi\nu(1-r)\right)}
             {\sin(\pi\nu r)}\,,
\end{equation}
for generic $\nu$. Thus both the Bethe equations and the two-dimensional building blocks become trigonometric.

For the rank-one examples below, the limit of the normalized handle-gluing operator \eqref{eq:normalized-handle-rank-one-AD} has a common form. Since $Y\to1$, the normalization \eqref{eq:rank-one-handle-normalization} reduces to $\widehat{\mathcal H}^{\mathrm{trig}}=-\mathcal H^{\mathrm{trig}}$ in both theories. With $a=\delta\nu$, we find
\begin{equation}
\label{eq:trig-handle-general}
\begin{aligned}
    G_a(\xi)&=\frac{\sin(\pi a)\sin(\pi (\nu+a))}{\sin(2\pi a)}
       \frac{\sin(\pi (2\xi-a))\sin(\pi (2\xi+a))}{\sin(2\pi \xi)^2}\,,\\
    \widehat{\mathcal H}_{\pm}^{\mathrm{trig}}(\xi)
       &=\frac{1}{\pi}G_a(\xi)\,
           \partial_\xi\log\mathcal B_\pm(\xi)\,.
\end{aligned}
\end{equation}
In obtaining this expression, the factor of $\frac{1}{\beta}$ from the logarithmic derivative with respect to $x$ cancels against the factor of $\beta$ from $(q;q)_\infty^{-2}$. This cancellation is important for fixing the relative and overall normalization of the handle eigenvalues.

\paragraph{The $(A_1,A_2)$ theory.}
Applying \eqref{eq:theta-trig-limit} near $x=1$ gives ratios of sine functions. For $x$ near $-1$, the arguments of the theta functions associated with fundamental chirals instead approach $-1$; their ratios tend to one. The powers of $x$ in \eqref{eq:BAE-A1A2-full} also tend to one in both regions. The resulting trigonometric Bethe operators are
\begin{equation}
\label{eq:trig-B-A1A2}
\begin{aligned}
    \mathcal B_+^{(A_1,A_2)}(\xi;\nu)
     & =\left[\frac{\sin\left(-2\pi\xi-\frac{\pi\nu}{5}\right)}{\sin\left(2\pi\xi-\frac{\pi\nu}{5}\right)}\right]^2
       \frac{\sin\left(-\pi\xi+\frac{\pi\nu}{10}\right)\sin\left(-\pi\xi+\frac{7\pi\nu}{10}\right)}
            {\sin\left(\pi\xi+\frac{\pi\nu}{10}\right)\sin\left(\pi\xi+\frac{7\pi\nu}{10}\right)}\,,\\
    \mathcal B_-^{(A_1,A_2)}(\xi;\nu)
     & =\left[\frac{\sin\left(-2\pi\xi-\frac{\pi\nu}{5}\right)}{\sin\left(2\pi\xi-\frac{\pi\nu}{5}\right)}\right]^2\,.
\end{aligned}
\end{equation}
The trigonometric analogue of the Weierstrass coordinate is $C=\cos(2\pi\xi)$. After discarding the Weyl-fixed and singular solutions, the reduced Bethe equations in the two regions become, respectively,
\begin{equation}
\label{eq:LY-trig-reduced}
    \begin{aligned}
        C+2\cos\!\left(\frac{\pi\nu}{5}\right)
           \cos\!\left(\frac{2\pi\nu}{5}\right)&=0
           &&(x\sim+1)\,,\\
        C&=0
           &&(x\sim-1)\,,
    \end{aligned}
    \qquad C=\cos(2\pi\xi)\,.
\end{equation}
The two scaling regions account for the two elliptic Bethe vacua. In particular, keeping only the vicinity of $x=1$ would miss one of the contributions to the four-dimensional degeneration.

For $(A_1,A_2)$, evaluating \eqref{eq:trig-handle-general} on the roots of \eqref{eq:LY-trig-reduced}, we obtain
\begin{equation}
\label{eq:LY-trig-handles}
    \widehat{\mathcal H}_{+}^{\mathrm{trig}}
       =4\sin\left(\frac{2\pi\nu}{5}\right)\sin\left(\frac{3\pi\nu}{5}\right)\,,\qquad
    \widehat{\mathcal H}_{-}^{\mathrm{trig}}
       =-4\sin\left(\frac{\pi\nu}{5}\right)\sin\left(\frac{6\pi\nu}{5}\right)\,.
\end{equation}
Consequently, the limit of the elliptic genus is
\begin{equation}
\label{eq:LY-trig-index}
    \lim_{\substack{q\to1^-\\ Y=q^{-\nu}}}\mathcal I_{g,0}(q,Y)
     =\left[4\sin\left(\frac{2\pi\nu}{5}\right)\sin\left(\frac{3\pi\nu}{5}\right)\right]^{g-1}
      +\left[-4\sin\left(\frac{\pi\nu}{5}\right)\sin\left(\frac{6\pi\nu}{5}\right)\right]^{g-1}\,.
\end{equation}
These eigenvalues precisely coincide with the handle-gluing eigenvalues in \cite{Dedushenko:2018bpp}, after identifying their fugacity as $\mathfrak t=e^{2\pi i\nu}$. Indeed,
\begin{equation}
\begin{aligned}
    4\sin\left(\frac{2\pi\nu}{5}\right)\sin\left(\frac{3\pi\nu}{5}\right)
       &=\mathfrak t^{\frac{1}{10}}+\mathfrak t^{-\frac{1}{10}}
             -\mathfrak t^{\frac{1}{2}}-\mathfrak t^{-\frac{1}{2}}\,,\\
    -4\sin\left(\frac{\pi\nu}{5}\right)\sin\left(\frac{6\pi\nu}{5}\right)
       &=\mathfrak t^{\frac{7}{10}}+\mathfrak t^{-\frac{7}{10}}
             -\mathfrak t^{\frac{1}{2}}-\mathfrak t^{-\frac{1}{2}}\,.
\end{aligned}
\end{equation}
The weight pairs $\left(\frac25,\frac35\right)$ and $\left(-\frac15,\frac65\right)$ are the weights of the Hitchin circle action on the tangent spaces at the two fixed points of the corresponding wild Hitchin moduli space $\mathcal M_{2,3}$ \cite{Fredrickson:2017yka}. Since the two weights in each pair sum to one, the handle-gluing eigenvalues can also be written as
\begin{equation}
\begin{aligned}
    \widehat{\mathcal H}_{+}^{\mathrm{trig}}
        &=-\mathfrak t^{-\frac12}
          (1-\mathfrak t^{\frac25})(1-\mathfrak t^{\frac35})\,,\\
    \widehat{\mathcal H}_{-}^{\mathrm{trig}}
        &=-\mathfrak t^{-\frac12}
          (1-\mathfrak t^{-\frac15})(1-\mathfrak t^{\frac65})\,.
\end{aligned}
\end{equation}
In particular, setting $g=0$ in \eqref{eq:LY-trig-index}, we find
\begin{equation}
\label{eq:LY-trig-sphere-Hitchin}
    \lim_{\substack{q\to1^-\\Y=q^{-\nu}}}
    \mathcal I_{0,0}(q,Y)
      =-\mathfrak t^{\frac12}
      \left[
        \frac{1}{(1-\mathfrak t^{\frac25})(1-\mathfrak t^{\frac35})}
       +\frac{1}{(1-\mathfrak t^{-\frac15})(1-\mathfrak t^{\frac65})}
      \right]=-\mathfrak t^{\frac12}
        \frac{1-\mathfrak t^{\frac15}}{1-\mathfrak t^{\frac65}}\,.
\end{equation}
The expression in square brackets is precisely the wild Hitchin character of $\mathcal M_{2,3}$ in Eq.~(4.3) of \cite{Fredrickson:2017yka} specialized to $k=0$. Thus our genus-zero result reproduces the character, up to the overall factor $-\mathfrak t^{\frac12}$ associated with our normalization of the twisted index. The comparison also works separately for each of the two fixed-point contributions. The related deformation of minimal-model modular data and its refined Chern--Simons realization were studied in \cite{Kozcaz:2018usv}.

\paragraph{The $(A_1,A_3)$ theory.}
For the theory of Section~\ref{subsec:top-down-A1A3}, we also scale the $SO(3)$ flavor fugacity:
\begin{equation}
    q=e^{-\beta}\to1^-\,,\qquad Y=q^{-\nu}\,,\qquad w=q^\mu\,,\qquad \nu,\mu\quad\hbox{fixed}\,.
\end{equation}
The two scaling regions of the gauge holonomy are again those of \eqref{eq:holonomy-scaling-regions}. From \eqref{eq:BAE-A1A3-full}, the Bethe operators degenerate to
\begin{equation}
\label{eq:trig-B-A1A3}
\begin{aligned}
    \mathcal B_+(\xi;\nu,\mu)
       & =\left[\frac{\sin\left(-2\pi\xi-\frac{\pi\nu}{3}\right)}{\sin\left(2\pi\xi-\frac{\pi\nu}{3}\right)}\right]^2
          \frac{\sin\left(-\pi\xi+\frac{5\pi\nu}{6}\right)}{\sin\left(\pi\xi+\frac{5\pi\nu}{6}\right)}
          \prod_{j=-1}^{1}
          \frac{\sin\left(-\pi\xi+\frac{\pi\nu}{6}+j\pi\mu\right)}{\sin\left(\pi\xi+\frac{\pi\nu}{6}+j\pi\mu\right)}\,,\\
    \mathcal B_-(\xi;\nu)
       & =\left[\frac{\sin\left(-2\pi\xi-\frac{\pi\nu}{3}\right)}{\sin\left(2\pi\xi-\frac{\pi\nu}{3}\right)}\right]^2\,.
\end{aligned}
\end{equation}
In the vicinity of $x=1$, the reduced Bethe equation is quadratic in $C=\cos(2\pi\xi)$. Defining
\begin{equation}
    c_\nu=\cos\!\left(\frac{\pi\nu}{3}\right)\,,\qquad m_\mu=\cos(2\pi\mu)\,,
\end{equation}
we find
\begin{equation}
\label{eq:trig-reduced-A1A3}
4c_\nu C^2+2\left[1+2\cos\!\left(\frac{2\pi\nu}{3}\right)-m_\mu\right]C-(1+2m_\mu)\cos(\pi\nu)-(1+4m_\mu)c_\nu=0\,.
\end{equation}
The two roots of this quadratic determine two Weyl-inequivalent solutions $\xi_1,\xi_2$. In the vicinity of $x=-1$, the reduced equation and its solution are instead
\begin{equation}
    C=0\quad\Rightarrow\quad\xi_0=\frac{1}{4}
\end{equation}
modulo the Weyl symmetry. In this way, the elliptic cubic splits into a quadratic and a linear equation in the trigonometric limit, accounting for all three vacua.

Using \eqref{eq:trig-handle-general}, we obtain the three limiting normalized handle-gluing eigenvalues
\begin{equation}
\label{eq:A1A3-trig-handles}
\begin{aligned}
    \widehat H_i(\nu,\mu)&=\left.\frac{G_{\frac{\nu}{3}}(\xi)}{\pi}
         \partial_\xi\log\mathcal B_+(\xi;\nu,\mu)
                   \right|_{\xi=\xi_i}\,,\qquad i=1,2\,,\\
    \widehat H_0(\nu)&=-4\sin\left(\frac{\pi\nu}{3}\right)\sin\left(\frac{4\pi\nu}{3}\right)\,.
\end{aligned}
\end{equation}
The first two expressions, together with the explicit quadratic \eqref{eq:trig-reduced-A1A3}, give an algebraic prescription for the eigenvalues for generic $(\nu,\mu)$. The limit of the elliptic genus is consequently
\begin{equation}
\label{eq:A1A3-trig-index-flavored}
    \lim_{q\to1^-}\mathcal I^{(A_1,A_3)}_{g,0}(q,q^{-\nu},q^\mu)=\widehat H_1(\nu,\mu)^{g-1}
          +\widehat H_2(\nu,\mu)^{g-1}
          +\widehat H_0(\nu)^{g-1}\,.
\end{equation}
A useful check is the specialization $\nu=1$, with the flavor holonomy still generic. The quadratic and the handle-gluing formula imply
\begin{equation}
    \widehat H_1(1,\mu)=\widehat H_2(1,\mu)=\widehat H_0(1)=3\,.
\end{equation}
We thus recover the topological partition function
\begin{equation}
    \lim_{q\to1^-}\mathcal I^{(A_1,A_3)}_{g,0}(q,q^{-1},q^\mu)
       =3^g\,,
\end{equation}
in agreement with the three admissible modular sectors and the result of \cite{Dedushenko:2018bpp} at $\mathfrak t=e^{2\pi i}$ with the fractional powers evaluated on the additive lift $\nu=1$.

We can also compare the genus-zero partition function with the wild Hitchin character of \cite{Fredrickson:2017yka}. Remarkably, the dependence on the $SO(3)$ flavor holonomy drops out at genus zero. In fact, evaluating the inverse handle-gluing eigenvalues at the two roots of \eqref{eq:trig-reduced-A1A3} and using Vieta's relations, we find
\begin{equation}
\label{eq:A1A3-trig-inverse-handle-sum}
    \frac{1}{\widehat H_1(\nu,\mu)}+\frac{1}{\widehat H_2(\nu,\mu)}
      =-\frac{4\sin^2\left(\frac{\pi\nu}{3}\right)-1}
             {4\sin\left(\frac{\pi\nu}{3}\right)\sin\left(\frac{4\pi\nu}{3}\right)}\,.
\end{equation}
Adding the contribution from the third Bethe vacuum, $\widehat H_0(\nu)^{-1}$, gives
\begin{equation}
\label{eq:A1A3-trig-sphere-Hitchin}
    \lim_{q\to1^-}\mathcal I^{(A_1,A_3)}_{0,0}(q,q^{-\nu},q^\mu)
      =-\frac{\sin\left(\frac{\pi\nu}{3}\right)}{\sin\left(\frac{4\pi\nu}{3}\right)}=-\mathfrak t^{\frac12}
        \frac{1-\mathfrak t^{\frac13}}{1-\mathfrak t^{\frac43}}\,.
\end{equation}
On the other hand, the wild Hitchin character of $\widetilde{\mathcal M}_{2,1}$, associated with the $(A_1,D_3)\simeq(A_1,A_3)$ theory, is given in Eq.~(4.10) of \cite{Fredrickson:2017yka}. Specializing the lens-space parameter $k$ and the regular-puncture weight $\lambda$ to zero, their result reads
\begin{equation}
\label{eq:A1A3-Fredrickson-zero-level}
    \left.\mathcal I_{(A_1,D_3)}^{\mathrm{Hitchin}}
          (\mathfrak t;k,\lambda)\right|_{k=\lambda=0}
      =\frac{1}{(1-\mathfrak t^{\frac13})(1-\mathfrak t^{\frac23})}
       +\frac{2}{(1-\mathfrak t^{-\frac13})(1-\mathfrak t^{\frac43})}=\frac{1-\mathfrak t^{\frac13}}{1-\mathfrak t^{\frac43}}\,.
\end{equation}
The two denominators encode the weights $\left(\frac13,\frac23\right)$ and $\left(-\frac13,\frac43\right)$ of the Hitchin circle action, the latter occurring at two distinct fixed points. Comparing \eqref{eq:A1A3-trig-sphere-Hitchin} with \eqref{eq:A1A3-Fredrickson-zero-level}, we again find exact agreement up to the same overall normalization factor, $-\mathfrak t^{\frac12}$, as in the Lee--Yang example.

\acknowledgments

We would like to thank L.~Rastelli for collaboration at the early stages of this project. SHF would like to thank Siqi Chen for illuminating discussions. We acknowledge the use of AI tools (Astra 6.2, 6.3, and Opus 5.5) in developing and performing some of the calculations, cross-checking our results, and drafting the manuscript. The authors take full responsibility for the scientific content of this work.

\appendix
\section{Frobenius algebras and two-dimensional TQFTs}
\label{app:TQFT}

In this appendix we review the algebraic structure underlying the TQFT description of the elliptic genus in the main text. An oriented 2d TQFT is determined by a finite-dimensional commutative Frobenius algebra $A$, the space of states associated with a circle. Its elements can be regarded as topological local operators by the state-operator correspondence.

\paragraph{Frobenius pairing and fusion rules.}
A commutative Frobenius algebra is a commutative, associative algebra with a unit $\mathbf{1}_A$ and a linear functional $\varepsilon:A\to\mathbb C$, called the counit. The latter defines a non-degenerate symmetric bilinear form,
\begin{equation}
    \langle a,b\rangle=\varepsilon(ab)
    =\langle ab\rangle_{S^2}\,,\qquad a,b\in A\,.
\end{equation}
The counit and the unit map $\eta:\mathbb C\to A$ are given by
\begin{equation}
    \varepsilon(a)=\langle a\rangle_{S^2}\,,\qquad
    \eta(1)=\mathbf{1}_A\,.
\end{equation}
Geometrically, they are represented by caps with opposite orientations, as illustrated in Figures~\ref{fig:co-unit} and \ref{fig:unit}. Associativity implies the compatibility condition
\begin{equation}
    \langle ab,c\rangle=\langle a,bc\rangle\,.
\end{equation}
We denote a basis of $A$ by $\{e_i\}$.

\begin{figure}[H]
\centering
\begin{minipage}{.5\textwidth}
  \centering
  \begin{tikzpicture}
  \begin{scope}
    \clip (-\SphR,0) arc[start angle=180, end angle=0, radius=\SphR]
      arc[start angle=0, end angle=-180, x radius=\SphR, y radius={\TubeTilt*\SphR}];
    \shade[sphere] (0,0) circle (\SphR);
  \end{scope}
  \draw[outline] (-\SphR,0) arc[start angle=180, end angle=0, radius=\SphR];
  \rimdown{0,0}{\SphR}
  \node[plabel, anchor=north] at (0,{-\TubeTilt*\SphR-0.12}) {$e_s$};
\end{tikzpicture}
\caption{The counit evaluated on a state, $\varepsilon(e_s)$.}
\label{fig:co-unit}
\end{minipage}\begin{minipage}{.5\textwidth}
\centering
 \begin{tikzpicture}
  \begin{scope}
    \clip (-\SphR,0) arc[start angle=180, end angle=360, radius=\SphR] -- cycle;
    \shade[sphere] (0,0) circle (\SphR);
  \end{scope}
  \draw[outline] (-\SphR,0) arc[start angle=180, end angle=360, radius=\SphR];
  \rimup{0,0}{\SphR}
  \node[plabel, anchor=south] at (0,{\TubeTilt*\SphR+0.12}) {$\mathbf{1}_A$};
\end{tikzpicture}
\caption{The unit map, $\eta(1)=\mathbf{1}_A$.}
\label{fig:unit}
\end{minipage}
\end{figure}

\begin{figure}[H]
\centering
\begin{tikzpicture}
  \def\tubeR{0.4}
  \def\arm{0.9}
  \def\leg{0.7}
  \pgfmathsetmacro{\ends}{\leg+\arm+\tubeR}
  \pgfmathsetmacro{\cyl}{3*\arm+\tubeR+2.2}
  \drawtube{\tubeR}{(-\arm-\e,-\ends-\dy) -- (-\arm-\e,\leg)
    arc[start angle=180, end angle=0, radius={\arm+\e}] -- (\arm+\e,-\leg)
    arc[start angle=180, end angle=360, radius={\arm-\e}] -- (3*\arm-\e,\ends)}
  \rimdown{-\arm,-\ends}{\tubeR}
  \rimdown{\arm,0}{\tubeR}
  \rimup{3*\arm,\ends}{\tubeR}
  \node[plabel, anchor=north] at (-\arm,{-\ends-\TubeTilt*\tubeR-0.12})  {$e_r$};
  \node[plabel, anchor=south] at (3*\arm,{\ends+\TubeTilt*\tubeR+0.12}) {$e_s$};
  \node[font=\huge] at ({(3*\arm+\tubeR+\cyl-\tubeR)/2},0) {$=$};
  \drawtube{\tubeR}{(\cyl+\e,-\ends-\dy) -- (\cyl+\e,\ends)}
  \rimdown{\cyl,-\ends}{\tubeR}
  \rimup{\cyl,\ends}{\tubeR}
  \node[plabel, anchor=north] at (\cyl,{-\ends-\TubeTilt*\tubeR-0.12}) {$e_r$};
  \node[plabel, anchor=south] at (\cyl,{\ends+\TubeTilt*\tubeR+0.12})  {$e_s$};
\end{tikzpicture}
\caption{Gluing the pairing to its inverse along one circle gives the cylinder, which acts as the identity on $A$.}
\label{fig:ev-coev}
\end{figure}
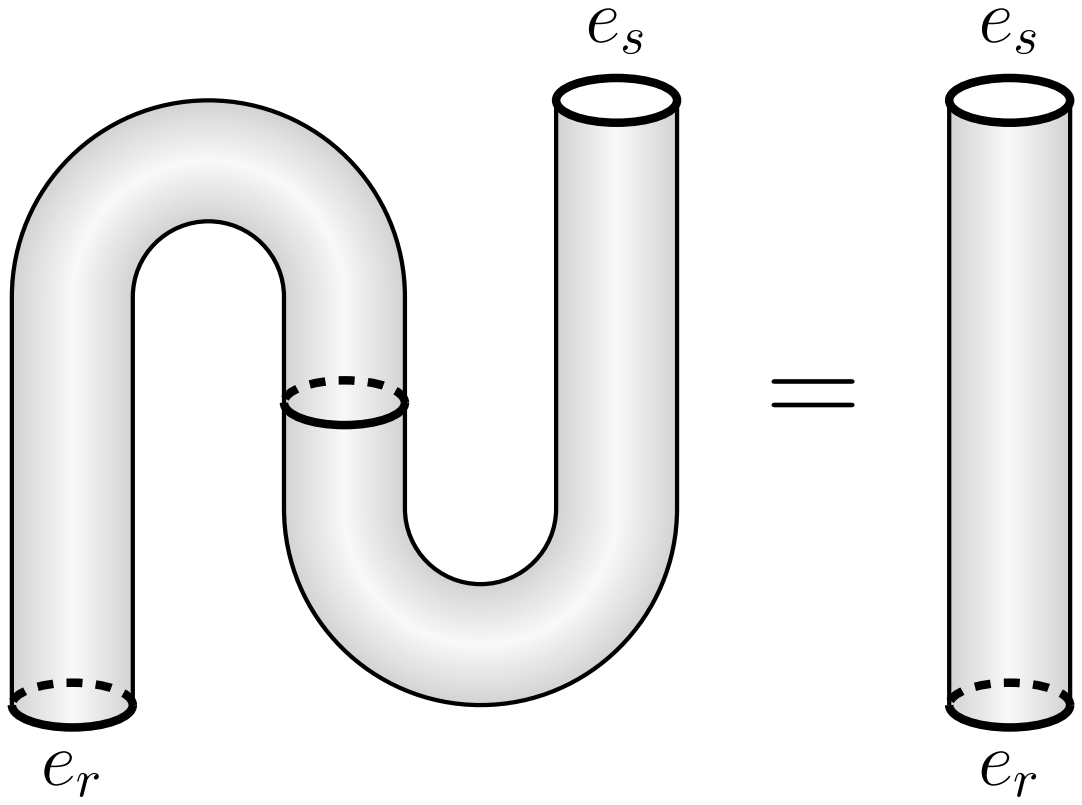

In this basis, we denote the pairing and its inverse by
\begin{equation}
    \mathsf{G}_{ij}=\langle e_i,e_j\rangle\,,\qquad
    \sum_j \mathsf{G}^{ij}\mathsf{G}_{jk}=\delta^i_k\,.
\end{equation}
The pairing is represented by a cylinder with two incoming circles, as in Figure~\ref{fig:pairing}. The oppositely oriented cylinder in Figure~\ref{fig:tubes} represents the inverse pairing, regarded as an element of $A\otimes A$,
\begin{equation}
    \sum_{i,j}\mathsf{G}^{ij}e_i\otimes e_j\,.
\end{equation}
Gluing these two cylinders along one circle gives a cylinder with one incoming and one outgoing circle, which acts as the identity on $A$. This is the geometric interpretation of the inverse-matrix relation, illustrated in Figure~\ref{fig:ev-coev}. In particular, it explains why the inverse pairing enters the gluing of TQFT correlators.

\begin{figure}[H]
\centering
\begin{minipage}{.5\textwidth}
  \centering
  \begin{tikzpicture}
  \def\tubeR{0.4}
  \def\arm{0.9}
  \def\leg{1.2}
  \drawtube{\tubeR}{(-\arm-\e,-\dy) -- (-\arm-\e,\leg)
    arc[start angle=180, end angle=0, radius={\arm+\e}] -- (\arm+\e,-\dy)}
  \rimdown{-\arm,0}{\tubeR}
  \rimdown{\arm,0}{\tubeR}
  \node[plabel, anchor=north] at (-\arm,{-\TubeTilt*\tubeR-0.12}) {$e_r$};
  \node[plabel, anchor=north] at (\arm,{-\TubeTilt*\tubeR-0.12})  {$e_s$};
\end{tikzpicture}
\caption{The Frobenius pairing, $\mathsf{G}_{rs}=\langle e_r,e_s\rangle$.}
\label{fig:pairing}
\end{minipage}\begin{minipage}{.5\textwidth}
\centering
 \begin{tikzpicture}
  \def\tubeR{0.4}
  \def\arm{0.9}
  \def\leg{1.2}
  \drawtube{\tubeR}{(-\arm+\e,0) -- (-\arm+\e,-\leg)
    arc[start angle=180, end angle=360, radius={\arm-\e}] -- (\arm-\e,0)}
  \rimup{-\arm,0}{\tubeR}
  \rimup{\arm,0}{\tubeR}
  \node[plabel, anchor=south] at (-\arm,{\TubeTilt*\tubeR+0.12}) {$e_r$};
  \node[plabel, anchor=south] at (\arm,{\TubeTilt*\tubeR+0.12})  {$e_s$};
\end{tikzpicture}
\caption{The inverse pairing, $\sum_{r,s}\mathsf{G}^{rs}e_r\otimes e_s$.}
\label{fig:tubes}
\end{minipage}
\end{figure}

The three-point functions determine the multiplication through
\begin{equation}
    e_i e_j=\sum_{k,\ell}\mathsf{G}^{k\ell}
    \langle e_i e_j e_\ell\rangle_{S^2}\,e_k\,.
\end{equation}
Geometrically, multiplication corresponds to a pair of pants with two incoming circles and one outgoing circle, as in Figure~\ref{fig:multiplication}. The Frobenius algebra relations ensure that gluing such building blocks with the inverse pairing $\mathsf{G}^{ij}$ gives a result independent of the choice of pair-of-pants decomposition.

In the TQFT $\EE[(A_1,A_{2k})]$ considered in the main text, we can choose $e_s$ to correspond to the original puncture labelled by $\phi_{(s,1)}$, with $e_1=\mathbf{1}_A$. In this basis, the pairing and the three-point functions are
\begin{equation}
    \mathsf{G}_{rs}=\mathcal I_{C_{r,s,1}}\,,\qquad
    \langle e_r e_s e_t\rangle_{S^2}=\mathcal I_{C_{r,s,t}}\,.
\end{equation}
Since the pairing is diagonal in this basis, its inverse is precisely the tube contribution, as in \eqref{eq:inverse},
\begin{equation}
    \mathsf{G}^{rs}=\mathcal I_{T^{r,s}}\,.
\end{equation}
This explains the gluing formula \eqref{eq:4pt-gluing}. It is useful to pass to the normalized basis introduced in \eqref{eq:3ptTQFT},
\begin{equation}
    \mathcal O_s=\sqrt{\mathcal I_{T^{s,s}}}\,e_s\,,\qquad
    \langle\mathcal O_r,\mathcal O_s\rangle=\delta_{rs}\,.
\end{equation}
The unit in the normalized basis is
\begin{equation}
    \mathbf{1}_A=e_1=\frac{\mathcal O_1}{\sqrt{\mathcal I_{T^{1,1}}}}\,.
\end{equation}
Consequently, the counit in this basis is
\begin{equation}
    \varepsilon(\mathcal O_s)
    =\langle\mathcal O_s,\mathbf{1}_A\rangle
    =\frac{\delta_{s,1}}{\sqrt{\mathcal I_{T^{1,1}}}}\,.
\end{equation}

\paragraph{Handle-gluing operator.}
The pair of pants with one incoming and two outgoing circles defines the comultiplication $\Delta:A\to A\otimes A$ (see Figure~\ref{fig:co-multiplication}), which is adjoint to the multiplication $m:A\otimes A\to A$ with respect to the Frobenius pairing. In terms of the inverse pairing,
\begin{equation}
    \Delta(a)=\sum_{i,j}\mathsf{G}^{ij}ae_i\otimes e_j\,.
\end{equation}
\begin{figure}[H]
\centering
\begin{minipage}{.5\textwidth}
  \centering
  \begin{tikzpicture}
  \drawpants{1}{0}
  \rimdown{-\PantsGap,0}{\PantsR}
  \rimdown{\PantsGap,0}{\PantsR}
  \rimup{0,\PantsTop}{\PantsR}
  \node[plabel, anchor=north] at (-\PantsGap,{-\TubeTilt*\PantsR-0.12}) {$e_r$};
  \node[plabel, anchor=north] at (\PantsGap,{-\TubeTilt*\PantsR-0.12})  {$e_s$};
\end{tikzpicture}
\caption{The multiplication map, $m(e_r\otimes e_s)$.}
\label{fig:multiplication}
\end{minipage}\begin{minipage}{.5\textwidth}
\centering
 \begin{tikzpicture}
  \begin{scope}[yscale=-1]
    \drawpants{0}{1}
  \end{scope}
  \rimup{-\PantsGap,0}{\PantsR}
  \rimup{\PantsGap,0}{\PantsR}
  \rimdown{0,-\PantsTop}{\PantsR}
  \node[plabel, anchor=north] at (0,{-\PantsTop-\TubeTilt*\PantsR-0.12}) {$e_r$};
\end{tikzpicture}
\caption{The comultiplication map, $\Delta(e_r)$.}
\label{fig:co-multiplication}
\end{minipage}
\end{figure}

In particular, the inverse pairing depicted in Figure~\ref{fig:tubes} is precisely $\Delta(\mathbf{1}_A)$. Adding a handle to a surface amounts to composing the comultiplication with the multiplication. Thus,
\begin{equation}
\label{eq:HandleGluing}
    (m\circ\Delta)(a)=Ha\,,\qquad
    H=\sum_{i,j}\mathsf{G}^{ij}e_i e_j\in A\,.
\end{equation}
We refer to both the algebra element $H$ and multiplication by it as the handle-gluing operator. A genus-$g$ correlator is consequently given by
\begin{equation}
    \langle a_1\cdots a_n\rangle_{\Sigma_g}
    =\varepsilon(H^g a_1\cdots a_n)\,,
\end{equation}
which is the starting point of the diagonalization procedure in the main text.

In the regular representation $\pi(a)b=ab$, let $h=\pi(H)$ and $N_i=\pi(\mathcal O_i)$. In the basis of normalized operators, the handle-gluing operator takes the particularly simple form
\begin{equation}
    h=\sum_i N_i^2\,,\qquad
    h_{ij}=\mathrm{Tr}(N_iN_j)\,.
\end{equation}
Indeed, in the normalized basis the entries
\begin{equation}
    (N_i)_{jk}=\langle\mathcal O_i\mathcal O_j\mathcal O_k\rangle_{S^2}
\end{equation}
are totally symmetric in their three indices. It follows that
\begin{equation}
    \sum_k(N_k^2)_{ij}
    =\sum_{k,\ell}(N_i)_{k\ell}(N_j)_{\ell k}
    =\mathrm{Tr}(N_iN_j)\,.
\end{equation}

\paragraph{Semisimplicity and the diagonal basis.}
If $A$ is semisimple, it admits a basis of primitive idempotents $\{\epsilon_a\}$ satisfying
\begin{equation}
    \epsilon_a\epsilon_b=\delta_{ab}\epsilon_a\,,\qquad
    \sum_a\epsilon_a=\mathbf{1}_A\,.
\end{equation}
In this basis both the multiplication and the Frobenius pairing are diagonal. The eigenvalues of the handle-gluing operator are then
\begin{equation}
    H\epsilon_a=\Lambda_a\epsilon_a\,,\qquad
    \Lambda_a=\frac{1}{\varepsilon(\epsilon_a)}\,.
\end{equation}
This is the algebraic origin of the diagonal expression \eqref{eq:diagonal} for the elliptic genus. In the main text, semisimplicity follows whenever the characteristic polynomial of the generating fusion matrix $N_2$ has distinct roots, and the corresponding idempotents are constructed explicitly in \eqref{eq:Frobenius}.

\section{Localization formulas for the 2d elliptic genus}
\label{app:elliptic-genus}

In this appendix we collect the localization formulas for the elliptic genus \eqref{eq:elliptic-genus-trace} of 2d $\mathcal N=(2,2)$ theories used in the main text. We follow the conventions of \cite{Rastelli:2025nyn}, with the localization prescription developed in \cite{Benini:2013nda,Benini:2013xpa}.

\paragraph{Localization formulas.}
For a 2d $\mathcal N=(2,2)$ gauged linear sigma model (GLSM) with gauge group $G$, the elliptic genus can be computed by supersymmetric localization on $T^2$. We denote the rank and Weyl group of $G$ by $r_G$ and $W_G$, respectively, and parametrize the gauge holonomies by
\begin{equation}
    x_a=e^{2\pi i u_a}\,,\qquad a=1,\ldots,r_G\,,
\end{equation}
where $\mathbf u$ takes values in the complexified Cartan subalgebra, with identifications
\begin{equation}
    \mathbf u\sim\mathbf u+\lambda+\tau\lambda'\,,
    \qquad \lambda,\lambda'\in\Gamma_{\rm cochar}(G)\,.
\end{equation}
The multiplicative flavor fugacities $\mathbf z$ similarly encode the background flavor holonomies on $T^2$.

The one-loop determinants are conveniently expressed in terms of the $q$-Pochhammer symbol and the multiplicative theta function, defined by
\begin{equation}
\label{eq:EG-theta}
    (x;q)_\infty=\prod_{n=0}^{\infty}(1-xq^n)\,,
    \qquad
    \theta(x;q)=(x;q)_\infty(qx^{-1};q)_\infty\,.
\end{equation}
Some useful identities are
\begin{equation}
\label{eq:EG-theta-identities}
    \theta(x;q)=\theta(qx^{-1};q)\,,
    \qquad
    \theta(qx;q)=-x^{-1}\theta(x;q)\,.
\end{equation}
In particular, the zeros of $\theta(x;q)$ are simple and located at $x=q^n$, with $n\in\mathbb Z$.

For a chiral multiplet $\Phi$ of right-moving R-charge $r_\Phi$, in representations $\mathfrak R_\Phi$ and $\mathfrak F_\Phi$ of the gauge and flavor groups, respectively, the contribution to the elliptic genus is
\begin{equation}
\label{eq:EG-chiral}
    \mathcal I_\Phi(\mathbf x,\mathbf z;q,y)
    =
    \prod_{\rho\in\mathfrak R_\Phi}
    \prod_{\gamma\in\mathfrak F_\Phi}
    \frac{
        \theta\!\left(
        q^{\frac{r_\Phi+1}{2}}y^{r_\Phi-1}
        \mathbf x^\rho\mathbf z^\gamma;q\right)
    }{
        \theta\!\left(
        q^{\frac{r_\Phi}{2}}y^{r_\Phi}
        \mathbf x^\rho\mathbf z^\gamma;q\right)
    }\,,
\end{equation}
where $\rho$ and $\gamma$ run over the weights of the respective representations. We use the shorthand notation $\mathbf x^\rho=\prod_a x_a^{\rho_a}$, and similarly for the flavor fugacities. The R-charge is normalized so that the superpotential has R-charge one.

The contribution of the vector multiplet is
\begin{equation}
\label{eq:EG-vector}
    \mathcal I_{\mathrm{vec}}(\mathbf x;q,y)
    =
    \left[
        \frac{(q;q)_\infty^2}
             {\theta\!\left(q^{\frac12}y^{-1};q\right)}
    \right]^{r_G}
    \prod_{\alpha\in\Delta_G}
        \frac{\theta(\mathbf x^\alpha;q)}
             {\theta\!\left(
             q^{\frac12}y^{-1}\mathbf x^\alpha;q\right)}\,,
\end{equation}
where $\Delta_G$ denotes the set of roots of $G$. The contributions of twisted chiral and twisted vector multiplets are obtained from \eqref{eq:EG-chiral} and \eqref{eq:EG-vector} by the replacement $y\to y^{-1}$, which exchanges the sign of the left-moving R-charge while leaving the right-moving R-charge unchanged.

Combining the one-loop determinants, we obtain
\begin{equation}
\label{eq:EG-localization}
    \mathcal I(\mathbf z;q,y)
    =\frac{1}{|W_G|}
    \oint_{\mathrm{JK}}
    \prod_{a=1}^{r_G}\frac{dx_a}{2\pi i x_a}\,
    \mathcal I_{\mathrm{vec}}(\mathbf x;q,y)
    \prod_\Phi
    \mathcal I_\Phi(\mathbf x,\mathbf z;q,y)\,,
\end{equation}
with the appropriate replacement for twisted multiplets. The integral is over the gauge holonomies, and the contour is specified by the Jeffrey--Kirwan (JK) residue prescription.

\paragraph{Jeffrey--Kirwan residue prescription.}
The poles of the localization integrand lie on hyperplanes in the space of gauge holonomies, each associated with a gauge charge vector. The JK prescription determines which intersections of these hyperplanes contribute to \eqref{eq:EG-localization}. It depends on an auxiliary covector $\eta_{\mathrm{JK}}$ in the dual of the Cartan subalgebra. At an intersection of $r_G$ independent hyperplanes with charge vectors $\rho_1,\ldots,\rho_{r_G}$, the residue contributes if
\begin{equation}
    \eta_{\mathrm{JK}}\in
    \operatorname{Cone}(\rho_1,\ldots,\rho_{r_G})\,,
\end{equation}
where the cone consists of the positive linear combinations of the charge vectors. We refer to \cite{Benini:2013nda,Benini:2013xpa} for the general prescription, including degenerate intersections.

For the Abelian rank-one GLSMs considered in the main text, the prescription simplifies considerably: one can select either the poles associated with positively charged matter fields or those associated with negatively charged matter fields, with opposite contour orientations. Only one representative of each pole on the holonomy torus should be included. We use the convention in which the poles associated with negatively charged chirals are surrounded counterclockwise, as in \cite{Rastelli:2025nyn}. For the GLSMs associated with the four-point functions considered in this work, the positive-charge poles correspond to the $s$-channel decomposition, while the negative-charge poles correspond to the $t$-channel decomposition. Although the two choices yield the same elliptic genus, they organize it into different TQFT gluing decompositions. Throughout this work, we select the positive-charge poles in order to extract the $s$-channel TQFT data.

The residues at simple poles can be evaluated using
\begin{equation}
\label{eq:EG-theta-residue}
    \underset{x=1}{\mathrm{Res}}\,
    \frac{dx}{x\,\theta(x;q)}
    =-\frac{1}{(q;q)_\infty^2}\,,
\end{equation}
together with the quasi-periodicity identities \eqref{eq:EG-theta-identities}. Gauge-neutral multiplets contribute an overall multiplicative factor, independent of the choice of residue. This property is particularly useful when considering ratios of individual JK residue contributions, as we do in the main text.

\paragraph{Twisted chiral building blocks.}
Since the building blocks entering our TQFT construction are expressed in terms of contributions of twisted chiral multiplets, it is useful to introduce the notation
\begin{equation}
\label{eq:EG-twisted-chiral}
    \mathcal I(r)
    \equiv
    \frac{\theta\!\left(
        q^{\frac{r+1}{2}}y^{1-r};q\right)}
         {\theta\!\left(
        q^{\frac{r}{2}}y^{-r};q\right)}
\end{equation}
for the elliptic genus contribution of a neutral twisted chiral multiplet of right-moving R-charge $r$.

Using the variable $Y$ introduced in \eqref{eq:EG-Y} and the first identity in \eqref{eq:EG-theta-identities}, we can rewrite \eqref{eq:EG-twisted-chiral} as
\begin{equation}
\label{eq:EG-twisted-chiral-Y}
    \mathcal I(r)
    =\frac{\theta(Y^{1-r};q)}{\theta(Y^r;q)}\,.
\end{equation}
More generally, for a twisted chiral multiplet whose combined gauge and flavor fugacity is $\zeta$, the corresponding contribution reads
\begin{equation}
\label{eq:EG-twisted-chiral-charged}
    \mathcal I(r,\zeta)
    =\frac{\theta(Y^{1-r}\zeta^{-1};q)}
           {\theta(Y^r\zeta;q)}\,.
\end{equation}

An important consequence of these expressions is the reflection identity
\begin{equation}
\label{eq:EG-reflection}
    \mathcal I(r,\zeta)
    \mathcal I(1-r,\zeta^{-1})=1\,,
\end{equation}
which for neutral twisted chirals reduces to
\begin{equation}
    \mathcal I(r)\mathcal I(1-r)=1\,.
\end{equation}
Physically, this expresses the cancellation of the contributions of two multiplets that can be coupled by a supersymmetric mass term. This identity is repeatedly used in simplifying the elliptic genera of the trinions and tubes.

\paragraph{Specializations and expansions.}
A particularly useful specialization of the elliptic genus is $y=q^{-\frac{1}{2}}$, which enjoys enhanced supersymmetry \cite{Cordova:2017ohl}. The trace \eqref{eq:elliptic-genus-trace} then becomes
\begin{equation}
    \mathcal I(q,q^{-\frac{1}{2}},\mathbf z)
    =\mathrm{Tr}_{\mathscr H_{\mathrm{NSNS}}}
    (-1)^F
    q^{H_--\frac{R_-}{2}}
    \bar q^{H_+-\frac{R_+}{2}}
    \prod_I z_I^{Q_I}\,.
\end{equation}
The insertion in the trace now commutes with an additional pair of left-moving supercharges. Consequently, only states satisfying both shortening conditions
\begin{equation}
    H_-=\frac{R_-}{2}\,,\qquad
    H_+=\frac{R_+}{2}
\end{equation}
contribute. The specialized elliptic genus thus counts operators that are chiral with respect to both the left- and right-moving superconformal algebras (the so-called $(c,c)$ operators). It is independent of the superconformal fugacities $q$ and $y$, but may still depend on the flavor fugacities $\mathbf z$.

In terms of the variable $Y$, this specialization corresponds to $Y=q$. In particular,
\begin{equation}
\label{eq:EG-unrefined-chiral}
    \left.\mathcal I(r)\right|_{Y=q}
    =\frac{\theta(q^{1-r};q)}{\theta(q^r;q)}
    =1\,.
\end{equation}
This is the specialization in which the refined fusion coefficients considered in the main text reduce to the ordinary fusion coefficients of the minimal models.

For the perturbative calculation in Section~\ref{subsec:perturbative}, we expand the elliptic genus in powers of $q$ at fixed $Y$. For a twisted chiral multiplet, the product representation of the theta function gives
\begin{equation}
\label{eq:EG-chiral-expansion}
    \mathcal I(r)
    =\frac{1-Y^{1-r}}{1-Y^r}
    \left[
        1+q\left(Y^r+Y^{-r}-Y^{1-r}-Y^{r-1}\right)
        +O(q^2)
    \right]\,.
\end{equation}
In these variables, the expansion involves only integer powers of $q$, even when the R-charges are fractional.

In the Hitchin limit $q\to1$ with $Y=q^{-\nu}$ and $\nu$ fixed, the same twisted-chiral building block reduces to the ratio of sines in \eqref{eq:EG-chiral-trig-limit} of Section~\ref{subsec:q-to-one-Hitchin}.

\paragraph{Plethystic exponential and logarithm.}
In order to organize the contributions of protected operators to the elliptic genus, it is convenient to introduce the plethystic exponential, defined by
\begin{equation}
\label{eq:PE-definition}
    \mathrm{PE}[f(q,Y)]
    =\exp\left(
        \sum_{n=1}^{\infty}\frac{1}{n}
        f(q^n,Y^n)
    \right)\,.
\end{equation}
For a monomial $x$, one has
\begin{equation}
    \mathrm{PE}[x]=\frac{1}{1-x}\,,
    \qquad
    \mathrm{PE}[-x]=1-x\,,
\end{equation}
corresponding to bosonic and fermionic contributions, respectively. In particular, the theta function can be written as
\begin{equation}
    \theta(x;q)
    =\mathrm{PE}\left[-\frac{x+qx^{-1}}{1-q}\right]\,.
\end{equation}
Consequently, the contribution of a twisted chiral multiplet admits the plethystic representation
\begin{equation}
\label{eq:EG-chiral-PE}
    \mathcal I(r)
    =\mathrm{PE}\left[
        \frac{Y^r-Y^{1-r}
        +q\left(Y^{-r}-Y^{r-1}\right)}{1-q}
    \right]\,.
\end{equation}
When necessary, these expressions are understood by meromorphic continuation from a domain in which the corresponding series converge.

The inverse operation is the plethystic logarithm, defined for a generating function with constant term one by
\begin{equation}
\label{eq:PL-definition}
    \mathrm{PL}[\mathcal I(q,Y)]
    =\sum_{n=1}^{\infty}\frac{\mu(n)}{n}
        \log\mathcal I(q^n,Y^n)\,,
\end{equation}
where $\mu(n)$ is the M\"obius function. The two operations satisfy
\begin{equation}
    \mathrm{PL}[\mathrm{PE}[f]]=f\,.
\end{equation}
The plethystic logarithm provides a useful way of disentangling the contributions of protected generators from those of their composite operators. In an interacting theory, it can also encode relations among operators and cancellations between bosonic and fermionic contributions. We use it in the main text to compare the elliptic genera of the class $\FF$ theories with predictions based on the protected operator spectrum of their four-dimensional parents.

\section{Localization formulas for the 4d topologically twisted index}
\label{app:4d-twisted-index}

In this appendix we collect the localization formulas for the twisted index \eqref{eq:4d-index-trace} of 4d $\mathcal N=1$ gauge theories on $T^2\times\Sigma_{g,0}$, with a partial topological twist on $\Sigma_{g,0}$ by a non-anomalous $U(1)_R$. We follow \cite{Benini:2015noa,Benini:2016hjo,Closset:2017zgf}.

\paragraph{Localization formulas.}
We use the same notation as in Appendix~\ref{app:elliptic-genus} for the gauge group $G$, its rank $r_G$, its Weyl group $W_G$, the gauge holonomies $\mathbf u$ (with multiplicative variables $\mathbf x$), and the multiplicative flavor fugacities $\mathbf z$. In addition to the holonomies on $T^2$, the localization computation involves magnetic fluxes through the Riemann surface. The gauge magnetic fluxes $\mathbf m$ take values in the cocharacter lattice of $G$:
\begin{equation}
    \mathbf m=\frac{1}{2\pi}\int_{\Sigma_{g,0}}F_G\,,\qquad
    \mathbf n=\frac{1}{2\pi}\int_{\Sigma_{g,0}}F_F\,.
\end{equation}
Here $\mathbf n$ denotes the corresponding background magnetic fluxes for the flavor symmetries. The localization formula involves a sum over gauge magnetic fluxes and a JK residue integral over gauge holonomies, as in Appendix~\ref{app:elliptic-genus}. For a chiral multiplet $\Psi$ in a representation $\mathfrak R_\Psi$ of $G$, of R-charge $r_\Psi$ and flavor weight $\gamma_\Psi$, the one-loop factor is
\begin{equation}
\label{eq:4d-chiral-determinant}
    Z_\Psi(\mathbf m,\mathbf n;\mathbf x,\mathbf z)
     =\prod_{\rho\in\mathfrak R_\Psi}
     \Theta(\mathbf x^\rho\mathbf z^{\gamma_\Psi};q)^{
          -\rho(\mathbf m)-\gamma_\Psi(\mathbf n)
          -(g-1)(r_\Psi-1)}\,,
\end{equation}
where we have introduced
\begin{equation}
\label{eq:4d-theta-convention}
    \Theta(x;q)=\frac{\theta_1(x;q)}{i\eta(q)}
           =q^{\frac{1}{12}}x^{-\frac{1}{2}}\theta(x;q)\,,
    \qquad
    \eta(q)=q^{\frac{1}{24}}(q;q)_\infty\,,
\end{equation}
with $\theta(x;q)$ defined in \eqref{eq:EG-theta} and $\eta(q)$ the Dedekind eta function. For the vector multiplet, choosing a set of positive roots $\Delta_+\subset\Delta_G$, we have
\begin{equation}
\label{eq:4d-vector-determinant}
    Z_{\mathrm{vec}}(\mathbf m;\mathbf x)=
    \eta(q)^{2r_G(1-g)}
    \prod_{\alpha\in\Delta_+}(-1)^{\alpha(\mathbf m)}
    \prod_{\alpha\in\Delta_G}
               \Theta(\mathbf x^\alpha;q)^{1-g}\,.
\end{equation}
We have separated the holonomy integration measure from \eqref{eq:4d-vector-determinant}. For the $SU(2)$ theories in the main text, the vector multiplet flux-dependent sign is one since $\alpha(\mathbf m)=2m$. Multiplying the determinants, we obtain the full 1-loop contribution
\begin{equation}
    Z_{\mathrm{1l}}(\mathbf m,\mathbf n;\mathbf x,\mathbf z)
      =Z_{\mathrm{vec}}(\mathbf m;\mathbf x)
         \prod_\Psi Z_\Psi(\mathbf m,\mathbf n;\mathbf x,\mathbf z)\,.
\end{equation}
For Abelian gauge groups one can also have classical contributions. We do not review them since we are mostly focused on $SU(2)$ gauge group here.

It is useful to separate the dependence on the gauge fluxes by introducing the gauge flux operators $\mathcal B_a$,
\begin{equation}
\label{eq:4d-flux-operator}
    \mathcal B_a(\mathbf u)=
       \exp\left[\partial_{m_a}\log Z_{\mathrm{1l}}\right]\,.
\end{equation}
Equivalently, $\mathcal B_a$ is the ratio of the one-loop factors at magnetic fluxes differing by a unit in the $a$-th direction. For semisimple gauge groups with canceled gauge anomalies these are elliptic functions of the gauge holonomies. Define the matrix of logarithmic derivatives
\begin{equation}
\label{eq:4d-bethe-hessian}
    D_{ab}(\mathbf u)=\frac{1}{2\pi i}\partial_{u_b}
                              \log\mathcal B_a(\mathbf u)\,,
    \qquad D(\mathbf u)=\det_{a,b} D_{ab}(\mathbf u)\,.
\end{equation}
The gaugino zero modes on $\Sigma_{g,0}$ give rise to the factor $D(\mathbf u)^g$ in the localization integrand. Schematically, the resulting index is given by
\begin{equation}
\label{eq:4d-JK-index}
    Z_g=\frac{1}{|W_G|}\sum_{\mathbf m}
       \oint_{\mathrm{JK}}\prod_{a=1}^{r_G}
                       \frac{dx_a}{2\pi i x_a}\,
       Z_{\mathrm{1l}}(\mathbf m,\mathbf n;\mathbf x,\mathbf z)
       D(\mathbf u)^g\,,
\end{equation}
with the overall contour orientation and sign chosen consistently with the Bethe-vacuum formula below. We refer to the localization references for the precise contour prescription, including the treatment of loci with massless non-Abelian vector multiplets.

\paragraph{Bethe-vacuum representation.}
The gauge flux dependence is entirely encoded in the factors $\prod_a\mathcal B_a^{m_a}$. By performing the magnetic flux sums before taking the residues, one can reorganize \eqref{eq:4d-JK-index} into a sum over the solutions to the Bethe ansatz equations. In rank one, the basic mechanism is the resummation of geometric series, such as
\begin{equation}
    \sum_{m=0}^\infty\mathcal B(u)^m=\frac{1}{1-\mathcal B(u)}\,,
    \qquad |\mathcal B(u)|<1\,.
\end{equation}
The relevant contour is split into regions in which the appropriate series converges, and the contours are deformed to pick up the poles at $\mathcal B=1$. For a higher-rank group the same procedure leads to a system of Bethe equations. This manipulation requires care in the vicinity of matter singularities and Weyl-fixed loci; in particular, the generic-fugacity hypothesis is important when singularities collide.

For isolated, regular Bethe vacua, the resulting sum is over the solutions
\begin{equation}
\label{eq:BAELocus}
\begin{aligned}
    \mathfrak B&=\left\{\mathbf u\in E_\tau^{r_G}:
       \mathcal B_a(\mathbf u)=1\ \text{for every }a,\quad
       \mathbf u\ \text{regular}\right\}\big/W_G\,,\\
    E_\tau&=\mathbb C/(\mathbb Z+\tau\mathbb Z)\,.
\end{aligned}
\end{equation}
In particular, solutions at which the Weyl group has a nontrivial stabilizer must be excluded. The handle-gluing operator is
\begin{equation}
\label{eq:4d-handle-gluing}
    \mathcal H(\mathbf u)=\mathcal K(\mathbf u)\,D(\mathbf u)\,,
\end{equation}
where the effective dilaton factor $\mathcal K$ is the coefficient of the genus dependence of the zero-flux one-loop determinant,
\begin{equation}
\begin{aligned}
    \mathcal K(\mathbf u)={}&\eta(q)^{-2r_G}
       \prod_{\alpha\in\Delta_G}\Theta(\mathbf x^\alpha;q)^{-1}
       \prod_\Psi\prod_{\rho\in\mathfrak R_\Psi}
           \Theta(\mathbf x^\rho\mathbf z^{\gamma_\Psi};q)^{1-r_\Psi}\,.
\end{aligned}
\end{equation}
Thus $Z_{\mathrm{1l}}(\mathbf 0,\mathbf 0)=\mathcal K^{g-1}$. At a simple Bethe root, the Jacobian of the residue integral removes one power of $D$, explaining the power $g-1$ of the handle-gluing operator in the final expression. Introducing flavor flux operators
\begin{equation}
    \Pi_I(\mathbf u)=
          \prod_\Psi\prod_{\rho\in\mathfrak R_\Psi}
            \Theta(\mathbf x^\rho\mathbf z^{\gamma_\Psi};q)^{-\gamma_{\Psi,I}}\,,
\end{equation}
we can write
\begin{equation}
\label{eq:TopInd}
    Z_g(\mathbf n;\mathbf z;q)
      =\sum_{\mathbf u_a\in\mathfrak B}
          \mathcal H(\mathbf u_a)^{g-1}
          \prod_I\Pi_I(\mathbf u_a)^{n_I}\,.
\end{equation}
The Weyl quotient in \eqref{eq:BAELocus} already accounts for the factor of $|W_G|$; no additional Weyl factor is to be included in \eqref{eq:TopInd}. We use this holomorphic normalization of the handle-gluing operator throughout the main text and state explicitly the conversion to NS-sector elliptic-genus conventions when comparing with the pair-of-pants construction.

\section{A check of the refined fusion rules}
\label{app:FusionCheck}

As explained in the main text, the refined fusion coefficients $N_{2,s,s+1}$ determine the entire Frobenius algebra associated with the TQFT $\EE[(A_1,A_{2k})]$. In particular, all the other fusion coefficients can be expressed in terms of them. In this appendix, we perform a non-trivial consistency check of this construction by computing independently a ratio of fusion coefficients involving $\mathcal{O}_3$.

\paragraph{Consistency with the GLSM computation.}
Consider the following 4-point function of the $\mathcal{M}(2,2k+3)$ minimal model
\begin{equation}
    G_s(z,\bar{z})=
    \langle\phi_{(3,1)}|
    \phi_{(s+1,1)}(1)\phi_{(2,1)}(z)
    \ket{\phi_{(s,1)}}\,,
    \qquad s=2,\ldots,k\,.
\end{equation}
In the OPE channel where $\phi_{(2,1)}$ fuses with $\phi_{(s,1)}$, the two intermediate primaries allowed by the minimal model fusion rules are $\phi_{(s+1,1)}$ and $\phi_{(s-1,1)}$. Both can fuse with $\phi_{(s+1,1)}$ to give $\phi_{(3,1)}$. The corresponding conformal blocks can be expressed in terms of hypergeometric functions \cite{DiFrancesco:1997nk,Gerraty:2021}, yielding
\begin{align}
    G_s(z,\bar{z})
    &=
    \mathfrak{c}_{2,s}^{s+1}
    \mathfrak{c}_{3,s+1,s+1}
    |z|^{(s-1)t}|1-z|^{2-(s+2)t}
    \left|{}_2F_1\left(
    1-2t,t;st;z
    \right)\right|^2
    \nn\\
    &+
    \mathfrak{c}_{2,s}^{s-1}
    \mathfrak{c}_{3,s+1,s-1}
    |z|^{2-(s+1)t}|1-z|^{2-(s+2)t}
    \left|{}_2F_1\left(
    2-(s+2)t,1-(s-1)t;2-st;z
    \right)\right|^2\,,
    \label{eq:4pt23ss}
\end{align}
where, as in the main text, $t=2/(2k+3)$.

Following the same strategy as in the main text, we look for a $(2,2)$ GLSM whose $S^2_B$ partition function reproduces the correlator \eqref{eq:4pt23ss}. This leads us to the $U(1)$ gauge theory with the twisted chiral matter content summarized in Table \ref{tab:GLSM3}.

\begin{table}[h!]
    \centering
    \begin{tabular}{c|c|c|c|c}
         & $\Phi_1$ & $\tilde{\Phi}_1$
         & $\Phi_2$ & $\tilde{\Phi}_2$ \\
         \hline
         $U(1)_G$ & 1 & $-1$ & 1 & $-1$ \\
         $U(1)_+$ & $\frac{t}{2}$ & $\frac{t}{2}$
         & $1-\frac{(2s-1)t}{2}$
         & $1-\frac{5t}{2}$
    \end{tabular}
    \caption{GLSM for $\langle\phi_{(3,1)}\phi_{(s+1,1)} \phi_{(2,1)}\phi_{(s,1)}\rangle$.}
    \label{tab:GLSM3}
\end{table}

\noindent As before, the $S^2_B$ partition function of this GLSM reproduces the CFT correlator up to a holomorphically factorized prefactor. We can again remain agnostic about the precise contribution of the gauge singlet fields, since this will cancel in the ratio of the two gluing channels.

The elliptic genus of the class $\FF$ theory associated with the correlator \eqref{eq:4pt23ss} is
\begin{equation}
    \mathcal{I}_{\mathrm{
    \langle\phi_{(3,1)}\phi_{(s+1,1)}
    \phi_{(2,1)}\phi_{(s,1)}\rangle}}=
    F(q,y)\big[
    \mathcal{I}(1-st)\mathcal{I}(t)\mathcal{I}(1-2t)+
    \mathcal{I}(st-1)\mathcal{I}(1-(s-1)t)
    \mathcal{I}(2-(s+2)t)
    \big]\,,
    \label{eq:EG4pt3}
\end{equation}
where $F(q,y)$ is the contribution of the gauge singlet fields, while the two terms in the square brackets are the contributions from the two positive-charge poles in the JK residue prescription, corresponding to the $s$-channel decomposition.

On the other hand, the TQFT decomposition in the chosen channel gives
\begin{equation}
    \mathcal{I}_{\mathrm{
    \langle\phi_{(3,1)}\phi_{(s+1,1)}
    \phi_{(2,1)}\phi_{(s,1)}\rangle}}
    =
    \mathcal{I}_{C_{3,s+1,s+1}}
    \mathcal{I}_{T^{s+1,s+1}}
    \mathcal{I}_{C_{2,s,s+1}}
    +
    \mathcal{I}_{C_{3,s+1,s-1}}
    \mathcal{I}_{T^{s-1,s-1}}
    \mathcal{I}_{C_{2,s,s-1}}\,.
\end{equation}
Identifying the two JK residue contributions with the two individual gluing channels, as in the derivation of \eqref{eq:Recursion}, and taking their ratio, we obtain a relation that can be conveniently expressed in terms of the normalized fusion coefficients introduced in \eqref{eq:3ptTQFT}
\begin{equation}
    \label{eq:Recursion3}
    \frac{N_{3,s+1,s+1}N_{2,s,s+1}}
    {N_{3,s+1,s-1}N_{2,s,s-1}}
    =
    \frac{\mathcal{I}(2-st)}
    {\mathcal{I}(1-(s-1)t)\mathcal{I}(st)
    \mathcal{I}(2-(s+2)t)
    \mathcal{I}(1-t)\mathcal{I}(2t)}\,.
\end{equation}
Here we have made use of the identity $\mathcal{I}(r)\mathcal{I}(1-r)=1$. Alternatively, this relation can be obtained from the ratio of the CFT structure constants appearing in \eqref{eq:4pt23ss} by means of the formal substitution \eqref{eq:shortcut}.

We will now show that \eqref{eq:Recursion3} is already implied by the recursion relation \eqref{eq:Recursion} derived in the main text. To this end, recall that the refined fusion rules allow us to express $\mathcal{O}_3$ as a polynomial in $\mathcal{O}_2$
\begin{equation}
    \mathcal{O}_3=
    \frac{1}{N_{2,2,3}}
    \left((\mathcal{O}_2)^2
    -N_{2,2,1}\mathcal{O}_1\right)\,.
\end{equation}
Via the regular representation $\pi$, this gives the following relation among the fusion matrices
\begin{equation}
    N_3=
    \frac{1}{N_{2,2,3}}
    \left(N_2^2-N_{2,2,1}N_1\right)\,.
\end{equation}
Using the tridiagonal structure of $N_2$ and the fact that $\mathcal{O}_1$ is proportional to the unit of the Frobenius algebra, we can extract the two matrix elements of $N_3$ entering \eqref{eq:Recursion3}
\begin{align}
    N_{3,s+1,s+1}
    &=
    \frac{
    N_{2,s+1,s+2}^2+N_{2,s,s+1}^2
    -N_{2,2,1}N_{1,s+1,s+1}}
    {N_{2,2,3}}\,,
    \nn\\
    N_{3,s+1,s-1}
    &=
    \frac{N_{2,s,s+1}N_{2,s-1,s}}
    {N_{2,2,3}}\,.
\end{align}
For $s=k$, the coefficient $N_{2,s+1,s+2}$ is understood using the Kac identification \eqref{eq:Kac}.

Moreover, from \eqref{eq:inverse} and \eqref{eq:3ptTQFT} we have
\begin{equation}
    N_{1,r,r}=N_{2,2,1}=N_{2,1,2}
    =\sqrt{\mathcal{I}_{T^{1,1}}}\,,
    \qquad r=1,\ldots,k+1\,.
\end{equation}
We thus find
\begin{equation}
    \label{eq:Recursion3TQFT}
    \frac{N_{3,s+1,s+1}N_{2,s,s+1}}
    {N_{3,s+1,s-1}N_{2,s,s-1}}
    =
    \frac{
    N_{2,s+1,s+2}^2+N_{2,s,s+1}^2-N_{2,1,2}^2}
    {N_{2,s-1,s}^2}\,.
\end{equation}

It remains to check that the expressions \eqref{eq:Recursion3} and \eqref{eq:Recursion3TQFT}, obtained respectively from the GLSM computation and from the Frobenius algebra, agree. Recall that, in terms of the normalized fusion coefficients, the recursion relation \eqref{eq:Recursion} reads
\begin{equation}
    \frac{N_{2,r,r+1}^2}{N_{2,r,r-1}^2}
    =
    \frac{\mathcal{I}(2-rt)}
    {\mathcal{I}(rt)\mathcal{I}(1-(r-1)t)
    \mathcal{I}(2-(r+1)t)}\,.
\end{equation}
Iterating this relation, we obtain
\begin{equation}
    N_{2,r,r+1}^2
    =
    N_{2,1,2}^2
    \frac{\mathcal{I}(t)\mathcal{I}(2-2t)}
    {\mathcal{I}(rt)\mathcal{I}(2-(r+1)t)}\,,
    \qquad r=1,\ldots,k+1\,.
\end{equation}
Substituting this expression into \eqref{eq:Recursion3TQFT} and comparing with \eqref{eq:Recursion3}, we find that the compatibility of the two results is equivalent to the following identity
\begin{equation}
    \frac{1}
    {\mathcal{I}(st)\mathcal{I}(2-(s+2)t)
    \mathcal{I}(1-t)\mathcal{I}(2t)}=
    \frac{\mathcal{I}(1-(s+1)t)}
    {\mathcal{I}(2-(s+2)t)}
    +\frac{\mathcal{I}(1-st)}
    {\mathcal{I}(2-(s+1)t)}
    -\frac{\mathcal{I}(1-t)}
    {\mathcal{I}(2-2t)}\,.
    \label{eq:identity}
\end{equation}

\paragraph{Proof of the theta-function identity.}
To prove \eqref{eq:identity}, we will make use of a standard property of quasi-periodic holomorphic functions. Consider a non-vanishing holomorphic function $G:\mathbb{C}^{\times}\to\mathbb{C}$ satisfying
\begin{equation}
    G(qx)=A x^{-n}G(x)\,,
    \qquad
    A\in\mathbb{C}^{\times}\,,\quad n\in\mathbb{Z}\,,
\end{equation}
where $0<|q|<1$ and $A$ is independent of $x$. Then $G(x)$ has precisely $n$ zeros, counted with multiplicity, in a fundamental domain of $\mathbb{C}^{\times}/q^{\mathbb{Z}}$.

Indeed, choosing $\rho$ such that $G(x)$ has no zeros on the boundaries of the annulus $|q|\rho<|x|<\rho$, the argument principle gives
\begin{equation}
    \#\{\text{zeros of }G\}
    =
    \left(
    \oint_{|x|=\rho}
    -\oint_{|x|=|q|\rho}
    \right)
    \frac{dx}{2\pi i}\frac{G'(x)}{G(x)}\,.
\end{equation}
Differentiating the quasi-periodicity condition, we obtain
\begin{equation}
    q\frac{G'(qx)}{G(qx)}
    =
    \frac{G'(x)}{G(x)}-\frac{n}{x}\,.
\end{equation}
Changing the integration variable $x\to qx$ in the second integral, we therefore find
\begin{equation}
    \#\{\text{zeros of }G\}
    =
    \oint_{|x|=\rho}\frac{dx}{2\pi i}
    \left(
    \frac{G'(x)}{G(x)}
    -q\frac{G'(qx)}{G(qx)}
    \right)=
    \oint_{|x|=\rho}\frac{dx}{2\pi i}
    \frac{n}{x}
    =n\,.
\end{equation}
In particular, a holomorphic function satisfying the above quasi-periodicity condition and having more than $n$ zeros in a fundamental domain must vanish identically.

Our strategy is then to construct a holomorphic function satisfying a quasi-periodicity condition with $n=3$, whose vanishing is equivalent to \eqref{eq:identity}, and to show that it has four distinct zeros in a fundamental domain.

For convenience, we introduce the variables
\begin{equation}
    Y=q^{1/2}y^{-1}\,,\qquad
    u=Y^t\,,\qquad x=Y^{st}\,,
\end{equation}
in terms of which the elliptic genus of a twisted chiral multiplet reads
\begin{equation}
    \mathcal{I}(r)
    =
    \frac{\theta(Y^{1-r};q)}
    {\theta(Y^r;q)}\,.
\end{equation}
In the following, we suppress the dependence of the theta functions on $q$ and promote $x$ to an independent complex variable, keeping $Y$ and $u$ fixed.

Multiplying both sides of \eqref{eq:identity} by $\mathcal{I}(st)\mathcal{I}(2-(s+2)t)$ and using $\mathcal{I}(r)\mathcal{I}(1-r)=1$, we can rewrite the identity as
\begin{equation}
    \frac{\mathcal{I}(st)}{\mathcal{I}((s+1)t)}
    +\frac{\mathcal{I}(2-(s+2)t)}
    {\mathcal{I}(2-(s+1)t)}
    -\frac{\mathcal{I}(2-(s+2)t)\mathcal{I}(1-t)}
    {\mathcal{I}(1-st)\mathcal{I}(2-2t)}
    =\frac{\mathcal{I}(t)}{\mathcal{I}(2t)}\,.
    \label{eq:identity-rewritten}
\end{equation}
In terms of theta functions, this takes the form
\begin{equation}
    R_1(x)+R_2(x)-R_3(x)-R_4=0\,,
    \label{eq:theta-identity-R}
\end{equation}
where
\begin{align}
    R_1(x)&=
    \frac{\theta(Y/x)\theta(ux)}
    {\theta(x)\theta(Y/(ux))}\,,
    \nn\\
    R_2(x)&=
    \frac{\theta(xu^2/Y)\theta(Y^2/(xu))}
    {\theta(Y^2/(xu^2))\theta(xu/Y)}\,,
    \nn\\
    R_3(x)&=
    \frac{\theta(xu^2/Y)\theta(Y/x)}
    {\theta(Y^2/(xu^2))\theta(x)}
    \frac{\theta(u)\theta(Y^2/u^2)}
    {\theta(Y/u)\theta(u^2/Y)}\,,
    \nn\\
    R_4&=
    \frac{\theta(Y/u)\theta(u^2)}
    {\theta(u)\theta(Y/u^2)}\,.
    \label{eq:Rfunctions}
\end{align}

Using the standard properties of the theta function
\begin{equation}
    \theta(qz)=-z^{-1}\theta(z)\,,
    \qquad
    \theta(z^{-1})=-z^{-1}\theta(z)\,,
\end{equation}
one can readily check that each of the functions $R_i(x)$ is elliptic in $x$, namely invariant under $x\to qx$.

The functions $R_i(x)$ are, however, meromorphic. To remove their poles, we define
\begin{equation}
    D(x)=
    \theta(x)
    \theta\left(\frac{Y^2}{xu^2}\right)
    \theta\left(\frac{Y}{xu}\right)
\end{equation}
and consider the function
\begin{equation}
    F(x)=D(x)
    \left[R_1(x)+R_2(x)-R_3(x)-R_4\right]\,.
    \label{eq:Ftheta}
\end{equation}
Using the inversion property of the theta function, one can see that $D(x)$ cancels all the poles of the $R_i(x)$, so that $F(x)$ is holomorphic on $\mathbb{C}^{\times}$. Moreover, since the $R_i(x)$ are elliptic, the quasi-periodicity of $F(x)$ is entirely determined by that of $D(x)$
\begin{equation}
    F(qx)=-\frac{Y^3}{q^2u^3}x^{-3}F(x)\,.
\end{equation}
It follows from the argument above that, unless $F(x)$ vanishes identically, it must have precisely three zeros, counted with multiplicity, in a fundamental domain.

We can, however, identify four distinct zeros of $F(x)$ for generic values of the fugacities
\begin{equation}
    x=1\,,\qquad
    x=\frac{Y}{u}\,,\qquad
    x=\frac{Y}{u^2}\,,\qquad
    x=u\,.
    \label{eq:Fzeros}
\end{equation}
To see this, first consider $x=1$. Since $\theta(1)=0$, the contributions from $D(x)R_2(x)$ and $D(x)R_4$ vanish, while the remaining two contributions cancel against each other,
\begin{equation}
    F(1)=
    \theta(Y)\theta(u)\theta(Y^2/u^2)
    -\theta(Y)\theta(u)\theta(Y^2/u^2)=0\,.
\end{equation}
Similarly, at $x=Y/u$, the contributions from $D(x)R_3(x)$ and $D(x)R_4$ vanish. Using the inversion property of the theta function, we find that the other two contributions cancel,
\begin{equation}
    F(Y/u)=
    \theta(u)\theta(Y)\theta(Y/u)
    -\theta(u)\theta(Y)\theta(Y/u)=0\,.
\end{equation}

For the remaining two zeros, it is sufficient to work directly with the functions in \eqref{eq:Rfunctions}. At $x=Y/u^2$, we have
\begin{equation}
    R_1(Y/u^2)=R_4\,,
    \qquad
    R_2(Y/u^2)=R_3(Y/u^2)=0\,,
\end{equation}
and hence $F(Y/u^2)=0$. Finally, at $x=u$, we have
\begin{equation}
    R_1(u)=R_4\,,
    \qquad
    R_2(u)=R_3(u)\,,
\end{equation}
which implies $F(u)=0$.

Since the four zeros in \eqref{eq:Fzeros} are distinct modulo $q^{\mathbb{Z}}$ for generic values of the fugacities, the zero-counting argument implies that $F(x)$ must vanish identically. Consequently, \eqref{eq:theta-identity-R} holds identically as a meromorphic function of $x$. Specializing back to $x=Y^{st}$, we recover \eqref{eq:identity}, as desired.

This completes the consistency check of the recursion relation \eqref{eq:Recursion} and of the resulting refined Frobenius algebra.

\bibliographystyle{JHEP}
\bibliography{refs}
\end{document}